\documentclass[pdflatex,sn-mathphys-num]{sn-jnl}
\usepackage{graphicx,amsmath,amssymb,amsfonts,amsthm,mathtools}
\usepackage{xcolor,booktabs,microtype}
\usepackage{xurl}
\usepackage{placeins}
\usepackage{enumitem}
\usepackage[capitalise,noabbrev,nameinlink]{cleveref}
\hypersetup{hidelinks,pdftitle={Boundary Reservoirs of Equal Density in Half-Space Hall-Littlewood Processes},pdfauthor={My Ha Le, Luong Minh Doan, Tuan Ngoc Do}}
\graphicspath{{figures/}}
\theoremstyle{thmstyleone}
\newtheorem{theorem}{Theorem}[section]
\newtheorem{lemma}[theorem]{Lemma}
\newtheorem{proposition}[theorem]{Proposition}
\newtheorem{corollary}[theorem]{Corollary}
\theoremstyle{thmstyletwo}

\crefname{proposition}{Proposition}{Propositions}
\crefname{corollary}{Corollary}{Corollaries}
\crefname{lemma}{Lemma}{Lemmas}
\crefname{remark}{Remark}{Remarks}
\crefname{subsection}{Section}{Sections}
\crefname{appendix}{Appendix}{Appendices}
\newlist{thmparts}{enumerate}{1}
\setlist[thmparts]{label=(\alph*),ref=\thetheorem(\alph*),leftmargin=*,itemsep=4pt}
\newlist{lemparts}{enumerate}{1}
\setlist[lemparts]{label=(\roman*),ref=\thetheorem(\roman*),leftmargin=*,itemsep=4pt}
\crefalias{thmpartsi}{theorem}
\crefalias{lempartsi}{lemma}
\numberwithin{equation}{section}
\DeclareMathOperator{\odd}{odd}
\begin{document}
\title[Boundary Reservoirs of Equal Density]{Boundary Reservoirs of Equal Density in Half-Space Hall--Littlewood Processes}
\author[1]{\fnm{My Ha} \sur{Le}}
\author[2]{\fnm{Luong Minh} \sur{Doan}}
\author*[3]{\fnm{Tuan Ngoc} \sur{Do}}\email{tuan.dongoc@phenikaa-uni.edu.vn}
\affil[1]{\orgname{VNU Hanoi University of Science}, \orgaddress{\city{Ha Noi}, \country{Vietnam}}}
\affil[2]{\orgname{B0Labs}, \orgaddress{\city{Ha Noi}, \country{Vietnam}}}
\affil*[3]{\orgname{Phenikaa University}, \orgaddress{\city{Ha Noi}, \country{Vietnam}}}
\abstract{On large scales a reservoir at the end of a half-line exclusion process acts through one number, its effective density. We determine what the exit rate changes when this density is fixed. The setting is the half-space Hall--Littlewood process, a line ensemble whose top line is the height of the half-space stochastic six-vertex model. In a monotone coupling, exit moves each line at the wall by a tight amount, uniformly in the system size $n$. This yields the limiting correction to the mean current and, away from critical density, the limiting law of the integer gap in the first bound pair of lines. Together, the lines at the wall distinguish exit parameters at distance $n^{-1/2}$, and at the finer distance $n^{-1}$ next to the maximal value. Both scales are sharp. At critical density the finer scale has a Poisson limit, and the parity of the height detects it.}
\maketitle
\makeatletter
\newcommand{\wallfolio}{\hfil\normalfont\thepage\hfil}
\def\ps@wall{\let\@oddhead\@empty\let\@evenhead\@empty
  \let\@oddfoot\wallfolio\let\@evenfoot\wallfolio}
\makeatother
\pagestyle{wall}\thispagestyle{wall}
\raggedbottom

\section{Introduction}\label{sec:intro}

\subsection{The question}\label{sec:question}

A reservoir at the end of a half-line particle system fills the vacant first site at rate $\alpha$ and empties it at rate $\beta$ \cite{Lig75}. On large scales the two rates act through a single number, the effective density $\rho$, which fixes the macroscopic current and selects the boundary phase of the Kardar--Parisi--Zhang (KPZ) class. For $\rho>1/2$ the fluctuations of the current follow the Tracy--Widom law of the Gaussian symplectic ensemble (GSE), at $\rho=1/2$ that of the Gaussian orthogonal ensemble (GOE), and for $\rho<1/2$ they are Gaussian. Each value of $\rho$ is shared by a one-parameter family of reservoirs, along which the exit rate varies while the limit laws stay the same. We determine what the exit rate changes at the wall and which observables detect it.

An example shows the size of the effect. Let particles jump to the right at rate one, with no left jumps, starting from the empty half-line. The entry and exit rates $(2/3,0)$ and $(8/9,1/9)$ both have $\rho=2/3$. The second reservoir refills a vacant first site sooner and at times takes a particle back. At late times both systems carry the same current, which the bulk limits, but the second one has admitted slightly more particles: by \cref{theorem:4} the mean difference converges to $13/45$ of a particle. The current fluctuates on the scale $T^{1/3}$ at time $T$, so the difference is invisible after rescaling.

The height at the wall, which records the current, is the top line of a family $L_1\ge L_2\ge\cdots$. For $\rho>1/2$ the wall binds the lines in pairs $(L_1,L_2),(L_3,L_4),\dots$. At $\rho=1/2$ the pairs open, and for $\rho<1/2$ the top line detaches and $L_2$ pairs with $L_3$. On the fluctuation scale the two partners of a bound pair coincide at the wall; on the lattice they are a random integer apart, and the law of this integer depends on the exit rate. In a system of size $n$, of order $n$ gaps $L_i-L_{i+1}$ are positive. The law of each depends weakly on the exit rate, and together they distinguish exit parameters at distance $n^{-1/2}$.

\subsection{What was known and what was open}\label{sec:open}

The three regimes of $\rho$ go back to Baik and Rains for symmetrized growth \cite{BR01a,BR01b} and were extended to half-space polynuclear growth and last passage percolation \cite{SI04,BBCS18}. For half-line asymmetric simple exclusion (ASEP), Barraquand, Borodin, Corwin and Wheeler obtained the critical law at special rates \cite{BBCW18}. The phase diagram for ASEP and for the half-space stochastic six-vertex model (S6V), with both boundary parameters present, is due to He \cite{He24}. In these theorems the centring, the scale and the limit law are functions of $\rho$.

The pairing of the lines at the wall was proposed for the half-space log-gamma polymer \cite{BCD25}. Das and Serio proved it for every subsequential limit of the half-space KPZ line ensemble at fixed positive Neumann parameter \cite[Thm. 1.5(c)]{DS25}. In geometric last passage percolation, on one side of the transition, the ensemble near the diagonal converges \cite{DDY26} to the pinned half-space Airy line ensemble constructed in \cite{DSY26}. On the other side a Brownian top curve separates from the lower curves \cite{DZh25}, which are pinned in pairs at the diagonal \cite{DDY26}.

All these results concern the fluctuation scale, on which the exit rate has no effect at fixed $\rho$ and a bound pair becomes a double point at the wall. Three questions remained open.

\begin{enumerate}[label=(Q\arabic*),leftmargin=*,itemsep=2pt]
\item\label{q:height} By how much does the exit rate change the wall height and the boundary current at fixed $\rho$?
\item\label{q:gap} What is the limiting law of the integer gap in a bound pair, and how does it depend on the exit rate?
\item\label{q:test} How close can two exit rates with the same $\rho$ be and still be distinguished at the wall of a system of size $n$?
\end{enumerate}

We answer \ref{q:height} for the six-vertex height at the wall and for the current of half-line ASEP: the change is tight, uniformly in the size of the system, and its mean converges to an explicit series (\cref{theorem:1,theorem:4}). For \ref{q:gap} we treat the first bound pair on either side of $\rho=1/2$, where the limit law is explicit and, at the largest possible exit parameter, supported on the even integers (\cref{theorem:3}). We answer \ref{q:test} for the partition formed by all lines at the wall. The threshold is $n^{-1/2}$ away from the largest exit parameter and $n^{-1}$ next to it, where a Poisson limit holds at critical density (\cref{theorem:5,theorem:6}). In that case the parity of the height detects the scale $n^{-1}$ (\cref{corollary:height}). All three answers use one coupling, which removes the exit rate in layers and raises every line by zero or one in each layer.

\subsection{The wall process}\label{sec:wall}

Fix $t\in[0,1)$, spectral variables $a_1,\dots,a_n\in(0,1)$ and boundary parameters $(u,v)$. In the exclusion limit $t$ is the ratio of the left to the right jump rate. For a partition $\lambda$ let $|\lambda|$ be its size, $\lambda_i'$ the length of its $i$th column, $m_i=m_i(\lambda)=\lambda_i'-\lambda_{i+1}'$ the number of parts equal to $i$, and $\odd(\lambda)$ the number of odd parts. Let $P_\lambda(\cdot\,;t)$ be the Hall--Littlewood polynomial. The boundary enters through the Rogers--Szeg\H{o} polynomials
\begin{equation}
H_m(x)=\sum_{k=0}^m\binom mk_tx^k,\quad
\binom{m}{k}_t=\frac{(t;t)_m}{(t;t)_k(t;t)_{m-k}},\quad
(x;t)_m=\prod_{l=0}^{m-1}(1-xt^l),
\end{equation}
where $m=\infty$ is allowed in the last product. The \emph{wall measure} on partitions, with normalizing constant $Z_{u,v}(a)$, is
\begin{equation}
\begin{aligned}
\mathfrak w_{u,v}(\lambda)&=h_\lambda(u,v;t)\,P_\lambda(a_1,\dots,a_n;t)/Z_{u,v}(a),\\
h_\lambda(u,v;t)&=\prod_{i\ \mathrm{odd}}v^{m_i}H_{m_i}(u/v)\prod_{i\ \mathrm{even}}H_{m_i}(uv).
\end{aligned}\label{eq:1}
\end{equation}

Since $v^mH_m(u/v)=\sum_k\binom mk_tu^kv^{m-k}$ is a polynomial, $v=0$ is allowed. The process is a growing sequence $\varnothing=\lambda^{(0)}\prec\dots\prec\lambda^{(n)}$, the ascending Hall--Littlewood chain of \cref{sec:chain}, whose last element has law \eqref{eq:1}. Here $\kappa\prec\lambda$ means that $\lambda/\kappa$ is a horizontal strip, so each step lengthens every column by zero or one. The \emph{level lines} are the column lengths $L_i(j)=(\lambda^{(j)})_i'$ as functions of $j$. The wall is at $j=n$, where we write $L_i=L_i(n)$ and $G_i=L_i-L_{i+1}=m_i(\lambda^{(n)})$ for the lines and their gaps. When several walls occur, a superscript as in $L_i^{u,v}$ names the wall. The top line has the law of the height $h(1,n),\dots,h(n,n)$ of the S6V model along its last row \cite{He24}, as recalled in \eqref{eq:24}; the lower lines are auxiliary.

A reservoir of effective density $\rho$ has
\begin{equation}
v=\frac{1-\rho}\rho,\qquad u=-s,\qquad 0\le s\le z,\qquad z=\min(v,1/v).\label{eq:params}
\end{equation}
The \emph{exit parameter} $s$ moves the reservoir along the family of fixed density. At $s=0$ there is no exit, which we call \emph{pure injection}, and $s=z$ is the largest value at which all weights in \eqref{eq:1} are nonnegative. We call the values $0\le s\le z$ \emph{admissible}. The phase $v<1$ is \emph{paired}, $v=1$ is critical and $v>1$ is \emph{detached}.

\begin{figure}[htbp]
\centering
\includegraphics{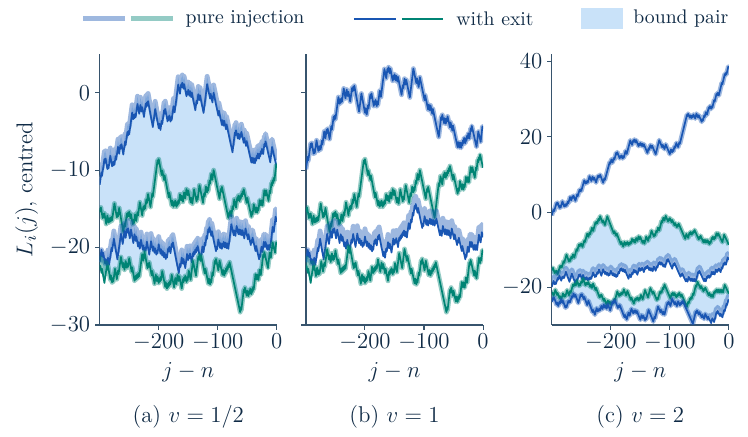}
\caption{The top lines near the wall $j=n$ in one sample with $t=0$, $a_i\equiv1/2$ and $n=1000$. Odd lines are blue and even lines are green. Shading joins the partners of a bound pair. In (a) the partners meet at the wall up to a gap of order one. In (b) no pair is bound. In (c) the top line detaches and the pairs are $(L_2,L_3)$ and $(L_4,L_5)$. The thin lines have exit parameter $s=1/4$ and are coupled to pure injection as in \cref{thm:exit}, so each lies at most one unit lower. All lines are centred by $(4\sqrt{nj}-n-j)/3$. The vertical scale in (c) is different.}\label{fig:lines}
\end{figure}

The weight explains the pairing. At $s=0$ it is $h_\lambda(0,v;t)=v^{\odd(\lambda)}$, and $\odd(\lambda)=\sum_{j\ge1}(L_{2j-1}-L_{2j})$. For $v<1$ every unit of these gaps costs a factor $v$, which holds $L_{2j-1}$ and $L_{2j}$ together; for $v>1$ the same gaps are favoured, and $L_{2j}$ is pressed against $L_{2j+1}$. \cref{fig:lines} shows the three phases in one sample. Exit lowers the lines by amounts of order one, by at most one unit each at $t=0$, and leaves the pairing unchanged.

At $v=0$ the measure $\mathfrak w_{0,0}$ is carried by the partitions $2\mu=(2\mu_1,2\mu_2,\dots)$ with even parts, for which $L_{2j-1}=L_{2j}$. We call it the \emph{pinned wall}.

\begin{figure}[htbp]
\centering
\includegraphics{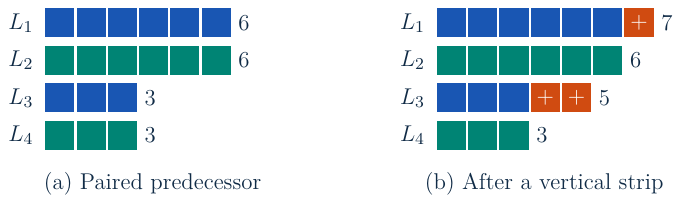}
\caption{Injection opens the pairs of a pinned wall. Each bar represents a column of the partition. A vertical strip of three boxes turns the column lengths $(6,6,3,3)$ into $(7,6,5,3)$. Only odd lines move, which is why the law of the even lines does not depend on $v$ (\cref{thm:decimation}).}\label{fig:strip}
\end{figure}

\cref{fig:strip} shows how injection opens the pairs. It adds a vertical strip to a partition of the pinned wall, that is, at most one box to each row. The rows have even length, so every new box falls in an odd column, and for every $t$ the upper line of each pair moves while the lower line stays.

\subsection{Main results}\label{sec:main}

The first theorem couples whole chains. Part (a) concerns injection, and parts (b) and (c) compare a reservoir with exit to pure injection at the same density.

\begin{theorem}[{monotone couplings}]\label{theorem:1}
\begin{thmparts}
\item\label{thm:injection} Injection. For every $v\ge0$ the ascending chains with walls $(0,0)$ and $(0,v)$ can be coupled so that for all $i\ge1$ and $0\le j\le n$,

\begin{equation}
L_i^{0,v}(j)\ \ge\ L_i^{0,0}(j)\ \ge\ L_{i+1}^{0,v}(j).\label{eq:3}
\end{equation}

In this coupling the increments in $j$ of the number of added boxes $\sum_i\bigl(L_i^{0,v}(j)-L_i^{0,0}(j)\bigr)$ are independent Bernoulli variables with parameters $va_j/(1+va_j)$, independent of the whole pinned chain.

\item\label{thm:exit} Exit along the chain. Let $v>0$ and $0\le s\le z$. The chains with walls $(-s,v)$ and $(0,v)$ can be coupled so that $\Delta_i(j):=L_i^{0,v}(j)-L_i^{-s,v}(j)\ge0$ for all $i,j$, and for every integer $M\ge0$,

\begin{equation}
\mathbb{P}\Bigl[\sup_{i,j}\Delta_i(j)>M\Bigr]\ \le\ 1-\prod_{b=1}^n\bigl(1-sa_bt^M\bigr)\ \le\ s\,t^M\sum_{b=1}^na_b.\label{eq:4}
\end{equation}

The increments of $j\mapsto\sum_i\Delta_i(j)$ are independent with laws $(1-sa_j)(sa_j)^k$, $k\ge0$, independent of the whole chain with exit. If $t=0$ then $\Delta_i(j)\in\{0,1\}$.

\item\label{thm:column} Exit at one wall column. In the same coupling, if $0<t<1$ there is a constant $C_t$ depending only on $t$ such that for all $k\ge1$, all $i$ and all $n$,

\begin{equation}
\begin{gathered}
\mathbb{P}[\Delta_i(n)\ge k+1]\le C_t^k\frac{t^{k(k+1)/2}}{(t;t)_k},\\
\mathbb{P}\Bigl[\sup_i\Delta_i(n)\ge k+1\Bigr]\le n\,C_t^k\frac{t^{k(k+1)/2}}{(t;t)_k}.
\end{gathered}\label{eq:5}
\end{equation}
\end{thmparts}
\end{theorem}

For fixed $0<t<1$, exit moves a prescribed line at the wall by $O_{\mathbb{P}}(1)$. The largest displacement over all wall lines is $O_{\mathbb{P}}(\sqrt{\log n})$ by \eqref{eq:5}, and over the whole chain it is $O_{\mathbb{P}}(\log n)$ by \eqref{eq:4}. At $t=0$ no line moves by more than one at any time. Limit theorems at pure injection therefore extend to every admissible exit parameter.

\begin{corollary}[{transfer of scaling limits}]\label{corollary:1.1}
Let $a_i\in(0,1)$, $v>0$ and $0\le s\le z$. Let $j_n:[0,\infty)\to\{0,\dots,n\}$ and $\bar\ell_n:[0,\infty)\to\mathbb R$ be deterministic maps giving measurable, locally bounded processes and $\sigma_n>0$ a scale with $\log n=o(\sigma_n)$ (or $\sigma_n\to\infty$ if $t=0$), and put $\ell^{n,s}_i(x)=(L_i^{-s,v}(j_n(x))-\bar\ell_n(x))/\sigma_n$. If for $s=0$ the family $(\ell^{n,0}_i)_{i\ge1}$ converges in law as $n\to\infty$, in the topology of locally uniform convergence of each line, then for every such $s$ the family $(\ell^{n,s}_i)_{i\ge1}$ converges in law to the same limit.

\end{corollary}

Under pure injection the coupling gives identities that are exact at every size. They use the law $\gamma_x$, $0\le x<1$, on the nonnegative integers with masses
\begin{equation}
\gamma_x(k)=(x;t)_\infty\frac{x^k}{(t;t)_k},\qquad k\ge0,\quad 0^0=1.\label{eq:2}
\end{equation}
By Euler's identity $\sum_{k\ge0}x^k/(t;t)_k=1/(x;t)_\infty$ this is the law of a sum of independent geometric variables with ratios $xt^r$, $r\ge0$.

\begin{theorem}[{decimation, sum rule, monotonicity}]\label{theorem:2}
The following hold at the wall $j=n$, for every $n$ and all $a_i\in(0,1)$.

\begin{thmparts}
\item\label{thm:decimation} Decimation. Under $\mathfrak w_{0,v}$, $v\ge0$, the even-indexed lines $(L_2,L_4,L_6,\dots)$ have the law of $(L_1,L_3,L_5,\dots)$ under the pinned wall. In particular their law does not depend on $v$.

\item\label{thm:sum} Sum rule. Under $\mathfrak w_{0,v}$ the total pair gap $\sum_{j\ge1}(L_{2j-1}-L_{2j})=\odd(\lambda)$ is a sum of independent Bernoulli variables with parameters $va_i/(1+va_i)$. It is independent of the even lines, and its law does not depend on $t$.

\item\label{thm:monotone} Monotonicity in $v$. For $0\le v<w$ there is a coupling of $\mathfrak w_{0,v}$ and $\mathfrak w_{0,w}$ in which the even lines coincide and every odd line is weakly larger at $w$. Hence each gap $L_{2j-1}-L_{2j}$ is stochastically increasing in $v$ and each gap $L_{2j}-L_{2j+1}$ is stochastically decreasing.

\item\label{thm:pairs} Uniform pairing. If $v<1$, the family $(L_{2j-1}-L_{2j})_{j\ge1}$ under $\mathfrak w_{0,v}$ is stochastically dominated by a family of independent variables with law $\gamma_v*\gamma_v$. If $v>1$, the family $(L_{2j}-L_{2j+1})_{j\ge1}$ is dominated by independent variables with law $\gamma_{1/v}*\gamma_{1/v}$.
\end{thmparts}
\end{theorem}

Parts (a) and (b) also hold for a wall of three lines (\cref{proposition:B.1}). \cref{fig:marginals} shows that the middle line has the same law for every $v$, and \cref{fig:altsum} that $L_1-L_2+L_3$ has the same law for every $t$.

The next two theorems concern the homogeneous wall $a_i\equiv a$. For $v\ge1$ let $\mathfrak m_v$ be the limit of $L_1/n$, the \emph{speed} of the top line, given with the Gaussian scale $\sigma_G(v)$ in \eqref{eq:26}. At criticality $\mathfrak m_1=2a/(1+a)$, and this is also the limit of $L_1/n$ for $v<1$. Put $\sigma_a=(a(1-a))^{1/3}/(1+a)$, and let $F_{\mathrm{GOE}}$ and $F_{\mathrm{GSE}}$ be the Tracy--Widom distribution functions in the normalization of \cite[Def. 5.1]{He24}. The \emph{first bound pair} is $(L_I,L_{I+1})$, where $I=1$ if $v<1$ and $I=2$ if $v>1$.

Take any finite vector of the $L_i$, centred by deterministic constants and divided by deterministic scales tending to infinity. We call $G_I$ \emph{asymptotically independent of the wall heights} if the covariance of any bounded function of $G_I$ and any bounded Lipschitz function of every such vector tends to zero.

\begin{theorem}[{gap law and change of pairing}]\label{theorem:3}
Let $a_i\equiv a\in(0,1)$, $v>0$ and $0\le s\le z$, and let $G_i$ be the gaps at the wall $(-s,v)$.

\begin{thmparts}[label=(\roman*),ref=\thetheorem(\roman*)]
\item\label{thm:gap} Gap law. For fixed $v\ne1$ and fixed $s$, as $n\to\infty$, $G_I$ converges in total variation and with all moments to the law

\begin{equation}
\pi_s(m)=\frac{(z;t)_\infty^2\,(-s;t)_\infty^2}{(-sz;t)_\infty}\;\frac{z^m\,H_m(1)\,H_m(-s/z)}{(t;t)_m},\qquad m\ge0.\label{eq:6}
\end{equation}

At $s=0$ this is $\gamma_z*\gamma_z$. For every admissible $s$ the gap $G_I$ is asymptotically independent of the wall heights.

\item\label{thm:critical} Critical point. If $v=v_n\to1$ and $0\le s\le\min(v_n,1/v_n)$ with $s$ allowed to depend on $n$, then $G_1\to\infty$ and $G_2\to\infty$ in probability. For $v_n=1$ throughout, $G_1/n^{1/3}$ is tight and does not converge to $0$ in probability.

\item\label{thm:hidden} GSE law of the second line. For each fixed admissible $(s,v)$, $(L_2(n)-\mathfrak m_1n)/(\sigma_an^{1/3})$ converges in law to $F_{\mathrm{GSE}}$. The same holds for $L_1$ at the pinned wall, and for $L_3$ when $v>1$.

\item\label{thm:detach} Detachment. For fixed $v>1$ and $s$, $(G_1-(\mathfrak m_v-\mathfrak m_1)n)/(\sigma_G(v)n^{1/2})$ converges to a standard Gaussian, and

\begin{equation}
\mathfrak m_v-\mathfrak m_1=\frac{a(1-a)(v-1)^2}{v\,(1+a)(1+av)(1+a/v)}>0.\label{eq:7}
\end{equation}
\end{thmparts}
\end{theorem}

At $t=0$ and $s=0$ the bound gap has mass $(m+1)(1-z)^2z^m$, the law of a sum of two independent geometric variables. Exit enters through the factor $H_m(-s/z)$, which at $s=z$ vanishes for every odd $m$, so that two reservoirs of the same density can have gap laws with different supports. \cref{fig:wallgap}(a) compares $\pi_s(0)$ with simulations, and for three lines \cref{tab:1} shows how the first gap grows in the three phases.

\begin{theorem}[{current correction}]\label{theorem:4}
Let $a_i\equiv a\in(0,1)$, $v>0$ and $0\le s\le z$ with $s<1$, and put

\begin{equation}
b_v(d)=\begin{cases}
 2d/(1+d)-dv/(1+dv), & 0<v<1,\\
 d/(v+d), &v\ge1 .
\end{cases}\label{eq:8}
\end{equation}

\begin{thmparts}
\item\label{thm:height} Let $h_s(n,n)$ be the height at the corner of the half-space S6V model whose reservoir has parameters $(s,v)$. Then

\begin{equation}
\lim_{n\to\infty}\bigl(\mathbb{E}[h_0(n,n)]-\mathbb{E}[h_s(n,n)]\bigr)=\sum_{r\ge0}b_v(st^r).\label{eq:9}
\end{equation}

\item\label{thm:current} Assume also that $sv<1$. Let $N_s(T)$ be the number of particles at time $T$ in half-line ASEP started empty, with right rate $1$, left rate $t$, entry rate $\alpha_s=(1-t)/((1-s)(1+v))$ and exit rate $\beta_s=sv\,\alpha_s$. These rates have effective density $\rho=1/(1+v)$ for every $s$, and
\begin{equation}\label{eq:asep-current}
\lim_{T\to\infty}\bigl(\mathbb{E}[N_s(T)]-\mathbb{E}[N_0(T)]\bigr)=\sum_{r\ge0}b_v(st^r).
\end{equation}
For each $T\ge0$ there is a coupling of the two time marginals with $N_s(T)\ge N_0(T)$. Their difference satisfies the first bound in \eqref{eq:5} for $t>0$ and is at most one for $t=0$.
\end{thmparts}
\end{theorem}

The series has one term for each layer of the coupling, and $b_v(st^r)$ is the limiting probability that the top line moves in layer $r$. In the opening example $t=0$ leaves one term, $b_{1/2}(1/4)=2/5-1/9=13/45$. Simulations show this value in the height (\cref{fig:wallgap}(b)) and in the particle current (\cref{fig:exclusion}(a)). Exit lowers the height and raises the current because particles correspond to the complement $n-h(n,n)$. The joint law of the displacements of the first bound pair is given in \cref{proposition:5.6}.

\emph{Separation of reservoirs.} Let $Q_s$ be the law $\mathfrak w_{-s,v}$ of the wall partition at fixed $v$. The overlap of two laws is measured by the Hellinger affinity $\mathcal A(P,Q)=\sum_\omega\sqrt{P(\omega)Q(\omega)}$, which is one for equal laws and zero for disjoint supports. For $a_i$ in a fixed compact subset of $(0,1)$ and fixed $s_*<z$, \cref{theorem:5} gives for all large $n$
\begin{equation}
\begin{aligned}
-\log\mathcal A(Q_s,Q_{s'})&\asymp n(s-s')^2&&(0\le s,s'\le s_*),\\
-\log\mathcal A(Q_s,Q_z)&\asymp n(z-s)&&(0\le s\le z),
\end{aligned}\label{eq:preview}
\end{equation}
with constants uniform in the exit parameters. The first line is the rate of $n$ independent samples from a smooth family of laws. The second reflects a constraint: at $s=z$ the multiplicity $m_i$ must be even for odd $i$ if $v\le1$ and for even $i$ if $v\ge1$, so a single violation excludes $s=z$. For $v=1$, $a_i\equiv a$ and $s=1-\tau/n$ the number of odd multiplicities converges to a Poisson variable of mean $2a\tau/(1-a^2)$, and asymptotically this number contains all the information about $\tau$ (\cref{theorem:6}). The height $h(n,n)$ has the same parity, so it detects the scale $n^{-1}$ as well.

\emph{Fixed width.} Condition the partition to have at most $d$ columns, so that $d$ lines remain, and let $v\to1$ with $v-1$ of order $n^{-1/2}$. On the scale $n^{1/2}$ the lines at the wall converge to the ordered eigenvalues of a Gaussian orthogonal ensemble with an exponential tilt, which depends on neither $s$ nor $t$ (\cref{theorem:7}). The limit density vanishes linearly where two lines meet, so a gap of order one has probability of order $n^{-1}$. We call the event $G_i=m$ with $m$ fixed a \emph{contact}. \cref{theorem:8} gives the limit of $n\,\mathbb{P}[G_i=m]$, which depends on both $s$ and $t$, and shows that contacts determine the leading order of the total variation distance between a wall with exit and pure injection.

\cref{tab:results} collects the results: its first part gives the effect of exit on single observables, and its second part the distance at which two exit parameters can be distinguished, with $s_*<z$ fixed.

\begin{table}[htbp]
\centering
\caption{What the exit rate changes at fixed density, and how precisely the wall determines it. The last column gives the section of the proof.}\label{tab:results}
\setlength{\tabcolsep}{3pt}
\begin{tabular*}{\linewidth}{@{\extracolsep{\fill}}llllr@{}}
\toprule
Observable & Regime & Result & Statement & Section\\ \midrule
\multicolumn{5}{@{}l}{\emph{Effect of a fixed exit parameter $s>0$, compared with $s=0$}}\\[2pt]
One line at the wall & any $v$ & displacement $O_{\mathbb P}(1)$ & \cref{theorem:1} & \ref{sec:coupling}\\
Mean height, current & any $v$ & shift $\to\sum_rb_v(st^r)$ & \cref{theorem:4} & \ref{sec:height}, \ref{app:exclusion}\\
First bound gap & $v\ne1$ & law $\pi_s$ replaces $\pi_0$ & \cref{theorem:3} & \ref{sec:gap}\\
Width-$d$ partition & $v=1+O(n^{-1/2})$ & total variation $\asymp n^{-1}$ & \cref{theorem:8} & \ref{sec:contacts}\\ \midrule
\multicolumn{5}{@{}l}{\emph{Distance between exit parameters at which their laws separate}}\\[2pt]
Full partition & $s\le s_*$ & $n^{-1/2}$ & \cref{theorem:5} & \ref{sec:detect}\\
Full partition & $s$ near $z$ & $n^{-1}$ & \cref{theorem:5,theorem:6} & \ref{sec:detect}, \ref{sec:poisson}\\
Last-row heights & $s\le s_*$ & at least $n^{-1/2}$ & \cref{corollary:height} & \ref{sec:heightsees}\\
Corner height & $v=1$, $s$ near $1$ & $n^{-1}$, by parity & \cref{corollary:height} & \ref{sec:heightsees}\\
\botrule
\end{tabular*}
\end{table}

\subsection{Ideas of the proofs}\label{sec:ideas}

\emph{Removing exit in layers.} By the horizontal Pieri rule, adding a random horizontal strip turns the wall with exit parameter $s$ into the wall with parameter $ts$, see \eqref{eq:33}. The strip raises each column by zero or one, and iteration along $s\to ts\to t^2s\to\cdots$ ends at pure injection. A given line moves in layer $r\ge1$ with probability at most $C_tt^r$, and a displacement of $k+1$ needs $k$ distinct layers $r\ge1$, which gives the factor $t^{1+2+\cdots+k}$ in \eqref{eq:5}.

\emph{Reading the layers backwards.} Given the partition after a layer, the positions of the added boxes can be sampled from right to left by the rule \eqref{eq:41}. At a bound pair the neighbouring gaps diverge, and the rule becomes a Markov kernel acting on the single integer $G_I$. This kernel maps the gap law at exit parameter $ts$ to the one at $s$ (\cref{lemma:5.4}), which determines $\pi_s$ from pure injection. It also gives the probability $b_v(st^r)$ that the top line moves in layer $r$, and the sum over $r$ is the current correction.

\emph{Separating reservoirs.} The second derivative in $s$ of the logarithm of the wall weight is of order $n$, which bounds the affinity from below. For the upper bound we look at a fixed number of last steps of the chain and find of order $n$ disjoint blocks of columns that are independent given the rest. In each block a ratio of four probabilities is an explicit function of the exit parameter (\cref{fig:fillings}). Near $s=z$ we pass from $Q_{ts}$ to $Q_s$ by removing one layer, which in each of order $n$ columns produces a forbidden odd multiplicity with probability of order $z-s$.

\emph{Contacts at fixed width.} With at most $d$ columns the lines are $d$ random walks, with a weight each time a small gap shrinks. Seen backwards in time from a contact, the gap is a walk conditioned to stay positive, and a harmonic function built from $H_m(1)$ gives the mean of its total weight and hence the constants.

\subsection{Relation to previous work}\label{sec:relation}

\emph{Fluctuations at the wall.} The theorems of \cite{He24} cover the same two-parameter reservoirs and give the one-point limit laws as functions of $\rho$. From \cite{He24} we take these laws at pure injection and the identification of the wall measure with the S6V height. This paper describes what happens at fixed $\rho$ and at order one. The Pfaffian methods behind the one-point limits come from the free-boundary Schur process \cite{BBNV18} and the identities of Imamura, Mucciconi and Sasamoto \cite{IMS26}. He and Wheeler \cite{HW25} treat processes with two free boundaries.

\emph{Line ensembles.} The critical and pinned half-space Airy line ensembles \cite{DY26,DSY26} and the convergence theorems \cite{DZh25,DDY26} describe curves after rescaling. The curves in \cite{DZh25,DDY26} are row lengths of a Pfaffian Schur process with one boundary parameter, whereas the level lines here are column lengths of a Hall--Littlewood process with two boundary parameters and general $t$. \cref{theorem:3} gives the law of the distance in a bound pair before scaling. Convergence of the whole rescaled ensemble for this process is open, and \cref{corollary:1.1} reduces it to pure injection. Pinning of the polymer path in the Gaussian phase is proved in \cite{DZ24,Gin24}.

\emph{Couplings.} Chen and Ding \cite[proof of Cor.~4.3]{CD26} couple the terminal partitions at $v=1$ with exit parameters $1$ and $t$ by one horizontal strip. This is the first layer of our construction at $v=s=1$; we iterate the step for every admissible reservoir, apply it to the whole chain and reverse it. The construction of couplings from skew Cauchy identities follows \cite{BM18,BP19}.

\emph{Algebra.} The coefficients $h_\lambda$ are those of Warnaar's two-parameter Littlewood identity \cite{War06}, whose proof applies the vertical Pieri rule twice to Macdonald's even-row identity \cite[Sec. 3.1]{War06}. Gavrilova and Korotkikh \cite{GK26} extend the identity to inhomogeneous spin functions. The processes belong to the half-space Macdonald processes of \cite{BBC20}, after \cite{BC14}.

\emph{Decimation.} At $t=0$, \cref{thm:decimation} is due to Baik and Rains, who state it in conjugate form for the even rows of a symmetrized Schur measure \cite[Sec. 7]{BR01a}. Forrester and Rains derive it at a principal specialization from Macdonald polynomials \cite[Sec. 3]{FR05} and study the corresponding random matrix ensembles \cite{FR01,FR04}. The Pieri argument of \cref{sec:decimation} covers every $0\le t<1$ and couples the wall with the whole pinned chain.

\emph{Stationary states.} Stationary half-space growth \cite{BFO20,BF22,BK24,FG25} and finite open exclusion \cite{DEHP93} describe the states that a boundary selects at late times; here, however, the system starts empty.

\subsection{Organization and notation}\label{sec:organization}

\cref{sec:model} fixes the model and the inputs from \cite{He24}. \cref{theorem:1,theorem:2,theorem:3} are proved in \cref{sec:coupling,sec:decimation,sec:gap}, respectively, and \cref{theorem:4} in \cref{sec:currents,app:exclusion}. \cref{sec:currents} also contains the separation of reservoirs, \cref{sec:width,app:kernel} treat fixed width, and \cref{app:examples} compares the theorems with exact finite sums and simulations.

Throughout, $c$ and $C$ denote positive constants that may change from line to line, with parameters they depend on stated or shown as subscripts. We write $f\asymp g$ if $cg\le f\le Cg$, and $X\preceq Y$ for stochastic domination, that is, $\mathbb{P}[X\ge k]\le\mathbb{P}[Y\ge k]$ for every $k$. \cref{tab:notation} lists the symbols used in more than one section.

\begin{table}[htbp]
\centering
\caption{Symbols used in more than one section.}\label{tab:notation}
\begin{tabular*}{\linewidth}{@{\extracolsep{\fill}}lll@{}}
\toprule
Symbol & Meaning & Defined in\\ \midrule
$a_j$, $t$ & spectral variables, left jump rate & \cref{sec:wall}\\
$v$, $s$, $z$ & density and exit parameters, maximum of $s$ & \eqref{eq:params}\\
$\mathfrak w_{u,v}$ & wall measure & \eqref{eq:1}\\
$P_s$, $Q_s$ & laws of the chain and of its last partition at $(-s,v)$ & \cref{sec:detect}\\
$L_i(j)$, $G_i$ & level lines, gaps at the wall & \cref{sec:wall}\\
$\odd(\lambda)$ & number of odd parts of $\lambda$ & \cref{sec:wall}\\
$\Delta_i(j)$ & displacement of line $i$ caused by exit & \cref{thm:exit}\\
$\mathfrak m_v$, $\sigma_a$, $\sigma_G(v)$ & limit and fluctuation constants of $L_1$ & \cref{sec:main}, \eqref{eq:26}\\
$(L_I,L_{I+1})$ & first bound pair & \cref{sec:main}\\
$\gamma_x$, $\mathrm{RS}_m(x)$, $\pi_s$ & laws on the nonnegative integers & \eqref{eq:2}, \eqref{eq:split}, \eqref{eq:6}\\
$\Lambda^{(r)}$, $e_i^{(r)}$, $s_r=st^r$ & layers, their bits and parameters & \cref{sec:reverse}\\
$b_v(d)$ & limiting probability that the top line moves in a layer & \eqref{eq:8}\\
$\mathcal A$, $\mathcal E$ & Hellinger affinity, support of $Q_z$ & \cref{sec:detect}\\
$\varsigma_n$, $\theta$, $V(y)$ & diffusive scale, tilt, Vandermonde product & \eqref{eq:60}, \cref{sec:density}\\
\botrule
\end{tabular*}
\end{table}

\section{The Hall--Littlewood chain and its particle interpretation}\label{sec:model}

\subsection{Hall--Littlewood symmetric functions}\label{sec:hl}

We use the Hall--Littlewood conventions of \cite[Ch. III]{Mac95}. The length of a partition is $\ell(\lambda)=\lambda_1'$. The $P_\lambda$ form a basis of the ring of symmetric functions, and $P_\lambda(x_1,\dots,x_n;t)=0$ if $\ell(\lambda)>n$. We need the following facts about $P_\lambda$ and the skew polynomials $P_{\lambda/\mu}$.

\emph{Branching} \cite[III.(5.14')]{Mac95}. For one variable, $P_{\lambda/\mu}(x;t)=\psi_{\lambda/\mu}(t)\,x^{|\lambda|-|\mu|}$ if $\lambda/\mu$ is a horizontal strip and $0$ otherwise, with

\begin{equation}
\psi_{\lambda/\mu}(t)=\prod_{i:\ m_i(\mu)=m_i(\lambda)+1}\bigl(1-t^{m_i(\mu)}\bigr).\label{eq:11}
\end{equation}

\emph{Vertical Pieri rule} \cite[III.(3.2)]{Mac95}. With $E_\beta(x)=\prod_i(1+\beta x_i)$,

\begin{equation}
\begin{gathered}
P_\kappa(x;t)\,E_\beta(x)=\sum_{\lambda}\varphi^*_{\lambda/\kappa}(t)\,\beta^{|\lambda/\kappa|}\,P_\lambda(x;t),\\
\varphi^*_{\lambda/\kappa}(t)=\prod_{i\ge1}\binom{\lambda_i'-\lambda_{i+1}'}{\lambda_i'-\kappa_i'}_t,
\end{gathered}\label{eq:12}
\end{equation}

the sum being over $\lambda\supseteq\kappa$ with $\lambda/\kappa$ a vertical strip, that is, $\lambda_i'\ge\kappa_i'\ge\lambda_{i+1}'$ for all $i$. We set $\varphi^*_{\lambda/\kappa}=0$ otherwise.

\emph{Horizontal Pieri rule} \cite[III.(5.7)]{Mac95}. With $\Pi_y(x)=\prod_i\frac{1-tx_iy}{1-x_iy}$,

\begin{equation}
\begin{gathered}
P_\kappa(x;t)\,\Pi_y(x)=\sum_{\lambda}\varphi_{\lambda/\kappa}(t)\,y^{|\lambda/\kappa|}\,P_\lambda(x;t),\\
\varphi_{\lambda/\kappa}(t)=\prod_{i:\ \lambda_i'=\kappa_i'+1,\ \lambda_{i+1}'=\kappa_{i+1}'}\bigl(1-t^{m_i(\lambda)}\bigr),
\end{gathered}\label{eq:13}
\end{equation}

the sum being over $\lambda\supseteq\kappa$ with $\lambda/\kappa$ a horizontal strip, that is, $\lambda_i'-\kappa_i'\in\{0,1\}$ for all $i$. We set $\varphi_{\lambda/\kappa}=0$ otherwise.

\emph{Common form.} We write both rules as $P_\kappa(x)\prod_iF(x_i,y)=\sum_\lambda B_{\lambda/\kappa}(y)P_\lambda(x)$, with $F(x,y)=(1-txy)/(1-xy)$, $B_{\lambda/\kappa}(y)=\varphi_{\lambda/\kappa}y^{|\lambda/\kappa|}$ for a \emph{horizontal step} and $F(x,y)=1+xy$, $B_{\lambda/\kappa}(y)=\varphi^*_{\lambda/\kappa}y^{|\lambda/\kappa|}$ for a \emph{vertical step}. Expanding $P_\kappa(X,a)\,\prod_{x\in X}F(x,y)\,F(a,y)$ in the basis $P_\mu(X)$ by the Pieri rule and by branching, in either order, gives the skew identity

\begin{equation}
\sum_\lambda B_{\lambda/\kappa}(y)\,P_{\lambda/\mu}(a;t)=F(a,y)\sum_\eta P_{\kappa/\eta}(a;t)\,B_{\mu/\eta}(y).\label{eq:14}
\end{equation}

\emph{Even-row Littlewood identity} \cite[III.5, Ex. 2]{Mac95}.

\begin{equation}
\sum_{\mu}P_{2\mu}(x;t)=\Phi_0(x):=\prod_i\frac1{1-x_i^2}\prod_{i<j}\frac{1-tx_ix_j}{1-x_ix_j}.\label{eq:15}
\end{equation}

\subsection{Boundary parameters and the reservoir}\label{sec:reservoir}

Let $v>0$ and let $(s,v)$ be as in \eqref{eq:params}. \cref{tab:he} translates these parameters into those of \cite{He24}. The model lives on the vertices $(x,y)$, $1\le x\le y$, with $x$ the column and $y$ the row. Each vertex has a left and a bottom input edge and a right and a top output edge, each carrying at most one arrow. Left edges of column one are occupied. A diagonal vertex $(y,y)$ has no neighbour below or to its right; we declare its bottom edge occupied exactly when its left edge is vacant, and its right edge occupied exactly when its top edge is vacant. This is the restriction to $x\le y$ of the quadrant model of \cite[Sec. 2.1]{He24}, in which reflection across the diagonal exchanges occupied and vacant edges. Vertices are sampled row by row, from left to right, with the probabilities in \cref{tab:vertex}, where

\begin{equation}
p_{xy}=\frac{1-a_xa_y}{1-ta_xa_y}\quad(x<y),\qquad
p_{yy}=\frac{1-a_y^2}{(1-sa_y)(1+va_y)}.\label{eq:17}
\end{equation}

\begin{table}[htbp]
\centering
\caption{Transition probabilities at the vertex $(x,y)$. An edge carries $1$ if it is occupied and $0$ if it is vacant.}\label{tab:vertex}
\begin{tabular*}{.86\linewidth}{@{\extracolsep{\fill}}cccc@{}}
\toprule
Input (left, bottom) & Output (right, top) & Bulk, $x<y$ & Diagonal, $x=y$\\ \midrule
$(0,0)$ & $(0,0)$ & $1$ & --\\
$(1,1)$ & $(1,1)$ & $1$ & --\\
$(1,0)$ & $(1,0)$ & $p_{xy}$ & $p_{yy}$\\
$(1,0)$ & $(0,1)$ & $1-p_{xy}$ & $1-p_{yy}$\\
$(0,1)$ & $(0,1)$ & $t\,p_{xy}$ & $sv\,p_{yy}$\\
$(0,1)$ & $(1,0)$ & $1-t\,p_{xy}$ & $1-sv\,p_{yy}$\\
\botrule
\end{tabular*}
\end{table}

The bulk rule is that of the stochastic six-vertex model \cite{GS92,BCG16}. On the diagonal the left and bottom inputs are always opposite. An arriving arrow is absorbed with probability $p_{yy}$, and a vacant left edge emits an arrow upward with probability $sv\,p_{yy}$. We write $h(x,y)$ for the number of occupied top edges at $(1,y),\dots,(x,y)$. In particular, $n-h(n,n)$ counts the vacant top edges of row $n$. As $a\to1$ a vacant top edge is an exclusion particle, absorption is entry and emission is exit. The inequality $p_{yy}\le1$ is equivalent to $(v-s)+(1-sv)a_y\ge0$, which holds throughout the range \eqref{eq:params}.

For half-line ASEP \cite{Lig75} with right rate $1$, left rate $t$, entry rate $\alpha>0$ and exit rate $\beta\ge0$, started empty, one has $sv=\beta/\alpha$ and \cite[Sec. 1.2]{He24}

\begin{equation}
v=\frac{1-t+\beta-\alpha+\sqrt{(1-t+\beta-\alpha)^2+4\alpha\beta}}{2\alpha}.\label{eq:18}
\end{equation}

Equivalently $\rho$ is the smallest solution in $[0,1]$ of $\alpha(1-\rho)-\beta\rho=(1-t)\rho(1-\rho)$, the balance between the boundary current and the bulk current at density $\rho$. Conversely, for $s<1$ the pair $(s,v)$ corresponds to the rates

\begin{equation}
\alpha_s=\frac{1-t}{(1-s)(1+v)},\qquad\beta_s=sv\,\alpha_s.\label{eq:19}
\end{equation}

At $v=s=1$ these rates are infinite, so \cref{theorem:6} concerns the lattice model and \cref{theorem:4} assumes $s<1$. The boundary condition of \cite{BBCW18} corresponds to the point $(u,v)=(-1,1)$, where the weight is carried by partitions with all $m_i$ even.

\begin{table}[htbp]
\centering
\caption{Parameters and inputs from \cite{He24}. The hypotheses $q,t,t\nu\in[0,1)$ there include zero exit rate \cite[Rem. 4.6]{He24}. The laws at large $n$ and large $T$ are used at pure injection.}\label{tab:he}
\begin{tabular*}{\linewidth}{@{\extracolsep{\fill}}lccccc@{}}
\toprule
Here & $t$ & $v$ & $s$ & $sv$ & time $T$\\
In \cite{He24} & $q$ & $\nu^{-1}$ & $t\nu$ & $t$ & $\tau/(1-q)$\\
\botrule
\end{tabular*}

\medskip
\begin{tabular*}{\linewidth}{@{\extracolsep{\fill}}lll@{}}
\toprule
Input & Source & Used in\\ \midrule
Last-row identity \eqref{eq:24} & Thm. 2.5, Rem. 2.9 & all statements on the height\\
First line of \eqref{eq:25} at one $v_0<1$ & Thm. 1.4 & \cref{lemma:5.1}\\
Speeds in \eqref{eq:25} & Thm. 1.4 & \cref{lemma:5.2}\\
Second and third lines of \eqref{eq:25} & Thm. 1.4 & \cref{thm:critical,thm:detach}\\
Exclusion limit at fixed $T$ & proof of Cor. 4.5 & \cref{app:exclusion}, Step 1\\
Speeds \eqref{eq:52} & centring in Thm. 1.1 & \cref{app:exclusion}, Step 2\\
\botrule
\end{tabular*}
\end{table}

\begin{lemma}[{positivity and normalization}]\label{lemma:2.1}
If $v>0$, $u\ge-v$ and $uv\ge-1$, in particular in the range \eqref{eq:params}, then $h_\lambda(u,v;t)\ge0$ for all $\lambda$, and

\begin{equation}
Z_{u,v}(a)=\sum_\lambda h_\lambda(u,v;t)P_\lambda(a;t)=\prod_{i=1}^n(1+ua_i)(1+va_i)\,\Phi_0(a).\label{eq:20}
\end{equation}

\end{lemma}

\begin{proof}
The $t$-Pascal rule gives the recurrence, for $m\ge1$,

\begin{equation}
H_{m+1}(x)=(1+x)H_m(x)-x(1-t^m)H_{m-1}(x),\qquad H_0=1,\ H_1=1+x.\label{eq:21}
\end{equation}

If $x\ge0$ all terms of $H_m(x)$ are non-negative. If $-1\le x<0$ then $1+x\ge0$ and $-x>0$, so $H_m(x)\ge0$ by induction. The arguments in \eqref{eq:1} are $u/v\ge-1$ and $uv\ge-1$. The value \eqref{eq:20} is Warnaar's identity \cite[Thm. 1.1]{War06}; see \cref{sec:factor}. The series converges absolutely because its terms are non-negative and the right side of \eqref{eq:20} is finite.
\end{proof}

\subsection{The half-space Hall--Littlewood process and its level lines}\label{sec:chain}

The half-space Hall--Littlewood process assigns to each sequence $\varnothing=\lambda^{(0)}\prec\lambda^{(1)}\prec\cdots\prec\lambda^{(n)}$, each $\lambda^{(j)}/\lambda^{(j-1)}$ a horizontal strip, the probability

\begin{equation}
\begin{gathered}
\mathbb{P}\bigl[\lambda^{(1)},\dots,\lambda^{(n)}\bigr]\\
=\frac1{Z_{u,v}(a)}\prod_{j=1}^n\psi_{\lambda^{(j)}/\lambda^{(j-1)}}(t)\,a_j^{|\lambda^{(j)}|-|\lambda^{(j-1)}|}\cdot h_{\lambda^{(n)}}(u,v;t).
\end{gathered}\label{eq:22}
\end{equation}

We call it the \emph{ascending chain with wall $(u,v)$}. By the branching rule \eqref{eq:11} the marginal of $\lambda^{(n)}$ is $\mathfrak w_{u,v}$. More generally, let $\nu$ be a law on partitions of length at most $n$. An ascending chain with terminal law $\nu$ is obtained by drawing $\lambda^{(n)}$ from $\nu$ and then running the backward Markov chain with links

\begin{equation}
p^{\downarrow}_j(\kappa,\eta)=\frac{P_{\kappa/\eta}(a_j;t)\,P_\eta(a_1,\dots,a_{j-1};t)}{P_\kappa(a_1,\dots,a_j;t)},\qquad j=n,n-1,\dots,1.\label{eq:23}
\end{equation}

In terms of lines, \eqref{eq:22} has two kinds of interaction. In the bulk, the weight acquires a factor $1-t^{m}$ each time a gap $L_i-L_{i+1}$ shrinks from $m$ to $m-1$, by \eqref{eq:11}. This is the Hall--Littlewood Gibbs interaction of \cite{CD18}. At the wall, $h_{\lambda^{(n)}}$ is a product of weights of the gaps $G_i$, with one form for odd $i$ and another for even $i$. The links \eqref{eq:23} do not involve $(u,v)$, so all dependence on the reservoir enters through the single partition $\lambda^{(n)}\sim\mathfrak w_{u,v}$.

The connection with the particle model is an identity of He \cite[Thm. 2.5 and Rem. 2.9]{He24}. For the half-space S6V model of \cref{sec:reservoir} the height along the last row satisfies

\begin{equation}
\bigl(h(j,n)\bigr)_{1\le j\le n}\overset{d}{=}\bigl(L_1(j)\bigr)_{1\le j\le n}.\label{eq:24}
\end{equation}

At fixed $n$ the identity extends to $s=1$ or $sv=1$, since both sides are rational in $(s,v)$. For the right side, the unnormalized sum in \eqref{eq:22} is a polynomial in $u,v$, because $\ell(\lambda)\le n$, the coefficients of $h_\lambda$ are bounded for fixed $n,t$, and $\sum_\lambda P_\lambda(a)=Z_{0,1}(a)<\infty$. The denominators in \eqref{eq:17} and \eqref{eq:20} stay positive throughout \eqref{eq:params}.

\subsection{One-point asymptotics of the wall height}

Take $a_i\equiv a\in(0,1)$, with $\mathfrak m_1$ and $\sigma_a$ as in \cref{sec:main}. For reservoirs with $s<1$ and $sv<1$, as $n\to\infty$ \cite[Thm. 1.4]{He24},

\begin{equation}
\begin{aligned}
v<1:&\quad \mathbb{P}\Bigl[\tfrac{L_1(n)-\mathfrak m_1n}{\sigma_an^{1/3}}\le x\Bigr]\to F_{\mathrm{GSE}}(x),\\
v=1:&\quad \mathbb{P}\Bigl[\tfrac{L_1(n)-\mathfrak m_1n}{\sigma_an^{1/3}}\le x\Bigr]\to F_{\mathrm{GOE}}(x),\\
v>1:&\quad \tfrac{L_1(n)-\mathfrak m_vn}{\sigma_G(v)n^{1/2}}\Rightarrow\mathcal N(0,1),
\end{aligned}\label{eq:25}
\end{equation}

where, for $v\ge1$,

\begin{equation}
\begin{gathered}
\mathfrak m_v=\frac{2a^2+a(v+v^{-1})}{(1+av)(1+a/v)},\\
\sigma_G(v)^2=\frac{a(1-a^2)(v-v^{-1})}{(1+av)^2(1+a/v)^2}.
\end{gathered}\label{eq:26}
\end{equation}

We use these laws at pure injection. At $v=1$ the first formula gives $\mathfrak m_1=2a/(1+a)$, and a direct subtraction gives \eqref{eq:7}. So $L_1$ grows strictly faster for $\rho<1/2$ than for $\rho\ge1/2$, where its speed does not depend on $\rho$. This difference of speeds is the asymptotic input to the gap law.

\section{Coupling the entire growth process by Pieri steps}\label{sec:coupling}

A Pieri step adds a random strip to a partition and changes one boundary parameter of the wall measure. One vertical step raises $v$ from zero, which is injection, and a sequence of horizontal steps lowers $s$ to zero, which removes exit. We first prove these two facts for the wall, then extend each step to the whole chain, and finally reverse a horizontal step.

\subsection{Warnaar's factorization of the boundary weight}\label{sec:factor}

\begin{proposition}[{vertical factorization}]\label{proposition:3.1}
\cite[Sec. 3.1]{War06} For every partition $\lambda$ and all $u,v$,

\begin{equation}
\begin{gathered}
h_\lambda(u,v;t)=\sum_{\kappa}\varphi^*_{\lambda/\kappa}(t)\,u^{|\lambda/\kappa|}\,v^{\odd(\kappa)},\\
 v^{\odd(\kappa)}=\sum_{\mu}\varphi^*_{\kappa/2\mu}(t)\,v^{|\kappa/2\mu|},
\end{gathered}\label{eq:27}
\end{equation}

and the second sum has exactly one nonzero coefficient $\varphi^*_{\kappa/2\mu}$, which equals one.

\end{proposition}

\begin{proof}
We give Warnaar's argument in terms of columns because both steps are used again. The partition $2\mu$ below is obtained from $\kappa$ by rounding every part down to an even number.

\emph{Step 1. A vertical strip above a pinned partition.} Let $\kappa$ be any partition and suppose $\kappa/2\mu$ is a vertical strip. The columns of $2\mu$ satisfy $(2\mu)_{2j-1}'=(2\mu)_{2j}'=\mu_j'$. The vertical-strip condition $\kappa_i'\ge(2\mu)_i'\ge\kappa_{i+1}'$ for $i=2j-1$ and $i=2j$ reads

\begin{equation}
\kappa_{2j-1}'\ge\mu_j'\ge\kappa_{2j}',\qquad \kappa_{2j}'\ge\mu_j'\ge\kappa_{2j+1}'.\label{eq:28}
\end{equation}

The two inner inequalities force $\mu_j'=\kappa_{2j}'$. Conversely $\mu_j':=\kappa_{2j}'$ defines a partition $\mu=\mu(\kappa)$ satisfying \eqref{eq:28}. So for every $\kappa$ there is exactly one $\mu$ with $\kappa/2\mu$ a vertical strip, and

\begin{equation}
|\kappa/2\mu|=\sum_{j\ge1}\bigl(\kappa_{2j-1}'-\kappa_{2j}'\bigr)=\sum_{i\ \mathrm{odd}}m_i(\kappa)=\odd(\kappa).\label{eq:29}
\end{equation}

The coefficient is $\varphi^*_{\kappa/2\mu}=\prod_i\binom{m_i(\kappa)}{\kappa_i'-(2\mu)_i'}_t$. For $i=2j-1$ the lower index is $\kappa_{2j-1}'-\kappa_{2j}'=m_i(\kappa)$, for $i=2j$ it is $0$, so every factor is $1$. This proves the second identity in \eqref{eq:27}.

\emph{Step 2. A second vertical strip.} Fix $\lambda$. Vertical strips $\lambda/\kappa$ are parametrized by $d_i=\lambda_i'-\kappa_i'\in\{0,\dots,m_i(\lambda)\}$, chosen freely for each $i$, because $\lambda_i'\ge\kappa_i'\ge\lambda_{i+1}'$ is the only constraint. Then $m_i(\kappa)=m_i(\lambda)-d_i+d_{i+1}$ and

\begin{equation}
\odd(\kappa)=\sum_{i\ \mathrm{odd}}\bigl(m_i(\lambda)-d_i\bigr)+\sum_{i\ \mathrm{even}}d_i,\qquad |\lambda/\kappa|=\sum_id_i.\label{eq:30}
\end{equation}

Therefore, writing $m_i=m_i(\lambda)$,

\begin{equation}
\begin{gathered}
\sum_\kappa\varphi^*_{\lambda/\kappa}u^{|\lambda/\kappa|}v^{\odd(\kappa)}\\
=\prod_{i\ \mathrm{odd}}\sum_{d=0}^{m_i}\binom{m_i}{d}_tu^{d}v^{m_i-d}\prod_{i\ \mathrm{even}}\sum_{d=0}^{m_i}\binom{m_i}{d}_t(uv)^{d}=h_\lambda(u,v;t).
\end{gathered}\label{eq:31}
\end{equation}
\end{proof}

Applying the vertical Pieri rule \eqref{eq:12} to each term of the even-row identity \eqref{eq:15}, first with $\beta=v$ and then with $\beta=u$, and using \eqref{eq:27}, one obtains Warnaar's identity

\begin{equation}
E_u(x)E_v(x)\,\Phi_0(x)=\sum_\lambda h_\lambda(u,v;t)P_\lambda(x;t),\label{eq:32}
\end{equation}

and hence the normalization \eqref{eq:20}. At $(u,v)=(0,0)$, $(0,1)$ and $(-1,1)$ it reduces to Macdonald's three Littlewood identities \cite[III.5, Ex. 1--3]{Mac95}. In the same way, multiplying \eqref{eq:32} by $\Pi_d(x)$ and using $E_{-d}(x)\Pi_d(x)=E_{-td}(x)$ together with the horizontal Pieri rule \eqref{eq:13} gives, by linear independence of the $P_\lambda$,

\begin{equation}
h_\lambda(-td,v;t)=\sum_{\kappa}h_\kappa(-d,v;t)\,\varphi_{\lambda/\kappa}(t)\,d^{|\lambda/\kappa|}.\label{eq:33}
\end{equation}

The sum is finite for each $\lambda$, since it runs over $\kappa\subseteq\lambda$.

\subsection{One Pieri step along a chain}

The identities \eqref{eq:27} and \eqref{eq:33} relate wall measures. To couple chains we use a standard construction, see \cite{BM18} for the Hall--Littlewood setting. Write $A_j=(a_1,\dots,a_j)$. Fix a step type, horizontal or vertical, with its pair $(F,B)$ from \cref{sec:hl} and a parameter $y\ge0$, with $ya_b<1$ for a horizontal step. By the Pieri rule,

\begin{equation}
K_j(\kappa,\lambda)=\frac{B_{\lambda/\kappa}(y)\,P_\lambda(A_j;t)}{P_\kappa(A_j;t)\prod_{b\le j}F(a_b,y)}\label{eq:34}
\end{equation}

is a Markov kernel on partitions of length at most $j$.

\begin{lemma}[{one step along a chain}]\label{lemma:3.2}
Let $(\kappa^{(j)})_{0\le j\le n}$ be an ascending chain with terminal law $\nu$. On an extension of its probability space there is a sequence $(\lambda^{(j)})_{0\le j\le n}$ with the following properties.

\begin{lemparts}
\item\label{lem:strip} $\lambda^{(j)}\supseteq\kappa^{(j)}$ and $\lambda^{(j)}/\kappa^{(j)}$ is a strip of the type of the step, for every $j$.

\item\label{lem:terminal} $(\lambda^{(j)})$ is an ascending chain with terminal law $\nu K_n$.

\item\label{lem:innovation} $|\lambda^{(j)}|-|\kappa^{(j)}|=\sum_{b\le j}J_b$, where the variables $J_1,\dots,J_n$ are mutually independent and independent of $(\kappa^{(j)})$. The generating function $\mathbb{E}[\zeta^{J_b}]$ is $F(a_b,\zeta y)/F(a_b,y)$.
\end{lemparts}
\end{lemma}

\begin{proof}
Let $F(a_j,\zeta y)=\sum_{k\ge0}f_k^{(j)}\zeta^k$, with $f_k^{(j)}=0$ for $k<0$, so that $\mathbb{P}[J_j=k]=f_k^{(j)}/F(a_j,y)$. Set $\lambda^{(0)}=\varnothing$ and construct $\lambda^{(j)}$ recursively. Given $\eta=\kappa^{(j-1)}$, $\kappa=\kappa^{(j)}$, $\mu=\lambda^{(j-1)}$ and an independent draw of $J_j$, choose $\lambda=\lambda^{(j)}$ with probability proportional to

\begin{equation}
B_{\lambda/\kappa}(y)\,P_{\lambda/\mu}(a_j;t)\qquad\text{among }\lambda\text{ with }|\lambda|-|\kappa|=|\mu|-|\eta|+J_j.\label{eq:35}
\end{equation}

Since $B_{\lambda/\kappa}(\zeta y)=\zeta^{|\lambda/\kappa|}B_{\lambda/\kappa}(y)$, the coefficient of $\zeta^h$ in the skew identity \eqref{eq:14} with $y$ replaced by $\zeta y$ reads

\begin{equation}
\sum_{\lambda:\,|\lambda|-|\kappa|=h}B_{\lambda/\kappa}(y)P_{\lambda/\mu}(a_j)=\sum_\eta P_{\kappa/\eta}(a_j)\,B_{\mu/\eta}(y)\,f^{(j)}_{h-|\mu|+|\eta|}.\label{eq:36}
\end{equation}

The left side is the normalizer of the rule \eqref{eq:35}. It is positive whenever the conditioning data have positive probability, because the term of the right side with the actual $\eta$ is positive.

We prove by induction on $j$ the statement $(\mathrm S_j)$ that conditionally on $\kappa^{(j)}=\kappa$ and on $(\kappa^{(i)})_{i>j}$, the sequence $(\lambda^{(0)},\dots,\lambda^{(j)})$ is an ascending chain with terminal law $K_j(\kappa,\cdot)$. Suppose that $(\mathrm S_{j-1})$ holds. An ascending chain is a Markov chain in both directions, so given $\kappa^{(j)}=\kappa$ and the later states, $\kappa^{(j-1)}=\eta$ has probability $p^{\downarrow}_j(\kappa,\eta)$, and then $\lambda^{(j-1)}=\mu$ has probability $K_{j-1}(\eta,\mu)$. Fix $\mu,\lambda$ and $h=|\lambda|-|\kappa|$. Multiply these two probabilities by $f^{(j)}_{h-|\mu|+|\eta|}/F(a_j,y)$ and the normalized weight \eqref{eq:35}. On summing over $\eta$, identity \eqref{eq:36} cancels the normalizer exactly. Suppressing the later states in the conditioning gives

\begin{equation}
\begin{gathered}
\mathbb{P}[\lambda^{(j-1)}=\mu,\lambda^{(j)}=\lambda\mid\kappa^{(j)}=\kappa]\\
=\frac{P_\mu(A_{j-1})\,B_{\lambda/\kappa}(y)\,P_{\lambda/\mu}(a_j)}{P_\kappa(A_j)\prod_{b\le j}F(a_b,y)},
\end{gathered}\label{eq:37}
\end{equation}

since $p^{\downarrow}_j(\kappa,\eta)K_{j-1}(\eta,\mu)=P_{\kappa/\eta}(a_j)B_{\mu/\eta}(y)P_\mu(A_{j-1})/(P_\kappa(A_j)\prod_{b<j}F(a_b,y))$. The right side of \eqref{eq:37} equals $K_j(\kappa,\lambda)\,p^{\downarrow}_j(\lambda,\mu)$. The earlier states $\lambda^{(i)}$, $i<j-1$, are unused by the rule and, by $(\mathrm S_{j-1})$, form an ascending chain below $\mu$ whatever $\eta$ is. This proves $(\mathrm S_j)$ from the trivial base case at $j=0$. At $j=n$, averaging over $\kappa$ gives the asserted chain law. The support of $B_{\lambda/\kappa}$ enforces the strip condition, and the size identity holds by construction.
\end{proof}

\subsection{Injection from a pinned wall}

\begin{proof}[{Proof of \cref{thm:injection}}]
Apply \cref{lemma:3.2} with a vertical step of parameter $y=v$ to the ascending chain with the pinned wall. The terminal law of the new chain is

\begin{equation}
\begin{gathered}
\sum_\mu\frac{P_{2\mu}(A_n)}{Z_{0,0}}\cdot\frac{\varphi^*_{\lambda/2\mu}v^{|\lambda/2\mu|}P_\lambda(A_n)}{P_{2\mu}(A_n)\prod_b(1+va_b)}\\
=\frac{v^{\odd(\lambda)}P_\lambda(A_n)}{Z_{0,v}}=\mathfrak w_{0,v}(\lambda),
\end{gathered}\label{eq:38}
\end{equation}

by the second identity in \eqref{eq:27} and the normalization \eqref{eq:20}. So the new chain is the ascending chain with wall $(0,v)$. At every time $j$ the shape $\lambda^{(j)}/\kappa^{(j)}$ is a vertical strip, which is the interlacing \eqref{eq:3}. The variables $J_j$ have generating function $(1+\zeta va_j)/(1+va_j)$. They are Bernoulli with parameters $va_j/(1+va_j)$, independent of the pinned chain.
\end{proof}

\subsection{Removing exit along the chain}

\begin{proof}[{Proof of \cref{thm:exit}}]
Let $s_r=st^r$. By \eqref{eq:33} and \eqref{eq:20}, a horizontal step with parameter $y=d$ maps the wall measure $\mathfrak w_{-d,v}$ to $\mathfrak w_{-td,v}$. All the weights involved are non-negative, since $s_r\le s\le\min(v,1/v)$. Starting from the chain $C^{(0)}$ with wall $(-s,v)$, let $C^{(r+1)}$ be obtained from $C^{(r)}$ by \cref{lemma:3.2} with a horizontal step of parameter $s_r$ and variables $J^{(r)}_1,\dots,J^{(r)}_n$ that are independent of the earlier steps. We call this step \emph{layer} $r$. Then $C^{(r)}$ is the ascending chain with wall $(-s_r,v)$, the chains increase with $r$, and each step raises each column at each time by at most one.

Layer $r$ changes nothing if and only if $J^{(r)}_b=0$ for all $b$, which has probability $\prod_b(1-a_bs_r)/(1-ta_bs_r)$. By independence the probability that no layer $r\ge M$ changes anything is

\begin{equation}
\prod_{r\ge M}\prod_{b=1}^n\frac{1-a_bst^r}{1-a_bst^{r+1}}=\prod_{b=1}^n\bigl(1-sa_bt^M\bigr).\label{eq:39}
\end{equation}

Almost surely only finitely many layers change the chain. Their limit has wall $(0,v)$ by pointwise convergence of \eqref{eq:22} as $s_r\to0$. On the event in \eqref{eq:39} every column at every time has risen by at most $M$, proving \eqref{eq:4}.

By \cref{lem:innovation}, $\sum_i\Delta_i(j)=\sum_r\sum_{b\le j}J^{(r)}_b$, and the increment at time $j$ has generating function $\prod_{r\ge0}F(a_j,\zeta s_r)/F(a_j,s_r)=(1-sa_j)/(1-\zeta sa_j)$. If $t=0$ only layer $0$ changes the chain.
\end{proof}

\begin{proof}[{Proof of \cref{corollary:1.1}}]
In the coupling of \cref{thm:exit} with $M=\lceil2\log n/\log(1/t)\rceil$ (and $M=1$ if $t=0$), the bound \eqref{eq:4} gives $\sup_{i,j}|L_i^{0,v}(j)-L_i^{-s,v}(j)|\le M$ except on an event of probability at most $st^M\sum_ba_b\le1/n$. On the complementary event $\sup_{i,x}|\ell^{n,0}_i(x)-\ell^{n,s}_i(x)|\le M/\sigma_n$, and the deterministic bound tends to zero.
\end{proof}

\subsection{Reversing one strip and controlling a wall column}\label{sec:reverse}

The bound \eqref{eq:4} concerns all lines at once and grows with $n$. For a single line at the wall we look at the layers in reverse. Given the partition after a layer, the box added to column $i$ depends only on the multiplicity $m_i$ and on the box added to column $i+1$. This bounds its probability by a constant times $t^r$, whatever the size of the system.

\begin{proof}[{Proof of \cref{thm:column}}]
Let $\Lambda^{(r)}$ be the terminal partition of $C^{(r)}$, and $e^{(r)}_i=(\Lambda^{(r+1)})_i'-(\Lambda^{(r)})_i'\in\{0,1\}$, so that $\Delta_i(n)=\sum_{r\ge0}e^{(r)}_i$. We call $e_i^{(r)}$ a \emph{bit}, and a \emph{mark} if it equals one.

\emph{The terminal partitions form a Markov chain in $r$.} By the statement $(\mathrm S_n)$ in the proof of \cref{lemma:3.2}, given $\Lambda^{(r)}$ and $\Lambda^{(r+1)}$ the earlier states of $C^{(r+1)}$ are an ascending chain below $\Lambda^{(r+1)}$. By induction on $r$ the same holds given $\Lambda^{(0)},\dots,\Lambda^{(r+1)}$, so $\Lambda^{(r+2)}$ depends on the past only through $\Lambda^{(r+1)}$, with transition kernel $K_n$. Reversing, given $\Lambda^{(r+1)}=\lambda$ and all later partitions, $\Lambda^{(r)}=\kappa$ has probability proportional to

\begin{equation}
\begin{gathered}
h_\kappa(-d,v;t)\;d^{\sum_ie_i}\prod_{i:\,e_i=1,\ e_{i+1}=0}\bigl(1-t^{m_i(\lambda)}\bigr),\\
 d=s_r,\quad m_i(\kappa)=m_i(\lambda)-e_i+e_{i+1},
\end{gathered}\label{eq:40}
\end{equation}

where $e_i=\lambda_i'-\kappa_i'$.

\emph{One bit.} The powers of $v$ in \eqref{eq:40} distribute over individual bits. Write $x_i=d/v$ for odd $i$ and $x_i=dv$ for even $i$. With $m=m_i(\lambda)$ and $f=e_{i+1}$, the factor depending on a choice $e_i=e$ is

\begin{equation}
\begin{gathered}
W_i(e,f)=x_i^e H_{m-e+f}(-x_i)(1-t^m)^{e(1-f)},\\
 \sum_{e=0}^1 W_i(e,f)=H_m(-tx_i).
\end{gathered}\label{eq:41}
\end{equation}

Here and below $H_{-1}=0$ and $0^0=1$. For $f=0$ the sum is the $t$-Pascal identity $H_m(-tx)=H_m(-x)+x(1-t^m)H_{m-1}(-x)$. For $f=1$ use \eqref{eq:21}. The sum is independent of $f$. Summing out the bits from the left therefore gives an exact sampling rule from right to left. The bits are zero beyond the last column, and $e_i=e$ is chosen with probability $W_i(e,f)/H_m(-tx_i)$ given the bits to its right. A negative resulting multiplicity has weight zero.

For $0\le x\le q<1$, recurrence \eqref{eq:21} gives $(q;t)_\infty\le H_m(-x)\le1$. Indeed each next value is bounded below by the smaller of its two predecessors times $1-xt^m$, and the upper bound follows by induction. In layer $r\ge1$ we have $x_i\le t^r$. The numerator for a mark in \eqref{eq:41} is at most $x_i$ and the denominator is at least $(t;t)_\infty$, uniformly in the bit on the right. Thus with $C_t=(t;t)_\infty^{-1}+(1-t^2)^{-1}$ the sampling rule gives

\begin{equation}
\mathbb{P}[e_i^{(r)}=1\mid\Lambda^{(r+1)},\Lambda^{(r+2)},\dots]
 \le C_t t^r.\label{eq:42}
\end{equation}

\emph{Several marks.} If $\Delta_i(n)\ge k+1$ there are $k$ layers $1\le r_1<\dots<r_k$ with $e^{(r_j)}_i=1$. Conditioning successively on the later layers and using \eqref{eq:42} each time, the probability of marks at given layers is at most $C_t^kt^{r_1+\dots+r_k}$. Summing over $r_1<\dots<r_k$ gives the first bound in \eqref{eq:5}, since $\sum t^{r_1+\dots+r_k}=t^{k(k+1)/2}/(t;t)_k$. For the supremum over $i$, keep the unconditional expectation of the mark in layer $r_k$. By \cref{lem:innovation}, $\sum_i\mathbb{E}[e^{(r)}_i]=\sum_b(1-t)a_bs_r/((1-a_bs_r)(1-ta_bs_r))\le nt^r/(1-t^2)$ for $r\ge1$. Summing over $i$ the bound $C_t^{k-1}t^{r_1+\dots+r_{k-1}}\,\mathbb{E}[e_i^{(r_k)}]$ and then over the layers gives the second bound, since $1/(1-t^2)\le C_t$.
\end{proof}

\section{Decimation and monotonicity at the wall}\label{sec:decimation}

Injection adds boxes to odd columns only, so the even lines keep their positions at the pinned wall. This gives parts (a) and (b) of \cref{theorem:2}, while for the other two parts we compare two walls through a common larger partition.

\begin{proof}[{Proof of \cref{thm:decimation}}]
Take $j=n$ in the coupling of \cref{thm:injection}. Then $\lambda\sim\mathfrak w_{0,v}$ and $2\mu\sim\mathfrak w_{0,0}$ with $\lambda/2\mu$ a vertical strip. By \eqref{eq:28}, $\lambda_{2j}'=\mu_j'$ for every $j$, almost surely. Under the pinned wall, $(2\mu)_{2j-1}'=\mu_j'$. Hence

\begin{equation}
\bigl(L_2,L_4,\dots\bigr)\big|_{\mathfrak w_{0,v}}=\bigl(\mu_1',\mu_2',\dots\bigr)\overset{d}{=}\bigl(L_1,L_3,\dots\bigr)\big|_{\mathfrak w_{0,0}}.\label{eq:43}
\end{equation}
\end{proof}

\begin{proof}[{Proof of \cref{thm:sum}}]
By \eqref{eq:29}, $\odd(\lambda)=|\lambda/2\mu|$, which by \cref{thm:injection} is a sum of independent Bernoulli variables with parameters $va_i/(1+va_i)$, independent of the pinned chain and in particular of $\mu$.
\end{proof}

The remaining statements rest on the expansion \eqref{eq:31}, in which the boxes removed from different columns are independent given the multiplicities. For $m\ge0$ and $x>0$ the \emph{Rogers--Szeg\H{o} law} $\mathrm{RS}_m(x)$ on $\{0,\dots,m\}$ has masses
\begin{equation}
\mathrm{RS}_m(x)\{k\}=\binom mk_t\frac{x^k}{H_m(x)}.\label{eq:split}
\end{equation}
For $x<1$ its limit as $m\to\infty$ is the law $\gamma_x$ of \eqref{eq:2}.

\begin{lemma}[{splitting}]\label{lemma:4.1}
Let $v,w>0$, let $\kappa\sim\mathfrak w_{0,v}$, and let $\lambda$ be obtained from $\kappa$ by a vertical step of parameter $w$, so that $\lambda\sim\mathfrak w_{w,v}$. Conditionally on $\lambda$, the deletions $d_i=\lambda_i'-\kappa_i'$, $i\ge1$, are independent, and

\begin{equation}
d_i\sim \mathrm{RS}_{m_i(\lambda)}(x_i),\qquad x_i=w/v\ \ (i\ \text{odd}),\qquad x_i=wv\ \ (i\ \text{even}).\label{eq:44}
\end{equation}

Moreover $m_i(\lambda)-d_i\sim \mathrm{RS}_{m_i(\lambda)}(1/x_i)$, and $\mathfrak w_{w,v}=\mathfrak w_{v,w}$.

\end{lemma}

\begin{proof}
The joint weight of $(\kappa,\lambda)$ is $v^{\odd(\kappa)}\varphi^*_{\lambda/\kappa}w^{|\lambda/\kappa|}P_\lambda(a)$. By \eqref{eq:30} and \eqref{eq:31}, at fixed $\lambda$ it is a product over $i$ of $\binom{m_i}{d_i}_tx_i^{d_i}$, up to a factor depending on $\lambda$. The law of the complement follows from $\binom mk_t=\binom m{m-k}_t$, and the symmetry from that of $v^mH_m(u/v)=\sum_k\binom mk_tu^kv^{m-k}$.
\end{proof}

\begin{lemma}[{order and limit of a split}]\label{lemma:4.2}
\begin{lemparts}
\item\label{lem:order} For every $m\ge0$, $\mathrm{RS}_m(x)$ is stochastically increasing in $x>0$.
\item\label{lem:dominance} For $0<x<1$, $\mathrm{RS}_m(x)\preceq\gamma_x$, and $\mathrm{RS}_m(x)\to\gamma_x$ in total variation as $m\to\infty$.
\end{lemparts}
\end{lemma}

\begin{proof}
The ratio $\mathrm{RS}_m(x')\{k\}/\mathrm{RS}_m(x)\{k\}$ is proportional to $(x'/x)^k$, which is increasing in $k$ if $x'>x$. A monotone likelihood ratio implies stochastic order. For $0<x<1$ the ratio $\mathrm{RS}_m(x)\{k\}/\gamma_x(k)$ is proportional to $(t;t)_k\binom mk_t=(t;t)_m/(t;t)_{m-k}$ for $k\le m$ and vanishes for $k>m$. It is non-increasing in $k$. Finally $\binom mk_t\uparrow1/(t;t)_k$ for fixed $k$, and $H_m(x)\to1/(x;t)_\infty$ by dominated convergence and Euler's identity. Pointwise convergence of probability masses implies total variation convergence.
\end{proof}

\begin{proof}[{Proof of \cref{thm:monotone}}]
Let $0<v<w$ and let $\lambda\sim\mathfrak w_{w,v}=\mathfrak w_{v,w}$. By \cref{lemma:4.1} applied twice, deleting from $\lambda$ independent numbers of boxes with parameters $(w/v,wv)$ on (odd, even) columns gives $\kappa\sim\mathfrak w_{0,v}$, and deleting with parameters $(v/w,vw)$ gives $\mu\sim\mathfrak w_{0,w}$. Couple the two deletions column by column through a common uniform variable. On even columns the parameters agree, so $\kappa_{2j}'=\mu_{2j}'$. On odd columns $w/v>v/w$, so by \cref{lem:order} more is deleted for $\kappa$, giving $\kappa_{2j-1}'\le\mu_{2j-1}'$. The case $v=0$ is \cref{thm:injection}.
\end{proof}

\begin{proof}[{Proof of \cref{thm:pairs}}]
For $v=0$ the gaps vanish. Otherwise take $w=1$ in \cref{lemma:4.1} and let $m_i=m_i(\lambda)$. The gaps of $\kappa$ are $m_i(\kappa)=(m_i-d_i)+d_{i+1}$. If $v<1$ and $i=2j-1$, then $m_i-d_i\sim \mathrm{RS}_{m_i}(v)$ and $d_{i+1}\sim \mathrm{RS}_{m_{i+1}}(v)$. By \cref{lem:dominance} both are dominated by $\gamma_v$. If $v>1$ and $i=2j$, then $m_i-d_i\sim \mathrm{RS}_{m_i}(1/v)$ and $d_{i+1}\sim \mathrm{RS}_{m_{i+1}}(1/v)$, both dominated by $\gamma_{1/v}$. For different $j$ the pairs of columns involved are disjoint, and all the deletions are conditionally independent. Coupling each summand with a variable of law $\gamma_v$ or $\gamma_{1/v}$ through its own uniform variable gives the dominating independent family.
\end{proof}

\section{The first bound pair and its displacement}\label{sec:gap}

Take $a_i\equiv a$, and write $\mathbb{P}_{0,v}$ for probabilities under $\mathfrak w_{0,v}$. The gaps $G_1$ and $G_2$ diverge at criticality for the following reason. Two walls with different densities can be obtained from one partition $\lambda$ by deleting boxes, and if lines of the two walls have different speeds, the gaps of $\lambda$ between them must grow linearly in $n$. By monotonicity in $v$ the gap next to a bound pair also diverges away from criticality. The bound gap then decouples from the rest of the partition, and its law can be computed.

\subsection{The pinned height and divergence of the critical gaps}

\begin{lemma}[{pinned height}]\label{lemma:5.1}
The variable $L_1(n)$ under the pinned wall, and the variable $L_2(n)$ under $\mathfrak w_{0,v}$ for every $v\ge0$, centred by $\mathfrak m_1n$ and divided by $\sigma_an^{1/3}$, converge in law to $F_{\mathrm{GSE}}$.

\end{lemma}

\begin{proof}
By \cref{thm:decimation} the two statements are equivalent, and the law of $L_2$ under $\mathfrak w_{0,v}$ does not depend on $v$. Fix $v_0\in(0,1)$. Under $\mathfrak w_{0,v_0}$ the first line of the wall-height law \eqref{eq:25} gives the GSE limit for $L_1$, and $L_1-L_2$ is tight by \cref{thm:pairs}.
\end{proof}

\begin{lemma}[{critical divergence}]\label{lemma:5.2}
Under $\mathfrak w_{0,1}$, $G_1\to\infty$ and $G_2\to\infty$ in probability. The same holds under $\mathfrak w_{0,v_n}$ for every sequence $v_n\to1$.

\end{lemma}

\begin{proof}
\emph{The first gap.} Fix $0<v<1<w$ and let $\lambda\sim\mathfrak w_{w,v}$ with its two predecessors $\kappa\sim\mathfrak w_{0,v}$ and $\mu\sim\mathfrak w_{0,w}$, as in the proof of \cref{thm:monotone}. Since $\lambda/\mu$ and $\lambda/\kappa$ are vertical strips, $\lambda_1'\ge\mu_1'$ and $\kappa_1'\ge\lambda_2'$, so $m_1(\lambda)\ge\mu_1'-\kappa_1'$. By \eqref{eq:25}, $\mu_1'/n\to\mathfrak m_w$ and $\kappa_1'/n\to \mathfrak m_1$ in probability, and $\mathfrak m_w>\mathfrak m_1$ by \eqref{eq:7}. Hence $m_1(\lambda)\to\infty$ in probability. By \cref{lemma:4.1}, $G_1(\kappa)\ge m_1(\lambda)-d_1$ with $m_1(\lambda)-d_1\sim \mathrm{RS}_{m_1(\lambda)}(v/w)$ given $\lambda$, and \cref{lem:dominance} gives

\begin{equation}
\liminf_{n\to\infty}\mathbb{P}_{0,v}[G_1\ge k]\ \ge\ \gamma_{v/w}\bigl([k,\infty)\bigr)\qquad\text{for every }k.\label{eq:45}
\end{equation}

By \cref{thm:monotone}, $\mathbb{P}_{0,1}[G_1\ge k]\ge\mathbb{P}_{0,v}[G_1\ge k]$. Letting $w\downarrow1$ and then $v\uparrow1$, the right side of \eqref{eq:45} tends to $1$, because $\gamma_x$ dominates a geometric law of ratio $x$.

\emph{The second gap.} Fix $1<w<v$ and use the same triple. Then $\mu_1'-\lambda_2'=m_1(\lambda)-d^\mu_1$, where $d^\mu_1\sim \mathrm{RS}_{m_1(\lambda)}(v/w)$ is the deletion leading to $\mu$. Since $v/w>1$, the difference has law $\mathrm{RS}_{m_1(\lambda)}(w/v)\preceq\gamma_{w/v}$ and is tight. Also $\lambda_3'\le\kappa_2'$, and $\kappa_2'/n\to \mathfrak m_1$ by \cref{lemma:5.1}. Hence $m_2(\lambda)=\lambda_2'-\lambda_3'\ge\mu_1'-\kappa_2'-O_{\mathbb{P}}(1)\to\infty$. By \cref{lemma:4.1}, $G_2(\kappa)\ge m_2(\lambda)-d_2$, and $m_2(\lambda)-d_2\sim \mathrm{RS}_{m_2(\lambda)}(1/(wv))$, so $\liminf_n\mathbb{P}_{0,v}[G_2\ge k]\ge\gamma_{1/(wv)}([k,\infty))$. By \cref{thm:monotone}, $G_2$ is stochastically decreasing in $v$, so $\mathbb{P}_{0,1}[G_2\ge k]\ge\mathbb{P}_{0,v}[G_2\ge k]$. Let $w\downarrow1$ and $v\downarrow1$.

For a sequence $v_n\to1$, compare $G_1$ with a fixed $v<1$ and $G_2$ with a fixed $v>1$ in the same way, using the monotonicity for all large $n$.
\end{proof}

\subsection{Pure injection}\label{sec:pure}

\begin{proof}[{Proof of \cref{thm:gap} at $s=0$}]
Let $\lambda\sim\mathfrak w_{1,v}=\mathfrak w_{v,1}$. \cref{lemma:4.1} gives two predecessors, $\kappa\sim\mathfrak w_{0,v}$, by deletions with parameters $(1/v,v)$ on (odd, even) columns, and the critical $\mu\sim\mathfrak w_{0,1}$, by deletions $d^\mu_i\sim \mathrm{RS}_{m_i(\lambda)}(v)$ on all columns.

\emph{Case $v<1$.} The $d^\mu_i$ are dominated by $\gamma_v$, so $m_i(\lambda)=m_i(\mu)+d^\mu_i-d^\mu_{i+1}\ge m_i(\mu)-d^\mu_{i+1}$ tends to infinity in probability for $i=1,2$, by \cref{lemma:5.2}. Given $\lambda$, $G_1(\kappa)=(m_1(\lambda)-d_1)+d_2$ is the sum of two independent variables with laws $\mathrm{RS}_{m_1(\lambda)}(v)$ and $\mathrm{RS}_{m_2(\lambda)}(v)$. By \cref{lem:dominance} the conditional law of $G_1(\kappa)$ converges to $\gamma_v*\gamma_v$ in total variation, in probability, and the claim follows by taking expectations.

\emph{Case $v>1$.} The complements $c_i=m_i(\lambda)-d^\mu_i\sim \mathrm{RS}_{m_i(\lambda)}(1/v)$ are dominated by $\gamma_{1/v}$, and $\mu_i'=\lambda_{i+1}'+c_i$. Hence $m_{i+1}(\lambda)=m_i(\mu)-c_i+c_{i+1}\to\infty$ in probability for $i=1,2$. Given $\lambda$, $G_2(\kappa)=(m_2(\lambda)-d_2)+d_3$ with independent summands of laws $\mathrm{RS}_{m_2(\lambda)}(1/v)$ and $\mathrm{RS}_{m_3(\lambda)}(1/v)$, and the conditional law converges to $\gamma_{1/v}*\gamma_{1/v}$.

In both cases $\gamma_z*\gamma_z$ has mass $(z;t)_\infty^2\sum_{k}z^m/((t;t)_k(t;t)_{m-k})=(z;t)_\infty^2z^mH_m(1)/(t;t)_m$ at $m$, which is \eqref{eq:6} at $s=0$. Convergence of moments follows from the domination in \cref{thm:pairs}.

\emph{Independence.} Each column of $\kappa$ is within a tight distance of a column of $\lambda$. Indeed, $\kappa_i'=\lambda_i'-d_i$ when $d_i$ is dominated, and $\kappa_i'=\lambda_{i+1}'+(m_i(\lambda)-d_i)$ when the complement is. A bounded Lipschitz function of finitely many columns of $\kappa$, centred and divided by scales tending to infinity, can therefore be replaced by a function of $\lambda$ with an error tending to zero in probability, and the conditional law of $G_I(\kappa)$ given $\lambda$ converges to a fixed law.
\end{proof}

\subsection{The gap with exit}

Fix $v\ne1$ and $0<s\le z$. Recall the partitions $\Lambda^{(r)}\sim\mathfrak w_{-s_r,v}$, $s_r=st^r$, of \cref{sec:reverse}. Thus $\Lambda^{(0)}$ is the wall with exit, and the limit $\Lambda^{(\infty)}$ is the wall under pure injection; when $t=0$ the layers $r\ge1$ change nothing. The bits of one layer at the columns $I$ and $I+1$ determine how $G_I$ changes in that layer. Since the gap to the right of the pair diverges, these two bits depend in the limit only on $G_I$.

\begin{lemma}[{neighbouring gaps diverge}]\label{lemma:5.3}
For $(-d,v)$ with $0\le d\le z$, if $v<1$ then $G_2\to\infty$, and if $v>1$ then $G_1\to\infty$ and $G_3\to\infty$, in probability.

\end{lemma}

\begin{proof}
For $d=0$, by \cref{thm:monotone}, $G_2$ for $v<1$ and $G_1$ for $v>1$ dominate the corresponding critical gaps, which diverge by \cref{lemma:5.2}. For $G_3$ with $v>1$, use the coupling of \cref{thm:monotone} between $\mathfrak w_{0,1}$ and $\mathfrak w_{0,v}$, in which $L_2$ and $L_4$ coincide across the walls. Then $G_3^{0,v}=(L_2-L_4)-G_2^{0,v}\ge G_2^{0,1}-G_2^{0,v}$, where the first term diverges and the second is tight. For $d>0$ the change in $G_i$ is $\Delta_{i+1}(n)-\Delta_i(n)$. Its absolute value is at most one for $t=0$ by \cref{thm:exit} and is tight for $t>0$ by \cref{thm:column}.
\end{proof}

\begin{lemma}[{the layer kernel}]\label{lemma:5.4}
For $0<z<1$ and $0\le d\le z$ put $A=d/z$, $B=dz$, and let $\mathcal T_d$ be the Markov kernel on $\{0,1,2,\dots\}$ which moves $m$ to $m-e+f$, $(e,f)\in\{0,1\}^2$, with probability proportional to

\begin{equation}
A^eB^f\,H_{m-e+f}(-A)\,(1-t^m)^{e(1-f)}.\label{eq:46}
\end{equation}

Then $\pi_{td}\,\mathcal T_d=\pi_d$, where $\pi_d$ is the law \eqref{eq:6} with $s=d$. Moreover, under $\pi_{td}$ the probability that the kernel chooses $e=1$ is $2d/(1+d)-dz/(1+dz)$.

\end{lemma}

So $\mathcal T_d$ undoes one layer. It maps the gap law with less exit, at parameter $td$, to the one with more exit, at parameter $d$.

\begin{proof}
We use the recurrence \eqref{eq:21} and $H_m(-tx)=H_m(-x)+x(1-t^m)H_{m-1}(-x)$. First, the normalizer of \eqref{eq:46} is

\begin{equation}
(1+AB)H_m(-A)+A(1-t^m)H_{m-1}(-A)+BH_{m+1}(-A)=(1+B)\,H_m(-tA),\label{eq:47}
\end{equation}

as one sees by substituting the recurrence for $H_{m+1}(-A)$. Put $p_{-1}=0$. Let $p_m=(z;t)_\infty^2z^mH_m(1)/(t;t)_m$ and $Z(d)=\sum_mp_mH_m(-d/z)$, so that $\pi_d(m)=p_mH_m(-A)/Z(d)$ and $\pi_{td}(m)=p_mH_m(-tA)/Z(td)$. By \eqref{eq:47} the mass sent to $k$ is $H_k(-A)/((1+B)Z(td))$ times

\begin{equation}
(1+AB)\,p_k+A(1-t^{k+1})\,p_{k+1}+B\,p_{k-1}=(1+d)^2p_k,\label{eq:48}
\end{equation}

where the equality uses $A(1-t^{k+1})p_{k+1}=d\,p_kH_{k+1}(1)/H_k(1)$, $Bp_{k-1}=d\,p_k(1-t^k)H_{k-1}(1)/H_k(1)$ and the recurrence at $x=1$. Hence the output law is proportional to $p_kH_k(-A)$ and comparison of total masses gives $Z(td)=(1+d)^2Z(d)/(1+dz)$. Since $0\le H_m(-A)\le1$ and $p_m$ is a probability mass function, dominated convergence gives $Z(t^rd)\to Z(0)=1$. Iteration yields $Z(d)=(-dz;t)_\infty/(-d;t)_\infty^2$. This identifies the normalized output with \eqref{eq:6}.

To compute the mean of $e$, first sum \eqref{eq:46} over $e$ with $f$ fixed. By \eqref{eq:41} the conditional probability of $f=1$ given $m$ is $B/(1+B)$. Conversely, condition on an output $k=m-e+f$ of positive mass. Dividing the four contributions in \eqref{eq:48} by $(1+d)^2p_k$ gives the following distribution in the order $00,11,10,01$, where $U_k=H_k(1)$,

\begin{equation}
\frac{1}{(1+d)^2}
 \left(1,d^2,d\frac{U_{k+1}}{U_k},d(1-t^k)\frac{U_{k-1}}{U_k}\right).\label{eq:49}
\end{equation}

The last two numerators sum to $2d$ by \eqref{eq:21}. Thus $e+f$ is binomial with parameters $2,d/(1+d)$ conditionally on $k$. Subtracting the mean of $f$ proves the last assertion.
\end{proof}

The normalization of $\pi_s$ is a case of the $q$-Mehler formula for Rogers--Szeg\H{o} polynomials \cite[Cor. 5.3]{CG08}.

\begin{lemma}[{one layer}]\label{lemma:5.5}
Fix $r\ge0$ and $d=s_r$, and let $(e,f)=(e^{(r)}_I,e^{(r)}_{I+1})$ be the two bits of the strip $\Lambda^{(r+1)}/\Lambda^{(r)}$ at the columns $I$ and $I+1$. As $n\to\infty$, the conditional law of $(e,f)$ given $\Lambda^{(r+1)}$ is within total variation distance $o_{\mathbb{P}}(1)$ of the law \eqref{eq:46} with $m=G_I(\Lambda^{(r+1)})$. In particular the conditional law of $G_I(\Lambda^{(r)})$ is within $o_{\mathbb{P}}(1)$ of $\mathcal T_d\bigl(G_I(\Lambda^{(r+1)}),\cdot\bigr)$.

\end{lemma}

\begin{proof}
In the recursion \eqref{eq:41} the parameters at the columns $I$ and $I+1$ are $A=d/z$ and $B=dz$. At column $I+1$ the multiplicity tends to infinity by \cref{lemma:5.3}. Since $B\le z^2<1$, the series for $H_h(-B)$ converges as $h\to\infty$ to $1/(-B;t)_\infty>0$ by dominated convergence and Euler's identity. Consequently $f$ has probability $B/(1+B)+o_{\mathbb{P}}(1)$ of being one, uniformly over the bit on its right. At column $I$ the exact conditional probability is $W_I(e,f)/H_m(-tA)$. Multiplying gives \eqref{eq:46} normalized by \eqref{eq:47}. This includes $A=1$, because the denominator stays bounded below.
\end{proof}

\begin{proof}[{Proof of \cref{thm:gap} for $s>0$}]
Let $\mathsf P^n_r$ be the law of $G_I(\Lambda^{(r)})$. By \cref{sec:pure}, $\mathsf P^n_\infty\to\pi_0$. By \eqref{eq:42}, for $M\ge1$ the gaps $G_I(\Lambda^{(M)})$ and $G_I(\Lambda^{(\infty)})$ differ with probability at most $2C_tt^M/(1-t)$, uniformly in $n$. The terminal partitions form a Markov chain in the layer index (\cref{sec:reverse}), so \cref{lemma:5.5} gives $\|\mathsf P^n_r-\mathsf P^n_{r+1}\mathcal T_{s_r}\|_{\mathrm{TV}}\to0$ for each $r$, and by induction, since Markov kernels contract total variation,

\begin{equation}
\limsup_{n\to\infty}\bigl\|\mathsf P^n_0-\pi_0\,\mathcal T_{s_{M-1}}\cdots \mathcal T_{s_0}\bigr\|_{\mathrm{TV}}\le\frac{2C_tt^M}{1-t}.\label{eq:50}
\end{equation}

By \cref{lemma:5.4}, $\pi_{s_M}\mathcal T_{s_{M-1}}\cdots \mathcal T_{s_0}=\pi_{s_0}=\pi_s$, and $\|\pi_{s_M}-\pi_0\|_{\mathrm{TV}}\to0$ as $M\to\infty$ by dominated convergence. Letting $M\to\infty$ in \eqref{eq:50} gives $\mathsf P^n_0\to\pi_s$. If $t=0$ there is a single layer and no limit in $M$ is needed. Moments converge because $G_I(\Lambda^{(0)})\le G_I(\Lambda^{(\infty)})+\Delta_{I+1}(n)$. The first term has a uniform exponential moment by \cref{thm:pairs}. The second is at most one when $t=0$ and satisfies \eqref{eq:5} otherwise. We prove the independence assertion with \cref{proposition:5.6}.
\end{proof}

\subsection{Critical and detached walls, and the joint displacement law}

\begin{proof}[{Proof of \cref{thm:critical}}]
At $s=0$ the divergence is \cref{lemma:5.2}. With exit, $G_i^{-s,v}\ge G_i^{0,v}-\Delta_i(n)$ and $\Delta_i(n)$ is tight. At $v=1$ and $s=0$, the second line of \eqref{eq:25} gives GOE fluctuations for $L_1$ and \cref{lemma:5.1} gives GSE fluctuations for $L_2$, on the same scale, so $G_1/n^{1/3}$ is tight, and it cannot tend to zero because $F_{\mathrm{GOE}}\ne F_{\mathrm{GSE}}$ \cite{TW96}. The displacements caused by exit are tight, so both statements hold for every admissible $s$.
\end{proof}

\begin{proof}[{Proof of \cref{thm:hidden}}]
At $s=0$ this is \cref{lemma:5.1}, and for $v>1$ the gap $G_2$ is tight by \cref{thm:pairs}, so $L_3$ has the same limit as $L_2$. With exit, each fixed line moves by a tight amount.
\end{proof}

\begin{proof}[{Proof of \cref{thm:detach}}]
At pure injection, \eqref{eq:25} gives Gaussian fluctuations of $L_1-\mathfrak m_vn$ on the scale $n^{1/2}$, and \cref{thm:hidden} gives $L_2=\mathfrak m_1n+O_{\mathbb{P}}(n^{1/3})$. Each line moves by a tight amount when exit is introduced, including at $sv=1$. Subtraction gives the asserted limit.
\end{proof}

The joint statements use one further lemma. It shows that the gap with exit and the bits of the first layers are asymptotically independent of the heights under pure injection. Recall from \cref{sec:reverse} that $(\Lambda^{(r)})_{r\ge0}$ is a Markov chain that is eventually constant almost surely.

\begin{lemma}[{independence across layers}]\label{lemma:layers}
Let $v\ne1$ and $M\ge1$. Put $\mathcal G_M=\sigma(\Lambda^{(r)}:r\ge M)$ and let
\begin{equation}
\mathsf R_M=\bigl(G_I(\Lambda^{(0)}),(e^{(r)}_I,e^{(r)}_{I+1})_{0\le r<M}\bigr)
\end{equation}
be the gap with exit together with the pairs of bits of the first $M$ layers. Let $F_n$ be a fixed bounded Lipschitz function of finitely many wall heights under pure injection, centred and divided by deterministic scales tending to infinity. Then for every bounded function $g$,
\begin{equation}
\limsup_{n\to\infty}\bigl|\operatorname{Cov}(g(\mathsf R_M),F_n)\bigr|
 \le 8\|g\|_\infty\|F_n\|_\infty\frac{C_tt^M}{1-t}.\label{eq:layercov}
\end{equation}
\end{lemma}

\begin{proof}
\emph{Conditioning on the later layers.} The wall under pure injection is the almost sure limit of $\Lambda^{(r)}$, so $F_n$ is $\mathcal G_M$-measurable. By the reverse Markov property there is a function $g_n$ with $|g_n|\le\|g\|_\infty$ and
\begin{equation}
\mathbb{E}[g(\mathsf R_M)\mid\mathcal G_M]=g_n(\Lambda^{(M)}).
\end{equation}
Hence $\operatorname{Cov}(g(\mathsf R_M),F_n)=\operatorname{Cov}(g_n(\Lambda^{(M)}),F_n)$.

\emph{Replacing the kernels.} For $k\ge0$ let $\bar g(k)$ be the mean of $g$ when the gap starts at $k$ and the pairs of bits of layers $M-1,\dots,0$ are drawn successively from \eqref{eq:46} with $d=s_{M-1},\dots,s_0$, the gap moving from $m$ to $m-e+f$ at each step. Replace the true conditional laws of these pairs by the kernels \eqref{eq:46} one layer at a time, beginning with layer $0$. Replacing the law in layer $r$, conditionally on $\mathcal G_{r+1}$, changes the conditional mean by at most $2\|g\|_\infty$ times the total variation distance in \cref{lemma:5.5}. This distance is at most one and tends to zero in probability, so its mean tends to zero. After $M$ replacements,
\begin{equation}
\mathbb{E}\bigl|g_n(\Lambda^{(M)})-\bar g(G_I(\Lambda^{(M)}))\bigr|\longrightarrow0.\label{eq:kernelreplace}
\end{equation}

\emph{Passing to pure injection.} By \eqref{eq:42} and a union bound over the layers $r\ge M$ and the two columns,
\begin{equation}
\mathbb{P}\bigl[G_I(\Lambda^{(M)})\ne G_I(\Lambda^{(\infty)})\bigr]\le\frac{2C_tt^M}{1-t}.
\end{equation}
Since $|\operatorname{Cov}(X,F_n)|\le2\|F_n\|_\infty\mathbb{E}|X|$, replacing $\bar g(G_I(\Lambda^{(M)}))$ by $\bar g(G_I(\Lambda^{(\infty)}))$ changes the covariance with $F_n$ by at most the right side of \eqref{eq:layercov}. The function $\bar g$ is bounded and does not depend on $n$, so the independence proved in \cref{sec:pure} gives $\operatorname{Cov}(\bar g(G_I(\Lambda^{(\infty)})),F_n)\to0$.
\end{proof}

\begin{proposition}[{pair displacement}]\label{proposition:5.6}
In \cref{theorem:3} with $v\ne1$, the gap $G_I$ and the sequence of pairs of bits $(e_I^{(r)},e_{I+1}^{(r)})_{r\ge0}$ converge jointly in total variation. The limit is generated as follows. Start with $k\sim\pi_s$. For $r=0,1,\dots$ draw $(e,f)$ by \eqref{eq:49} with $d=st^r$ and current gap $k$, then replace $k$ by $k+e-f$. The gap together with the sequence is asymptotically independent of the wall heights, in the sense defined before \cref{theorem:3}. The limiting total displacement of the two partners together and that of the lower partner have the generating functions

\begin{equation}
\prod_{r\ge0}\left(\frac{1+yst^r}{1+st^r}\right)^2,\qquad
 \prod_{r\ge0}\frac{1+yzst^r}{1+zst^r},\qquad 0\le y\le1,\label{eq:51}
\end{equation}

respectively. The first of these totals is independent of the initial gap.

\end{proposition}

\begin{proof}
\emph{Convergence.} Fix $M\ge1$. By the gap law of \cref{thm:gap}, applied to the wall $(-s_M,v)$, the law of $G_I(\Lambda^{(M)})$ converges to $\pi_{s_M}$ in total variation. The estimate \eqref{eq:kernelreplace} is uniform over $\|g\|_\infty\le1$. The law of $\mathsf R_M$ therefore converges in total variation to that of the chain started from $\pi_{s_M}$ and run with the kernels \eqref{eq:46} for $d=s_{M-1},\dots,s_0$. Reversing this finite chain using \eqref{eq:49} gives the stated forward rule. By \eqref{eq:42} the probability of any mark in the layers $r\ge M$ is at most $2C_tt^M/(1-t)$. In the limit this probability also tends to zero as $M\to\infty$, since the expected sum of the two bits in layer $r$ is at most $2st^r$. This proves total variation convergence and the first product in \eqref{eq:51}. For the second product take the layers in reverse order and use the conditional law of $f$ in the proof of \cref{lemma:5.4}.

\emph{Independence.} Let $F_n$ be as in \cref{lemma:layers} and let $g$ be a bounded function of the gap and the whole sequence. The sequence differs from that of $\mathsf R_M$, extended by zeros, with probability at most $2C_tt^M/(1-t)$. With \eqref{eq:layercov} this bounds the upper limit of $|\operatorname{Cov}(g,F_n)|$ by a constant times $\|g\|_\infty\|F_n\|_\infty t^M$ for every $M\ge1$, so the covariance tends to zero. Exit moves the wall heights by tight amounts, by \cref{thm:exit} for $t=0$ and \cref{thm:column} for $t>0$. A bounded Lipschitz function on diverging scales therefore has the same covariance limit with and without exit. This also proves the independence assertion of \cref{thm:gap}.
\end{proof}

\section{Boundary currents and statistical separation}\label{sec:currents}

\subsection{The finite correction to the six-vertex height}\label{sec:height}

\begin{proof}[{Proof of \cref{thm:height}}]
By the identity \eqref{eq:24} the two heights have the laws of $L_1(n)$ under the walls $(0,v)$ and $(-s,v)$. In the coupling of \cref{thm:exit} their difference is $\Delta_1(n)=\sum_{r\ge0}e^{(r)}_1$, with the bits of \cref{sec:reverse}. By the bound \eqref{eq:42}, $\mathbb{E}[e^{(r)}_1]\le C_tt^r$ for $r\ge1$, uniformly in $n$. By dominated convergence it suffices to show that $\mathbb{P}[e^{(r)}_1=1]\to b_v(s_r)$ for each $r$, with $d=s_r=st^r$.

\emph{Case $v<1$.} The bit $e^{(r)}_1$ is the bit $e$ of \cref{lemma:5.5} with $I=1$. By \cref{thm:gap} applied to the wall $(-s_{r+1},v)$, the law of $G_1(\Lambda^{(r+1)})$ converges to $\pi_{td}$. By \cref{lemma:5.5} and the last statement of \cref{lemma:5.4}, $\mathbb{P}[e^{(r)}_1=1]\to2d/(1+d)-dv/(1+dv)$.

\emph{Case $v\ge1$.} By \cref{lemma:5.3} and \cref{thm:critical}, the first multiplicity of $\Lambda^{(r+1)}$ diverges in probability. The recursion \eqref{eq:41} has $x_1=d/v<1$. As in \cref{lemma:5.5} the conditional probability of a mark tends to $d/(v+d)$ uniformly in the next bit. This proves \eqref{eq:9}.
\end{proof}

\subsection{The half-line exclusion limit}

The ASEP current is the limit of the complement $n-h(n,n)$ at fixed time $T$. To take $T$ large afterwards, we use diagonal sequences of walls with $n_k$ spectral variables and times $T_k\to\infty$. The gap argument takes one input from the fluctuation theorems, a difference of speeds at pure injection. With constants $c_*$ and $c(w)$ it requires

\begin{equation}
L_1^{0,w}=n_k+T_k\,c(w)+o_{\mathbb{P}}(T_k),
 \quad c(w)=c_*\ (w\le1),\quad c(w)>c_*\ (w>1).\label{eq:52}
\end{equation}

The proof of \cref{thm:current} is in \cref{app:exclusion}. The tail bounds in \cref{theorem:1}, uniform in the spectral variables, control the difference of the two currents through both limits.

\subsection{Detecting the exit rate from a single wall}\label{sec:detect}

Write $P_s$ for the law of the whole chain at $(-s,v)$ and $Q_s$ for its terminal law, as in \cref{sec:main}, with expectation $\mathbb{E}_s$ for both. All these chains share the backward links \eqref{eq:23}. The affinity $\mathcal A$ and the total variation distance of two chains therefore equal those of their terminal laws.

\begin{theorem}[{statistical separation of reservoirs}]\label{theorem:5}
Fix $0\le t<1$, $v>0$ and $0<a_-\le a_i\le a_+<1$, and let $z=\min(v,1/v)$. For $0<s_*<z$ there are positive constants $c,C$ depending only on these bounds and $s_*,t,v$ such that for $0\le s,s'\le s_*$ and all sufficiently large $n$,

\begin{equation}
e^{-Cn(s-s')^2}\le\mathcal A(Q_s,Q_{s'})\le e^{-cn(s-s')^2}.\label{eq:53}
\end{equation}

At the endpoint, after adjusting $c$ and $C$, uniformly for $0\le s\le z$ and all sufficiently large $n$,

\begin{equation}
e^{-Cn(z-s)}\le\mathcal A(Q_s,Q_z)\le e^{-cn(z-s)}.\label{eq:54}
\end{equation}

Let $\mathcal E$ be the set on which $m_j$ is even for every odd $j$ if $v\le1$ and for every even $j$ if $v\ge1$, with both conditions in force at $v=1$. Then $Q_z(\mathcal E)=1$ and $Q_s(\mathcal E)\le e^{-cn(z-s)}$. For $r_n=n(s-s')^2$ in \eqref{eq:53} or $r_n=n(z-s)$ in \eqref{eq:54}, total variation tends to zero if $r_n\to0$, to one if $r_n\to\infty$, and stays bounded away from both if $r_n\asymp1$.

\end{theorem}

The statement on total variation follows from the standard bounds $1-\mathcal A\le\|P-Q\|_{\mathrm{TV}}\le\sqrt{1-\mathcal A^2}$, where $\mathcal A=\mathcal A(P,Q)$. \cref{fig:separation} shows the two rates at $v=1$: at distance $n^{-1/2}$ two small exit parameters give nearly equal laws, while next to the endpoint the laws are almost disjoint.

\begin{proof}[{Proof of the lower bound in \eqref{eq:53}}]
On $0\le x\le r<1$ the polynomials $H_m(-x)$ are uniformly bounded below by $(r;t)_\infty$ by \eqref{eq:21}. Their first two derivatives are bounded by comparison with the differentiated geometric series since the coefficients are at most $1/(t;t)_\infty$. There are at most $n$ positive multiplicities. Thus \eqref{eq:1} and \eqref{eq:20} give $|\partial_s^2\log Q_s(\lambda)|\le Cn$ on the common support. Taylor expansion at the midpoint bounds the geometric mean of the two masses below by the midpoint mass times $e^{-Cn(s-s')^2}$. Sum over $\lambda$.
\end{proof}

The upper bound in \eqref{eq:53} requires many columns $j$ with $m_j>0$. We call such columns \emph{occupied}.

\begin{lemma}[{many distinct parts}]\label{lemma:6.2}
Uniformly for $s\le s_*<z$, except on an event of probability at most $e^{-cn}$, there are at least $\delta_0n$ indices $1\le j\le\mathsf Kn$ with $m_j(\lambda)>0$, for constants $\delta_0>0$ and $\mathsf K<\infty$.

\end{lemma}

\begin{proof}
Choose $s_*<\hat s<z$. Each nontrivial factor of $h_\lambda(-\hat s,v)/h_\lambda(-s,v)$ is bounded below by a fixed $\eta_0\in(0,1)$ by \eqref{eq:21}. Writing $n_+(\lambda)$ for the number of positive multiplicities gives

\begin{equation}
\mathbb{E}_s[\eta_0^{n_+(\lambda)}]\le\frac{Z_{-\hat s,v}}{Z_{-s,v}}
 =\prod_j\frac{1-\hat sa_j}{1-sa_j}\le e^{-c_0n}.\label{eq:55}
\end{equation}

Consequently, for small enough $\delta_0$, $n_+(\lambda)\ge2\delta_0n$ outside an event of probability at most $e^{-cn}$. For fixed small $\epsilon>0$ with $e^\epsilon a_+<1$, \eqref{eq:20} gives $\mathbb{E}_s[e^{\epsilon|\lambda|}]=Z_{-s,v}(e^\epsilon a)/Z_{-s,v}(a)\le e^{Cn^2}$. Thus $|\lambda|\le Cn^2$ outside an exponentially small event. Then at most $Cn/\mathsf K$ parts exceed $\mathsf Kn$, which proves the claim for large $\mathsf K$.
\end{proof}

The idea is the following. One unit of $m_i$ is a row of length $i$. Extending that row to length $j$ moves the unit from column $i$ to column $j$. We empty a target column $j$ by moving its units to a column $k$. Then we let two units arrive, or not, from two source columns $i_1$ and $i_2$. The weight of $m_j=0,1,2$ depends on $s$, and so does the joint law of the two arrivals. Each of the last $\mathsf M$ steps also takes one unit from an occupied column $p_r$ of the block, which makes these moves possible whatever happens outside the block. The blocks are chosen from the partition at time $n-\mathsf M$, so we can condition on them without revealing the last $\mathsf M$ steps.

Write $g_i^0$ for the gaps at time $n-\mathsf M$, $\varepsilon_i^r$ for the increment of column $i$ at step $n-\mathsf M+r$, and $g_i^r$ for the gap after that step. The terminal multiplicities are $g_i^{\mathsf M}$, and
\begin{equation}
g_i^r=g_i^{r-1}+\varepsilon_i^r-\varepsilon_{i+1}^r,\qquad \varepsilon_i^r\in\{0,1\}.
\end{equation}

\begin{lemma}[{block selection at time $n-\mathsf M$}]\label{lemma:blocks}
Fix either parity and the compact range $0\le s\le s_*$ of \cref{theorem:5}. There are constants $\mathsf M,\mathsf B,\mathsf H\in\mathbb N$ with $\mathsf M\ge3$ and $\kappa_0,c>0$, and a rule depending only on the gaps $(g_i^0)$, that selects intervals $[L,R]$ of $\mathsf B$ columns with $L\ge2$, separated by at least one column. Each selected interval satisfies $\max_{L-1\le i\le R}g_i^0\le\mathsf H$ and comes with distinguished columns
\begin{equation}
L\le i_1<i_2<j<k<p_1<\cdots<p_{\mathsf M}\le R-1
\end{equation}
such that $j$ has the prescribed parity, $g_j^0\le\mathsf M-2$ and all the other distinguished columns are occupied at time $n-\mathsf M$. For all sufficiently large $n$, except on an event of $P_s$-probability at most $e^{-cn}$, the rule selects at least $\kappa_0n$ intervals.

\end{lemma}

\begin{proof}
\cref{lemma:6.2} provides many positive gaps at time $n$. We show that they force many positive gaps at time $n-\mathsf M$, and then count blocks.

\emph{Order of the constants.} Let $\delta_0$ and $\mathsf K$ be the constants of \cref{lemma:6.2}. The others are chosen one after another, each depending only on those before it,
\begin{equation}
(\delta_0,\mathsf K)\ \longrightarrow\ \mathsf M\ \longrightarrow\ \mathsf A=2^{\mathsf M}(\mathsf M+6)\ \longrightarrow\ \mathsf B\ \longrightarrow\ \mathsf H,\ \kappa_0,
\end{equation}
subject to
\begin{equation}
\mathsf M\ge3,\quad \frac2{\mathsf M-1}<\frac{\delta_0}4,\qquad \frac{(2\mathsf A+1)\mathsf K}{\mathsf B}<\frac{\delta_0}8,\qquad \mathsf H>\frac{4\mathsf B}{\delta_0},\qquad \kappa_0=\frac{\delta_0}{4\mathsf B}.
\end{equation}

\emph{Positive gaps $\mathsf M$ steps earlier.} On an interval $J$ of gap indices let $N_r(J)$ count the positive gaps after step $r$. A gap that is positive after step $r$ was either positive before it or was opened by a bit pair $(\varepsilon_i^r,\varepsilon_{i+1}^r)=(1,0)$. Reading the bits from left to right, two successive pairs $10$ are separated by a pair $01$, and each $01$ lowers a gap that was positive before the step. So there are at most $N_{r-1}(J)+1$ pairs $10$ in $J$. Hence
\begin{equation}
N_r(J)\le2N_{r-1}(J)+1,\qquad N_0(J)\ge 2^{-\mathsf M}\bigl(N_{\mathsf M}(J)+1\bigr)-1 .
\end{equation}
In particular an interval with at least $\mathsf A-2$ positive gaps at time $n$ has at least $\mathsf M+5$ positive gaps at time $n-\mathsf M$.

\emph{The rule.} Tile $[2,\lfloor\mathsf Kn\rfloor]$ by blocks $[L,R]$ of length $\mathsf B$ separated by one column. A block qualifies if $\max_{L-1\le i\le R}g_i^0\le\mathsf H$ and it admits distinguished columns as in the statement. Select every qualifying block, with the lexicographically first such choice.

\emph{Counting.} Outside the exceptional event of \cref{lemma:6.2} there are at least $\delta_0n$ indices $h\le\mathsf Kn$ with a positive gap at time $n$. Discard $h$ in each of the following cases.

\begin{enumerate}
\item $h$ is column one, a separator, or in the remainder of the tiling.
\item $h$ is among the first $\mathsf A$ or the last $\mathsf A$ such indices of its block.
\item $g_h^0$ or $g_{h+1}^0$ exceeds $\mathsf M-2$.
\end{enumerate}

Since $\sum_ig_i^0\le n$, at most $n/(\mathsf M-1)$ gaps exceed $\mathsf M-2$, and each of them discards at most two indices. The total loss is at most
\begin{equation}
(2\mathsf A+1)\mathsf Kn/\mathsf B+O(\mathsf B)+2n/(\mathsf M-1)<\tfrac38\delta_0n+O(\mathsf B),
\end{equation}
so at least $\delta_0n/2$ indices remain for large $n$.

For each remaining $h$ take $j=h$ or $h+1$ according to parity. Then $g_j^0\le\mathsf M-2$ by the third rule. By the second rule the intervals $[L,j-1]$ and $[j+1,R-1]$ contain at least $\mathsf A$ and $\mathsf A-2$ positive gaps at time $n$, respectively. By the previous step each contains at least $\mathsf M+5$ positive gaps at time $n-\mathsf M$. This supplies $i_1,i_2$ to the left of $j$ and $k,p_1,\dots,p_{\mathsf M}$ to its right.

A block contains at most $\mathsf B$ of the remaining indices, so at least $\delta_0n/(2\mathsf B)$ blocks admit distinguished columns. The sets $[L-1,R]$ are disjoint, so at most $n/\mathsf H<\delta_0n/(4\mathsf B)$ of them contain a gap above $\mathsf H$. At least $\kappa_0n$ blocks therefore qualify.
\end{proof}

\begin{lemma}[{independent blocks}]\label{lemma:fillings}
Fix the constants and the rule of \cref{lemma:blocks}. Let $Y$ consist of the chain up to time $n-\mathsf M$ and the later increments of all columns outside the selected intervals. The filling of a selected interval is the array of its increments in the last $\mathsf M$ steps. For all sufficiently large $n$ and $s,s'\in[0,s_*]$ the following hold, with constants $c,p_0>0$ that depend only on the data in \cref{theorem:5}.

\begin{lemparts}
\item\label{lem:freeblocks} Conditionally on $Y$, the fillings of the selected intervals are independent under $P_s$, and the set of possible fillings does not depend on $s$.

\item\label{lem:blockaff} In each selected interval the conditional laws of the filling at $s$ and $s'$ have affinity at most $1-c(s-s')^2$.

\item\label{lem:unit} In each selected interval the column $j$ satisfies $m_j=1$ with conditional probability at least $p_0$.
\end{lemparts}
\end{lemma}

\begin{proof}
\emph{Conditional law.} Fix $Y$. Write $h_i(m;s)$ for the $i$th factor in \eqref{eq:1} at $(-s,v)$ and $m_i=m$. By \eqref{eq:11} and \eqref{eq:22} the weight involving the increments in a selected block $\mathfrak b=[L,R]$ is

\begin{equation}
\begin{aligned}
 W_{\mathfrak b}&=\prod_{r=1}^{\mathsf M} a_{n-\mathsf M+r}^{\sum_{i=L}^R\varepsilon_i^r}
 \prod_{i=L-1}^{R}\left[h_i(g_i^{\mathsf M};s)
 \prod_{r:\,(\varepsilon_i^r,\varepsilon_{i+1}^r)=(0,1)}(1-t^{g_i^{r-1}})\right].
\end{aligned}
\end{equation}

Set $W_{\mathfrak b}=0$ if any of these gaps becomes negative. Column one lies outside the blocks, so the bound on the length holds. Neighbouring blocks are separated by a fixed column, so every factor involves the increments of at most one block. Thus the conditional mass is $\prod_{\mathfrak b}(W_{\mathfrak b}/\sum W_{\mathfrak b})$, with each sum over the $\mathsf B\mathsf M$ increments of that block. Since $s\le s_*<z$, all the factors $h_i(m;s)$ are positive, so the set of possible fillings does not depend on $s$.

\emph{Moving units.} At step $r$ start with $\varepsilon_i^r=\mathbf1_{\{i>p_r\}}$ inside the block. This uses one unit at the column $p_r$, which has not been used before. The gaps at $L-1$ and $R$ change by $\varepsilon_{L-1}^r\ge0$ and $1-\varepsilon_{R+1}^r\ge0$, so these fillings are possible whatever happens outside. Adding ones in columns $i+1,\ldots,i'$ for $L\le i<i'<p_1$ moves a unit from $i$ to $i'$ whenever column $i$ is occupied.

\emph{Four fillings.} For $e,f\in\{0,1\}$ move units in the last $\mathsf M$ steps as follows, which is possible because $g_j^0\le\mathsf M-2$.

\begin{enumerate}
\item In each of the first $g_j^0$ steps move one unit from $j$ to $k$. Column $j$ is then empty.
\item In step $\mathsf M-1$ move a unit from $i_1$ to $j$ if $e=1$.
\item In step $\mathsf M$ move a unit from $i_2$ to $j$ if $f=1$.
\end{enumerate}

The result is $m_j=e+f$. Let $p_{ef}$ be the conditional probability of this filling. Each of the two optional moves contributes one spectral variable, a factor $1-t^m$ for the gap that shrinks at its source, and a change of the wall weight of the source. These contributions do not depend on whether the other move is made. Thus
\begin{equation}
p_{ef}=C_Y\,q_1^e\,q_2^f\,h_j(e+f;s),
\end{equation}
where $C_Y,q_1,q_2>0$ do not depend on $(e,f)$. These factors cancel in the cross ratio, as \cref{fig:fillings} shows. With $x=s/v$ for odd $j$ and $x=sv$ for even $j$,
\begin{equation}
\frac{p_{11}p_{00}}{p_{10}p_{01}}
 =\frac{H_2(-x)}{H_1(-x)^2}
 =1+\frac{(1-t)x}{(1-x)^2}.\label{eq:56}
\end{equation}
Under pure injection the ratio is one and the two arrivals are independent given that one of the four fillings occurs. Exit makes them positively dependent, and the strength of the dependence determines $x$.

\begin{figure}[htbp]
\centering
\includegraphics{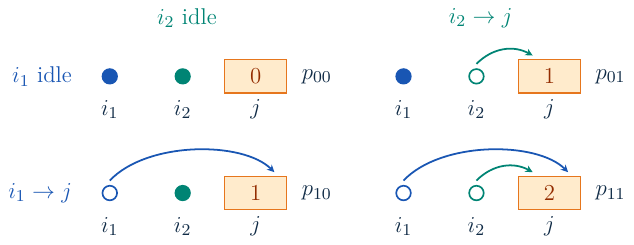}
\caption{Four fillings that detect the exit parameter. In the final two steps each of the columns $i_1$ and $i_2$ either keeps one unit (filled circle, ``idle'') or sends it to the empty column $j$ (hollow circle). The boxed number is $m_j$. In the ratio $p_{11}p_{00}/(p_{10}p_{01})$ the factors of $i_1$ and $i_2$ cancel, and the weight of column $j$ remains. The ratio equals one under pure injection and is larger with exit, see \eqref{eq:56}.}\label{fig:fillings}
\end{figure}

\emph{Quantitative bounds.} All gaps involved are bounded by $\mathsf H+\mathsf M$. There are at most $2^{\mathsf B\mathsf M}$ fillings, and finitely many values of the gaps in the block and of the increments next to it. Positivity and compactness of the spectral and exit ranges therefore bound the four probabilities below by $p_0>0$. The choice $(e,f)=(1,0)$ gives this lower bound for the probability of one unit at $j$.

The cross ratio is Lipschitz on $[p_0,1]^4$, while its derivative in $x$ is $(1-t)(1+x)/(1-x)^3\ge1-t$. Since $|x(s)-x(s')|\ge z|s-s'|$, at least one of the four probabilities changes by at least $c|s-s'|$. The conditional total variation distance has the same lower bound. The inequality $\|P-Q\|_{\mathrm{TV}}\le\sqrt{1-\mathcal A^2}$ gives $\mathcal A\le1-c(s-s')^2$.
\end{proof}

\begin{proof}[{Proof of the upper bound in \eqref{eq:53}}]
Let $Y$ be as in \cref{lemma:fillings} and let $\mathcal A_y$ be the affinity of the conditional laws of the fillings given $Y=y$. By Cauchy--Schwarz,

\begin{equation}
 \mathcal A(P_s,P_{s'})^2
 =\left(\sum_y\sqrt{P_s(Y=y)P_{s'}(Y=y)}\,\mathcal A_y\right)^2
 \le\mathbb{E}_s[\mathcal A_Y^2].
\end{equation}

If at least $\kappa_0n$ intervals are selected, the affinities of the blocks multiply to at most $e^{-c\kappa_0n(s-s')^2}$. Let $p\le e^{-c'n}$ be the exceptional probability from \cref{lemma:blocks} and put $q=(s-s')^2\in[0,z^2]$. The squared affinity is at most
\begin{equation}
p+(1-p)e^{-2c\kappa_0nq}.
\end{equation}
The logarithm of this expression is convex in $q$ and vanishes at $q=0$. On $[0,z^2]$ it therefore lies below its chord, whose slope is at most $-cn$ for large $n$. Hence $\mathcal A(Q_s,Q_{s'})^2\le e^{-cn(s-s')^2}$ uniformly in $s,s'\in[0,s_*]$.
\end{proof}

Near the endpoint $s=z$ we bound the probability of the event $\mathcal E$. Call $j$ \emph{constrained} if $\mathcal E$ requires $m_j$ to be even. We reach $Q_s$ from $Q_{ts}$ by removing one horizontal strip. Since $ts\le tz$ stays away from $z$, the law $Q_{ts}$ has of order $n$ constrained columns of multiplicity one. Each of them remains odd after the removal with probability of order $z-s$.

\begin{lemma}[{odd multiplicities after removing one strip}]\label{lemma:parity}
Let $z$ and $\mathcal E$ be as in \cref{theorem:5}. Sample $\Lambda\sim Q_{ts}$ and remove one strip by the right-to-left recursion \eqref{eq:41} with $d=s$, which gives $\Lambda^-\sim Q_s$. There is a constant $c>0$, depending only on $a_-,a_+,t,v$, such that, uniformly for $0\le s\le z$ and all sufficiently large $n$,
\begin{equation}
Q_s(\mathcal E)=\mathbb{P}[\Lambda^-\in\mathcal E]\le e^{-cn(z-s)}.
\end{equation}

\end{lemma}

\begin{proof}
Put $x=s/z\in[0,1]$, the value of $x_j$ in \eqref{eq:41} for constrained $j$.

\emph{Many columns of multiplicity one.} Since $ts\le tz<z$, \cref{lemma:blocks,lemma:fillings} apply to $Q_{ts}$ with a fixed compact range. Take $j$ constrained in \cref{lemma:blocks}. Outside an event of probability $e^{-cn}$ there are at least $\kappa_0n$ conditionally independent blocks, each with $m_j(\Lambda)=1$ with probability at least $p_0$. For the number $N$ of blocks with $m_j(\Lambda)=1$ the conditional mean of $2^{-N}$ is at most $(1-p_0/2)^{\kappa_0n}$. Hence, for small $\epsilon$, with probability at least $1-e^{-c_1n}$ there are at least $\epsilon n$ constrained columns of multiplicity one. Choose them as a deterministic function of $\Lambda$, at spacing at least two.

\emph{One column.} Let $j$ be a chosen column and write $e_j$ and $f=e_{j+1}$ for the bits of the removed strip. Then $m_j(\Lambda^-)=1-e_j+f$, which is odd if $e_j=f$. Condition on the bits strictly to the right of $j+1$. We bound the probability of $e_j=f$ from below in two cases.

If $x\ge1/2$, then \eqref{eq:41} with $m=1$ gives, for the two values of $f$,
\begin{equation}
\mathbb{P}[e_j=0\mid f=0]=\frac{1-x}{1-tx},\qquad
\mathbb{P}[e_j=1\mid f=1]=\frac{x(1-x)}{1-tx}.
\end{equation}
Both are at least $(1-x)/2$, whatever the law of $f$.

If $x<1/2$, then $x_j$ and $x_{j+1}$ are both at most $1/2$. The choice $f=e_j=0$ has conditional probability at least $(1/2;t)_\infty^2$.

In both cases the conditional probability of $e_j=f$ is at least $c_2(1-x)$.

\emph{All columns.} The chosen pairs $\{j,j+1\}$ are disjoint. Reveal them from right to left. Given $\Lambda$ with $\epsilon n$ chosen columns, the probability that $e_j\ne f$ in every pair is at most
\begin{equation}
\bigl(1-c_2(1-x)\bigr)^{\epsilon n}\le e^{-c_3n(z-s)}.
\end{equation}
Put $q=z-s$ and $\epsilon_n=e^{-c_1n}$. Averaging over $\Lambda$ gives the uniform bound
\begin{equation}
Q_s(\mathcal E)\le\epsilon_n+(1-\epsilon_n)e^{-c_3nq}.
\end{equation}
The right side equals one at $q=0$. Its logarithm is convex in $q$ and at $q=z$ is at most $\log 2-n\min(c_1,c_3z)$. The chord on $[0,z]$ therefore bounds the logarithm by $-cnq$ for all sufficiently large $n$, uniformly in $q$.
\end{proof}

\begin{proof}[{Proof of the endpoint bounds in \eqref{eq:54}}]
\emph{Lower bound.} At $x=1$ recurrence \eqref{eq:21} gives $H_{2k+1}(-1)=0$ and $H_{2k}(-1)=\prod_{i=1}^k(1-t^{2i-1})>0$. Thus $\mathcal E$ is the support of $Q_z$ among partitions of length at most $n$. Put $x=s/z$. For constrained columns, positivity in \eqref{eq:21} gives $H_{2k}(-x)\ge x^k H_{2k}(-1)$. For $x\ge1/2$ the logarithms of these factors sum to at least $-Cn(1-x)$ since $\sum m_i\le n$. For $x<1/2$ the lower bound $(1/2;t)_\infty$ suffices. For the other columns the arguments have modulus at most $z^2<1$, so the first derivative bound used above applies. Including \eqref{eq:20} gives $Q_s/Q_z\ge e^{-Cn(z-s)}$ on $\mathcal E$. Multiplying by $Q_z^2$, taking square roots and summing over $\mathcal E$ proves the lower estimate.

\emph{Upper bound.} Since $Q_z(\mathcal E)=1$, the Cauchy--Schwarz inequality gives $\mathcal A(Q_s,Q_z)\le\sqrt{Q_s(\mathcal E)}$. \cref{lemma:parity} bounds the right side.
\end{proof}

\subsection{A Poisson limit at the critical endpoint}\label{sec:poisson}

At $v=1$ all columns are constrained, and each odd multiplicity costs one power of $1-s$, as \eqref{eq:58} shows. With of order $n$ occupied columns and $1-s=\tau/n$, the number of odd multiplicities is a sum of many rare events, which is why its limit is Poisson.

\begin{theorem}[{critical endpoint}]\label{theorem:6}
Take $a_i=a\in(0,1)$, $v=1$, fixed $0\le t<1$ and $Q^{[n]}_\tau=Q_{1-\tau/n}$. Put $D=\#\{j:m_j\text{ odd}\}$ and $\xi=2a/(1-a^2)$. For every $\tau_0>0$, uniformly for $0\le\tau\le\tau_0$, the law of $D$ is within $O_{a,t,\tau_0}(n^{-1/2})$ in total variation of $\mathrm{Pois}(\xi\tau)$. Conversely, a Markov kernel determined by $a,t,\tau_0,n$ maps $\mathrm{Pois}(\xi\tau)$ to a law on partitions within $O_{a,t,\tau_0}(n^{-1/2})$ in total variation of $Q^{[n]}_\tau$. In particular, uniformly for $\tau,\tau'\in[0,\tau_0]$,

\begin{equation}
\begin{aligned}
 \mathcal A(Q^{[n]}_\tau,Q^{[n]}_{\tau'})&\longrightarrow
 \exp\!\left[-\tfrac12\xi(\sqrt{\tau}-\sqrt{\tau'})^2\right],\\
 \|Q^{[n]}_\tau-Q^{[n]}_0\|_{\mathrm{TV}}&\longrightarrow 1-e^{-\xi\tau}.
\end{aligned}\label{eq:57}
\end{equation}

\end{theorem}

The proof has three steps. \cref{lemma:concentration} bounds the multiplicities and the deviation of the height by order $\sqrt n$. From this, \cref{lemma:likelihood} shows that the likelihood ratio between two values of $\tau$ is asymptotically a function of $D$. \cref{lemma:reconstruction} then finds the law of $D$ from its generating function and recovers the partition from $D$ by conditioning at one reference value of $\tau$.

\begin{lemma}[{multiplicities and height near criticality}]\label{lemma:concentration}
Take $a_i=a\in(0,1)$ and $v=1$.

\begin{lemparts}
\item\label{lem:splitmoment} There is a constant $C$ depending only on $a$ and $t$ such that, for $\lambda\sim\mathfrak w_{1,1}$,
\begin{equation}
\mathbb{E}\!\left[\sum_i m_i(\lambda)^2+(\lambda'_1-\mathfrak m_1n)^2\right]\le Cn.
\end{equation}

\item\label{lem:nearcrit} Fix $\tau_*>0$ and write $\mathbb{E}_*[\cdot]$ for expectation under $Q^{[n]}_{\tau_*}$. For all sufficiently large $n$, with a constant $C_*$ depending only on $\tau_*,a,t$,
\begin{equation}
\mathbb{E}_*\Bigl[\max_i m_i+|L_1-\mathfrak m_1n|\Bigr]\le C_*\sqrt n.
\end{equation}
\end{lemparts}
\end{lemma}

\begin{proof}
Use \cref{lemma:4.1} at $w=v=1$ to obtain $\kappa\sim\mathfrak w_{0,1}$ by deletions from $\lambda$. By \eqref{eq:30}, conditional on $\lambda$ the number $\odd(\kappa)$ is a sum of independent terms, $m_i(\lambda)-d_i$ for odd $i$ and $d_i$ for even $i$. Each has the symmetric law $\mathrm{RS}_{m_i(\lambda)}(1)$, so the conditional mean of the sum is $\lambda'_1/2$.

Since $1\le\binom mk_t\le(t;t)_\infty^{-1}$, the law $\mathrm{RS}_m(1)$ dominates $(t;t)_\infty$ times uniform mass on $\{0,\ldots,m\}$ pointwise. Its variance is therefore at least $c_tm^2$. The unconditional law of $\odd(\kappa)$ is binomial with parameters $n$ and $a/(1+a)$ by \cref{thm:sum}, with mean $\mathfrak m_1n/2$. The decomposition of the variance into its conditional parts gives
\begin{equation}
\begin{aligned}
\frac{an}{(1+a)^2}&=\operatorname{Var}[\odd(\kappa)]\\
&\ge c_t\,\mathbb{E}\Bigl[\sum_i m_i(\lambda)^2\Bigr]+\tfrac14\,\mathbb{E}\bigl[(\lambda_1'-\mathfrak m_1n)^2\bigr].
\end{aligned}
\end{equation}

By Cauchy--Schwarz, $\mathbb{E}[\max_i m_i(\lambda)+|\lambda_1'-\mathfrak m_1n|]\le C\sqrt n$. The same bound holds for $\kappa$, because $m_i(\kappa)\le m_i(\lambda)+m_{i+1}(\lambda)$ and $\kappa'_1=\lambda'_1-d_1$ with $d_1\le m_1(\lambda)$. Adding exit to $\kappa$ lowers each column by at most $\max_i\Delta_i(n)$, whose mean is $O(\log(n+1))$ by \eqref{eq:4}.
\end{proof}

\begin{lemma}[{uniform likelihood}]\label{lemma:likelihood}
Fix $\tau_*>0$, put $s(\tau)=1-\tau/n$ and let $\mathbb{E}_*[\cdot]$ and $C_*$ be as in \cref{lemma:concentration}, where $C_*$ may change from line to line. The ratio $\mathcal L_\tau=Q^{[n]}_\tau/Q^{[n]}_{\tau_*}$ extends by \eqref{eq:1} and \eqref{eq:20} to complex $\tau$ with $|\tau|\le\tau_*$. For sufficiently large $n$,

\begin{equation}
\mathbb{E}_*\left[\sup_{|\tau|\le\tau_*}
 \left|\mathcal L_\tau-e^{\xi(\tau_*-\tau)}(\tau/\tau_*)^D\right|\right]\le C_* n^{-1/2},
 \qquad 0^0=1.
\end{equation}

\end{lemma}

\begin{proof}
We write the likelihood exactly, isolate the power $(\tau/\tau_*)^D$, and show that everything else is close to $e^{\xi(\tau_*-\tau)}$.

\emph{One multiplicity.} Recurrence \eqref{eq:21} expresses $H_m(-s)$ as a sum over tilings of $\{1,\dots,m\}$ by singletons of weight $1-s$ and dominoes ending at $j$ of weight $s(1-t^{j-1})$. Near $s=1$ singletons have small weight, so the main term uses as few as parity allows. With $r=m\bmod 2$,

\begin{equation}
 H_m(-s)=(1-s)^r s^{(m-r)/2}
 \sum_{\ell\ge0} b_{m,\ell}\left((1-s)^2/s\right)^\ell .\label{eq:58}
\end{equation}

Singleton positions determine the tiling, so $0\le b_{m,\ell}\le\binom{m}{r+2\ell}$. Every minimal tiling contributes at least $(t;t)_\infty$ and a lone singleton can occupy any odd position. Thus $b_{m,0}\ge c_t(m+1)^r$. Let $U_m(\tau)$ be the sum in \eqref{eq:58} at $s=s(\tau)$ divided by $b_{m,0}$. For $n>4\tau_*$ and $m\le n$,

\begin{equation}
 |U_m(\tau)-1|\le C_t\sum_{\ell\ge1}
 \frac{(2\tau_*m/n)^{2\ell}}{(r+2\ell)!}
 \le C_*\frac{m^2}{n^2}.
\end{equation}

Here $U_m(\tau_*)\ge1$.

\emph{The exact ratio.} Each odd multiplicity contributes one factor $(1-s(\tau))/(1-s(\tau_*))=\tau/\tau_*$. Collecting the powers of $s(\tau)$ in \eqref{eq:58} and the normalization \eqref{eq:20} gives

\begin{equation}
\mathcal L_\tau=\left(\frac\tau{\tau_*}\right)^D
 \left(\frac{1-as(\tau_*)}{1-as(\tau)}\right)^n
 \left(\frac{s(\tau)}{s(\tau_*)}\right)^{(L_1-D)/2}
 \prod_i\frac{U_{m_i}(\tau)}{U_{m_i}(\tau_*)}.\label{eq:59}
\end{equation}

The last product differs from one by at most $\exp(C_*\sum_i m_i^2/n^2)-1\le C_*\max_i m_i/n$, since $\sum m_i=L_1\le n$. All factors after $(\tau/\tau_*)^D$ are uniformly bounded.

\emph{An exponential moment of $D$.} The same formula holds with $2\tau_*$ in place of $\tau_*$. At $\tau=\tau_*$ its first factor is $2^{-D}$ and the others are bounded by a constant, so pointwise
\begin{equation}
2^{D(\lambda)}\,Q^{[n]}_{\tau_*}(\lambda)\le C_*\,Q^{[n]}_{2\tau_*}(\lambda).
\end{equation}
Summing over $\lambda$ gives $\mathbb{E}_*[2^D]\le C_*$, and in particular $\mathbb{E}_*[D]\le C_*$.

\emph{The two middle powers.} For fixed $a,\tau_*$ and sufficiently large $n$, Taylor expansion at one gives, uniformly on the disk $|\tau|\le\tau_*$,
\begin{equation}
\begin{aligned}
n\log\frac{1-as(\tau_*)}{1-as(\tau)}&=(\tau_*-\tau)\frac a{1-a}+O_{\tau_*}(n^{-1}),\\
\frac{L_1-D}2\log\frac{s(\tau)}{s(\tau_*)}&=(\tau_*-\tau)\frac{\mathfrak m_1}2+O_{\tau_*}\!\left(\frac{1+|L_1-\mathfrak m_1n|+D}{n}\right).
\end{aligned}
\end{equation}
The first term comes from normalization and the second from the typical number of rows. Their coefficients add up to $a/(1-a)+a/(1+a)=\xi$.

\emph{Combining the estimates.} For $|\tau|\le\tau_*$,
\begin{equation}
\mathcal L_\tau=\left(\frac\tau{\tau_*}\right)^De^{\xi(\tau_*-\tau)}(1+\eta_\tau),\qquad
|\eta_\tau|\le C_*\,\frac{1+|L_1-\mathfrak m_1n|+D+\max_im_i}{n},
\end{equation}
because $L_1$, $D$ and $\max_im_i$ lie between $0$ and $n$, so that all exponents are bounded. Since $|\tau/\tau_*|\le1$, the supremum in the lemma is at most a constant times the bound on $|\eta_\tau|$. Taking expectations, \cref{lem:nearcrit} and $\mathbb{E}_*[D]\le C_*$ give the rate $n^{-1/2}$.
\end{proof}

\begin{lemma}[{count and reconstruction}]\label{lemma:reconstruction}
Fix $\tau_0>0$, take $\tau_*=2\tau_0$ and put $\nu_\tau=\mathrm{Pois}(\xi\tau)$. Let $\Gamma_n(k,\cdot)$ be the law $Q^{[n]}_{\tau_*}$ conditional on $D=k$, and the point mass at the empty partition if $D=k$ has probability zero. For large $n$, uniformly for $0\le\tau\le\tau_0$,

\begin{equation}
 \|Q^{[n]}_\tau\circ D^{-1}-\nu_\tau\|_{\mathrm{TV}}
 +\|Q^{[n]}_\tau-\nu_\tau \Gamma_n\|_{\mathrm{TV}}
 \le C_* n^{-1/2}.
\end{equation}

\end{lemma}

\begin{proof}
Let $\mu_*$ be the law of $D$ under $Q^{[n]}_{\tau_*}$. By \eqref{eq:59} the ratios $\mathcal L_\tau$ are analytic on a neighbourhood of the disk $|\tau|\le\tau_*$ for large $n$. They depend on $\lambda$ only through the multiplicities up to permutation, for which there are finitely many possibilities. Thus $\mathbb{E}_*[\mathcal L_\tau]=1$ on the disk by continuation from $[0,\tau_*]$. With $\tau=\tau_*y$ in \cref{lemma:likelihood},

\begin{equation}
 \sup_{|y|\le1}\left|\sum_k\mu_*(k)y^k-e^{\xi\tau_*(y-1)}\right|\le C_* n^{-1/2}.
\end{equation}

Cauchy's formula gives $|\mu_*(k)-\nu_{\tau_*}(k)|\le C_*n^{-1/2}$ for every $k$. These errors become summable on passing from $\tau_*$ to $\tau\le\tau_*/2$. Indeed $\nu_\tau=g_\tau\nu_{\tau_*}$ with $g_\tau(k)=e^{\xi(\tau_*-\tau)}(\tau/\tau_*)^k\le e^{\xi\tau_*}2^{-k}$. Thus $\|g_\tau\mu_*-\nu_\tau\|_1\le C_* n^{-1/2}$.

By \cref{lemma:likelihood} the finite measure $g_\tau(D)Q^{[n]}_{\tau_*}$ is within $C_* n^{-1/2}$ in $\ell^1$ of $Q^{[n]}_\tau$. Its image under $D$ is $g_\tau\mu_*$ and it equals $(g_\tau\mu_*)\Gamma_n$. The map $D$ and the kernel $\Gamma_n$ contract the $\ell^1$ norm, which proves both bounds.
\end{proof}

\begin{proof}[{Proof of \cref{theorem:6}}]
\cref{lemma:reconstruction} gives both directions. A Markov kernel contracts total variation and can only increase affinity, by Cauchy--Schwarz. The map $D$ gives one inequality in each line of \eqref{eq:57}, and $\Gamma_n$ gives the reverse inequality up to vanishing errors. For affinity use $\|\sqrt P-\sqrt Q\|_2^2\le2\|P-Q\|_{\mathrm{TV}}$. The Poisson affinity is $e^{-\xi(\tau+\tau')/2}\sum_{k\ge0}(\xi\sqrt{\tau\tau'})^k/k!$, and $\nu_0$ is concentrated at zero. This gives \eqref{eq:57}.
\end{proof}

\subsection{Detecting the exit rate from the height}\label{sec:heightsees}

The six-vertex height is the top line, so it distinguishes two reservoirs at most as well as the whole chain does. At $v=1$ and $s=1-\tau/n$, however, its parity is enough to reach the same scale.

\begin{corollary}[{separation by the height}]\label{corollary:height}
For the reservoir $(s,v)$ let $Q^{\mathrm{row}}_s$ be the law of the last-row height process $(h(j,n))_{1\le j\le n}$ and $Q^{\mathrm{cor}}_s$ that of the corner height $h(n,n)$.
\begin{thmparts}
\item\label{cor:rowheight} In the setting of \cref{theorem:5}, with the constants of \eqref{eq:53} and \eqref{eq:54},
\begin{equation}
\mathcal A(Q^{\mathrm{row}}_s,Q^{\mathrm{row}}_{s'})\ge e^{-Cn(s-s')^2},\qquad
\mathcal A(Q^{\mathrm{row}}_s,Q^{\mathrm{row}}_z)\ge e^{-Cn(z-s)}.
\end{equation}
In particular the total variation distance between the height processes at $s,s'\le s_*$ tends to zero if $n(s-s')^2\to0$.
\item\label{cor:cornerheight} In the setting of \cref{theorem:6}, uniformly for $0\le\tau\le\tau_0$,
\begin{equation}
\tfrac12\bigl(1-e^{-2\xi\tau}\bigr)+o(1)\le
\|Q^{\mathrm{cor}}_{1-\tau/n}-Q^{\mathrm{cor}}_1\|_{\mathrm{TV}}\le1-e^{-\xi\tau}+o(1).
\end{equation}
\end{thmparts}
\end{corollary}

\begin{proof}
By \eqref{eq:24}, which holds on the closed range \eqref{eq:params} at fixed $n$, the height process is the image of the ascending chain under $\lambda^{(j)}\mapsto\ell(\lambda^{(j)})$. Passing to an image can only increase affinity and decrease total variation, and by \eqref{eq:23} the chain has the affinity of its terminal partition. The lower bounds in \eqref{eq:53} and \eqref{eq:54} give the first part, with $\|P-Q\|_{\mathrm{TV}}\le\sqrt{1-\mathcal A^2}$ for the last statement. The second line of \eqref{eq:57} gives the upper bound in the second part. For the lower bound, $L_1=\sum_jm_j$ has the parity of $D$. The event that $L_1$ is odd has probability zero under $Q_1$ and probability $\tfrac12(1-e^{-2\xi\tau})+O(n^{-1/2})$ under $Q^{[n]}_\tau$, by \cref{theorem:6} and the Poisson generating function at $-1$.
\end{proof}

\section{Diffusive endpoints and contacts at fixed width}\label{sec:width}

The scales of \cref{sec:currents} come from a number of occupied columns that grows with $n$. With at most $d$ columns there are $d-1$ gaps between lines, and one can see the contribution of a single gap. The effect of exit on the weight decays exponentially in the gap, so the total variation distance is determined by how often a gap is of order one. After division by $\sqrt n$ such a gap has size $n^{-1/2}$, and the limiting density vanishes linearly there, which gives the probability $n^{-1}$ in \cref{theorem:8}.

\subsection{The tilted endpoint density}\label{sec:density}

Fix $d\ge1$, $a_i\equiv a\in(0,1)$ and $t\in[0,1)$. The \emph{fixed-width model} is the ascending chain \eqref{eq:22} conditioned on $\lambda^{(n)}_1\le d$. Then every $\lambda^{(j)}$ has at most $d$ columns, and the model consists of $d$ lines $L_1\ge\dots\ge L_d\ge0$. Put

\begin{equation}
p=\frac a{1+a},\qquad \varsigma_n=\sqrt{np(1-p)},\qquad v_n=e^{-\theta/\varsigma_n},\qquad Y_i=\frac{L_i(n)-np}{\varsigma_n},\label{eq:60}
\end{equation}

with $\theta\in\mathbb R$ fixed, and write $V(y)=\prod_{i<j}(y_i-y_j)$ and $S(y)=\sum_{i=1}^d(-1)^{i+1}y_i$. The \emph{chamber} is the open set $\{y\in\mathbb R^d:y_1>\dots>y_d\}$. We keep $-1<u\le0$ fixed and take $n$ large enough that $-u<e^{-|\theta|/\varsigma_n}=\min(v_n,1/v_n)$.

\begin{theorem}[{fixed-width endpoint law}]\label{theorem:7}
In the fixed-width model with wall $(u,v_n)$, where $-1<u\le0$ is fixed, the vector $Y$ converges in law and with all moments to the law on the chamber with density

\begin{equation}
f_\theta(y)=\frac1{Z_{d,\theta}}\,V(y)\,\exp\Bigl\{-\tfrac12|y|^2-\theta S(y)\Bigr\},\label{eq:61}
\end{equation}

where $Z_{d,\theta}$ is the normalizing constant.

The limit does not depend on $u$ or on $t$, and the total variation distance between the laws of the whole chain at $u$ and at $0$ tends to zero.

\end{theorem}

At $\theta=0$ this is the ordered eigenvalue density of the Gaussian orthogonal ensemble in the convention with weight $e^{-y^2/2}$. The tilt $\theta S(y)$ comes from the factor $v_n^{\odd(\lambda)}$, since $\odd(\lambda)=L_1-L_2+L_3-\cdots$. \cref{fig:tilt} shows the convergence of the mean first gap for three lines.

\emph{Reduction to walks.} Let $\delta_i=d-i$, $N_d=\binom d2$ and $X_i(k)=L_i(k)+\delta_i$. By the branching rule \eqref{eq:11}, a step of the chain multiplies the weight by $a$ for each line that moves and by $1-t^{g-1}$ for each $i<d$ such that the shifted gap $g_i=X_i-X_{i+1}$ decreases from $g$ to $g-1$. After division by $(1+a)^{dn}$ the fixed-width model with wall $(0,v)$ is therefore the law of $d$ independent Bernoulli($p$) walks started at $\delta$, weighted by $\mathbf 1_{E_n}W_n\,v^{\odd(\lambda^{(n)})}$, where $E_n$ is the event that the walks stay strictly ordered up to time $n$ and

\begin{equation}
W_n=\prod_{k<n}\ \prod_{i<d:\ g_i(k+1)=g_i(k)-1}\bigl(1-t^{g_i(k)-1}\bigr)\ \in(0,1]\quad\text{on }E_n.\label{eq:62}
\end{equation}

We set $W_n=0$ off $E_n$. Moreover $\odd(\lambda^{(n)})=S(L(n))$, so $v_n^{\odd(\lambda^{(n)})}$ equals $e^{-\theta S(Y)}$ up to a deterministic factor. Below, $\mathbb{P}$ and $\mathbb{E}$ refer to the independent Bernoulli walks before weighting.

At $t=0$ the weight $W_n$ equals one on $E_n$ and the law of the endpoint is explicit. For general $t$, $W_n$ acquires a factor below one each time a small gap shrinks. Ordered walks separate diffusively, so if the gaps at the endpoint are of order $\varsigma_n$, small gaps occur mainly near the start. The conditional mean of $W_n$ given the endpoint then tends to a constant.

\emph{The kernel.} Let $b_r$ be the binomial$(r,p)$ mass function. Bernoulli walks cannot cross without meeting, so by the Karlin--McGregor formula \cite{KM59} the walks killed at the first collision have transition kernel $K_r(x,x')=\det[b_r(x'_j-x_i)]_{i,j\le d}$. Fourier inversion gives
\begin{equation}
b_r(l)=\frac1{2\pi}\int_{-\pi}^{\pi}e^{-i(l-rp)\zeta}\,\chi(\zeta)^r\,d\zeta,\qquad
\chi(\zeta)=e^{-ip\zeta}(1-p+pe^{i\zeta}).
\end{equation}
We use this formula to extend $b_r$ to real arguments. Since $|\chi(\zeta)|\le e^{-c\zeta^2}$ on $[-\pi,\pi]$, each derivative gains a factor $(r+1)^{-1/2}$; explicitly, $|b_r^{(q)}|\le C_q(r+1)^{-(q+1)/2}$.

\begin{lemma}[{Karlin--McGregor kernel}]\label{lemma:kernel}
Let $x,x'\in\mathbb Z^d$ be strictly decreasing and $r$ a nonnegative integer. All sums over positions are over strictly decreasing integer vectors. The constants $C$ depend only on $d$ and $p$.

\begin{lemparts}
\item\label{lem:packed} Start at $\delta$ \cite{KOR02}. One has
\begin{equation}
K_r(\delta,x')=\mathcal C_r\,V(x')\prod_{j=1}^db_{r+d-1}(x'_j),\qquad \mathcal C_r\asymp(r+1)^{-N_d}.\label{eq:63}
\end{equation}

\item\label{lem:kernelratio} General start. One has
\begin{equation}
K_r(x,x')\le C\,V(x)\,(r+1)^{-(d+N_d)/2}.\label{eq:64}
\end{equation}
Moreover, for fixed $x$ and a fixed nonnegative integer $m$, $K_{n-m}(x,x')/K_n(\delta,x')\to V(x)/V(\delta)$ as $n\to\infty$, uniformly for $(x'-np)/\varsigma_n$ in compact subsets of the chamber.

\item\label{lem:kernelsum} Fixed gap at the start. For $i<d$ and $h\ge1$,
\begin{equation}
\sum_{w:\,w_i-w_{i+1}=h}K_r(w,x')\le\frac{C\,h}{r+1}.\label{eq:65}
\end{equation}
\end{lemparts}
\end{lemma}

The proof is in \cref{app:kernel}.

\begin{proof}[{Proof of \cref{theorem:7}}]
\emph{The case $t=0$.} Then $W_n\equiv1$ on $E_n$. Put $y=(x'-np)/\varsigma_n$, so $Y=y-\delta/\varsigma_n$ at this endpoint. By the local limit theorem for the binomial law and \eqref{eq:63}, uniformly on compact subsets of the chamber,
\begin{equation}\label{eq:packedlimit}
\varsigma_n^{d+N_d}K_n(\delta,x')e^{-\theta S(Y)}
=(2\pi)^{-d/2}V(y)e^{-|y|^2/2-\theta S(y)}+o(1).
\end{equation}
Here $\varsigma_n^{2N_d}\mathcal C_n\to1$. The Gaussian bound $b_r(l)\le C(r+1)^{-1/2}e^{-c(l-rp)^2/(r+1)}$ bounds the left side by $Ce^{-c|y|^2}$. Thus the Riemann sums converge also with any fixed polynomial weight, and normalization gives \eqref{eq:61}.

\emph{Reduction at general $t$.} It suffices to show that $\overline W_n(x'):=\mathbb{E}[W_n\mid E_n,X(n)=x']$ converges to a positive constant, uniformly for $(x'-np)/\varsigma_n$ in compact subsets of the chamber. The constant then cancels in the normalization, and $W_n\le1$ gives the tails. Constants below depend on $d$, $p$, $t$ and the compact set.

\emph{Small gaps are rare away from the start.} Under the walks conditioned on $E_n$ and $X(n)=x'$, the Markov property gives
\begin{equation}
\begin{aligned}
\mathbb{P}\bigl[g_i(k)=h\,\big|\,E_n,X(n)=x'\bigr]
&=\sum_{w:\,w_i-w_{i+1}=h}\frac{K_k(\delta,w)\,K_{n-k}(w,x')}{K_n(\delta,x')}\\
&\le\begin{cases}
Ch^2(k+1)^{-3/2}, & k\le n/2,\\[2pt]
Ch^2n^{-1/2}(n-k+1)^{-1}, & k>n/2.
\end{cases}
\end{aligned}
\end{equation}
To prove the bound, note that the denominator is at least $c\,n^{-(d+N_d)/2}$ by \eqref{eq:63}. For $k\le n/2$, use \eqref{eq:63} with one factor $h$ of $V(w)$ kept and the others absorbed in the Gaussian factors. This gives
\begin{equation}
K_k(\delta,w)\le Ch(k+1)^{-(d+N_d+1)/2}e^{-c|w-kp|^2/(k+1)}.
\end{equation}
Use \eqref{eq:64} for the second kernel, again keeping one factor $h$ of $V(w)$. The remaining factors of $V(w)$ contribute $(k+1)^{(N_d-1)/2}$ and the sum over the $d-1$ free coordinates contributes $(k+1)^{(d-1)/2}$. For $k>n/2$, the first kernel divided by the denominator is at most $Ch/\sqrt n$, and \eqref{eq:65} bounds the sum of the second kernel by $Ch/(n-k+1)$.

\emph{Factors after time $m$.} Since $\sum_{h\ge2}h^2\,|\log(1-t^{h-1})|<\infty$, summing the bound over $k\ge m$ gives, for $m\le n/2$,

\begin{equation}
\mathbb{E}\bigl[-\log(W_n/W_m)\,\big|\,E_n,X(n)=x'\bigr]\le C\Bigl((m+1)^{-1/2}+n^{-1/2}\log(n+1)\Bigr).\label{eq:66}
\end{equation}

\emph{Factors before time $m$.} For fixed $m$, $\mathbb{E}[W_m\mid E_n,X(n)=x']$ is a finite sum over initial segments ending at $x$, each weighted by $K_{n-m}(x,x')/K_n(\delta,x')$. By \cref{lem:kernelratio} this weight tends to $V(x)/V(\delta)$, so the sum converges to a number $\varpi_m$ that does not depend on $x'$. Since $0\le W_m-W_n\le-\log(W_n/W_m)$, the estimate \eqref{eq:66} gives
\begin{equation}
\limsup_{n\to\infty}\sup_{x'}|\overline W_n(x')-\varpi_m|\le C(m+1)^{-1/2},
\end{equation}
the supremum being over the endpoints in the compact set. Hence $\overline W_n(x')\to\varpi:=\lim_m\varpi_m$ uniformly, and the limit is positive by Jensen's inequality and \eqref{eq:66} with $m=0$.

\emph{Normalization and exit.} Let $\mathcal Z_n$ be the sum of $K_n(\delta,x')\overline W_n(x')e^{-\theta S(Y)}$ over the possible endpoints. The Gaussian bound used for \eqref{eq:packedlimit} and the limit of $\overline W_n$ give
\begin{equation}\label{eq:weightednorm}
\varsigma_n^{N_d}\mathcal Z_n\longrightarrow (2\pi)^{-d/2}\varpi Z_{d,\theta}>0.
\end{equation}
This proves the endpoint and moment limits at pure injection. The unnormalized weight ratio of the walls $(u,v_n)$ and $(0,v_n)$ is $\prod_{i\le d}H_{m_i}(u_i)$ with $u_i=u/v_n$ for odd $i$, $u_i=uv_n$ for even $i$ and $m_d=L_d(n)$. The first $d-1$ gaps diverge in probability because the limit law has a density, and $m_d/n\to p>0$ in probability. As $|u_i|\le r<1$ for large $n$, the sums defining $H_{m_i}(u_i)$ are dominated by $\sum_{k\ge0}r^k/(t;t)_k$. Thus the ratio is bounded and converges in probability to $(u;t)_\infty^{-d}$. The normalized ratio tends to $1$ in $L^1$, which gives total variation convergence for the whole chain. Since it is bounded, the moments of $Y$ converge as well.
\end{proof}

\subsection{The probability of a contact}\label{sec:contacts}

For $i<d$ let $\mathcal F_i$ be the \emph{face} of the chamber on which $y_i=y_{i+1}$ and all other inequalities are strict. Let $V_i^\circ$ be the product defining $V$ without the factor $y_i-y_{i+1}$, and write $dy_{\widehat i}$ for Lebesgue measure in the $d-1$ coordinates other than $y_i$. Put

\begin{equation}
\begin{aligned}
 A_i&=\frac1{Z_{d,\theta}}\int_{\mathcal F_i}V_i^\circ(y)
 e^{-|y|^2/2-\theta S(y)}\,dy_{\widehat i},\\
 c_m&=(t;t)_\infty^2 H_m(1)/(t;t)_m,\qquad R_m=(u;t)_\infty H_m(u).
 \end{aligned}\label{eq:67}
\end{equation}

\begin{theorem}[{contact and total variation}]\label{theorem:8}
Under the hypotheses of \cref{theorem:7} let $P^{(d)}_u$ denote the law of the fixed-width model with wall $(u,v_n)$. For every $i<d$ and fixed nonnegative integer $m$,

\begin{equation}
\varsigma_n^2 P^{(d)}_u(G_i=m)\ \longrightarrow\ A_i c_m R_m.\label{eq:68}
\end{equation}

With $A=\sum_{i<d}A_i$,

\begin{equation}
\varsigma_n^2\|P^{(d)}_u-P^{(d)}_0\|_{\mathrm{TV}}\longrightarrow
 \frac A2\left(\sum_{m\ge0}c_m|R_m-1|+
 \left|\sum_{m\ge0}c_m(R_m-1)\right|\right).\label{eq:69}
\end{equation}

\end{theorem}

The limit in \eqref{eq:69} is strictly positive if $d\ge2$ and $u<0$. In \eqref{eq:68} the constant $A_i$ comes from the density near the face, $c_m$ from the bulk weight $W_n$ near the endpoint, and $R_m$ from exit. The product $H_m(1)H_m(u)/(t;t)_m$ is the weight in \eqref{eq:6} at $z=1$ before normalization. \cref{tab:2,fig:contact} show the convergence in \eqref{eq:68} for three lines.

The proof has three steps. \cref{lemma:facekernel} gives kernel bounds that keep track of a small gap at the endpoint. \cref{lemma:gapwalk} computes the mean weight collected by this gap near the endpoint. \cref{lemma:simpleface} combines them.

In this subsection $i<d$ and a positive integer $h$ are fixed, $\mathcal K$ is a compact subset of $\mathcal F_i$, and $x'$ is a strictly decreasing endpoint with $x'_i-x'_{i+1}=h$. We write $y$ for the vector $(x'-np)/\varsigma_n$ with its $i$th coordinate set equal to the $(i+1)$st, so that $y\in\mathcal F_i$.

\begin{lemma}[{kernel near a face}]\label{lemma:facekernel}
Let $r$ be a nonnegative integer and let $x\in\mathbb Z^d$ be strictly decreasing. The constants $C$ in the first two bounds depend only on $d$ and $p$.

\begin{lemparts}
\item\label{lem:facebound} One has
\begin{equation}
 K_r(x,x')\le Ch\,V(x)(r+1)^{-(d+N_d+1)/2}.
\end{equation}

\item\label{lem:facesum} For $j<d$ and $l\ge1$,
\begin{equation}
 \sum_{w:\,w_j-w_{j+1}=l} K_r(w,x')\le Chl(r+1)^{-3/2}.
\end{equation}

\item\label{lem:faceratio} Fix an integer $M\ge0$. Let $x$ be a strictly ordered position reachable from $\delta$ in $M$ steps, let $w$ be a strictly ordered position from which $x'$ can be reached in $M$ steps, and put $h'=w_i-w_{i+1}$. Uniformly over these $x,w$ and over $y\in\mathcal K$,
\begin{equation}
\frac{K_{n-2M}(x,w)}{K_n(\delta,x')}
 =\frac{V(x)}{V(\delta)}\frac{h'}h+O_{\mathcal K,M,h}(\varsigma_n^{-1}).\label{eq:70}
\end{equation}
\end{lemparts}
\end{lemma}

The proof is in \cref{app:kernel}.

Now read the gap backwards in time from the endpoint. The difference of two Bernoulli walks is a symmetric walk with steps $\pm1$ of probability $p(1-p)$ each, and it must stay positive. The factor $h'/h$ in \eqref{eq:70} weights its paths by the ratio of final to initial position. Since $l\mapsto l$ is harmonic for the walk killed at zero, this gives a Markov chain on $\{1,2,\dots\}$, the walk conditioned to stay positive.

\begin{lemma}[{mean weight of the reversed gap}]\label{lemma:gapwalk}
Let $(l_k)_{k\ge0}$ be the Markov chain on $\{1,2,\dots\}$ that jumps from $l$ to $l\pm1$ with probabilities $p(1-p)(l\pm1)/l$ and otherwise stays at $l$, and let $\mathbb{E}_h$ be the expectation for $l_0=h$. Give weight $1-t^l$ to each jump $l\to l+1$ and weight one to every other move, and let $\Theta_M$ be the product of the first $M$ weights. Set $F_0=0$ and $F_l=c_{l-1}$ for $l\ge1$, with $c_m$ from \eqref{eq:67}. Then
\begin{equation}
2F_l=(1-t^l)F_{l+1}+F_{l-1}\quad(l\ge1),\qquad F_l/l\longrightarrow1.\label{eq:71}
\end{equation}
Consequently, for every $h\ge1$,
\begin{equation}
\mathbb{E}_h\left[\Theta_M\,\frac{F_{l_M}}{l_M}\right]=\frac{c_{h-1}}{h}\quad(M\ge0),\qquad
\lim_{M\to\infty}\mathbb{E}_h[\Theta_M]=\frac{c_{h-1}}h .
\end{equation}

\end{lemma}

\begin{proof}
The recurrence in \eqref{eq:71} is \eqref{eq:21} with argument $+1$, divided by $(t;t)_{l-1}$. For the limit, write
\begin{equation}
F_l=(t;t)_\infty^2\sum_{j=0}^{l-1}\frac1{(t;t)_j(t;t)_{l-1-j}} .
\end{equation}
All but a vanishing fraction of the bounded summands approach $(t;t)_\infty^{-2}$.

\emph{Harmonicity.} Start the chain at $l$. The mean of the first weight times $F_{l_1}/l_1$ is
\begin{equation}
\begin{aligned}
&\bigl(1-2p(1-p)\bigr)\frac{F_l}l
 +\frac{p(1-p)}{l}\bigl[(1-t^l)F_{l+1}+F_{l-1}\bigr]\\
&\qquad=\frac{F_l}l+\frac{p(1-p)}l\Bigl[(1-t^l)F_{l+1}+F_{l-1}-2F_l\Bigr]=\frac{F_l}l .
\end{aligned}
\end{equation}
At $l=1$ the downward term is absent, in agreement with $F_0=0$. Iterating for $M$ steps gives the first identity.

\emph{Removing the factor $F_{l_M}/l_M$.} The probability that the chain started at $h$ is at a fixed $k$ after $M$ steps is at most $(k/h)\,C/\sqrt{M+1}$, by the local bound for the walk without killing. Hence $l_M\to\infty$ in probability. The bounded factor $F_{l_M}/l_M$ therefore tends to one in mean. Since $0\le\Theta_M\le1$, replacing this factor by one changes the first identity by $o(1)$ as $M\to\infty$.
\end{proof}

\begin{lemma}[{conditional weight near a face}]\label{lemma:simpleface}
Uniformly for $y\in\mathcal K$, the conditional mean $\overline W_n(x')$ in the proof of \cref{theorem:7} tends to $\varpi\,c_{h-1}/h$, where $\varpi>0$ is its limit in the chamber.

\end{lemma}

\begin{proof}
\emph{Discarding the middle.} For $y\in\mathcal K$, \eqref{eq:63} gives $K_n(\delta,x')\asymp h n^{-(d+N_d+1)/2}$. Consider the event $g_j(k)=l$ for the walks conditioned on $E_n$ and $X(n)=x'$.

For $k\le n/2$ use \cref{lem:facebound} in place of \eqref{eq:64}. The factor $h$ cancels against the denominator, and the estimate for $k\le n/2$ in \cref{sec:density} again bounds the probability by $Cl^2(k+1)^{-3/2}$. For $k>n/2$ the ratio $K_k(\delta,w)/K_n(\delta,x')$ is at most $Cl/h$ by \eqref{eq:63} when $w_j-w_{j+1}=l$. With \cref{lem:facesum} the probability is at most $Cl^2(n-k+1)^{-3/2}$.

Let $W^{\mathrm{pre}}$ and $W^{\mathrm{suf}}$ be the products of the factors of $W_n$ from the first and the last $M$ steps. Summing logarithms as in \eqref{eq:66} gives, for $n>2M$,
\begin{equation}
0\le\mathbb{E}\bigl[W^{\mathrm{pre}}W^{\mathrm{suf}}-W_n\,\big|\,E_n,X(n)=x'\bigr]\le C(M+1)^{-1/2}.
\end{equation}

\emph{Separating the two ends.} For fixed $M$ there are finitely many possibilities for the first and last $M$ increments. Let the first $M$ steps end at $x$ and the last $M$ steps start at $w$. Multiply \eqref{eq:70} by the Bernoulli probabilities of these increments and by their factors of $W_n$, and sum. Up to $O_{\mathcal K,M,h}(\varsigma_n^{-1})$ the conditional mean of $W^{\mathrm{pre}}W^{\mathrm{suf}}$ is the product of a sum over the first $M$ steps, weighted by $V(x)/V(\delta)$, and a sum over the last $M$ steps, weighted by $h'/h$. The first sum is the number $\varpi_M$ of \cref{sec:density}.

In the last $M$ steps all gaps other than the $i$th are at least $c_{\mathcal K}\varsigma_n$ for large $n$. Their factors tend to one and they stay positive automatically. Read backwards, the $i$th gap moves as the symmetric walk started at $h$ and killed at zero, weighted by $h'/h$. A reversed jump $l\to l+1$ is a decrease from $l+1$ to $l$ in the original time and carries the factor $1-t^l$ by \eqref{eq:62}. The second sum therefore tends to $\mathbb{E}_h[\Theta_M]$.

Altogether, uniformly for $y\in\mathcal K$,
\begin{equation}
\limsup_{n\to\infty}\bigl|\overline W_n(x')-\varpi_M\,\mathbb{E}_h[\Theta_M]\bigr|\le C(M+1)^{-1/2}.
\end{equation}
As $M\to\infty$, $\varpi_M\to\varpi$ and $\mathbb{E}_h[\Theta_M]\to c_{h-1}/h$ by \cref{lemma:gapwalk}.
\end{proof}

\begin{proof}[{Proof of \cref{theorem:8}}]
We first treat pure injection, then reweight by exit, and finally compute the total variation distance from the likelihood. Write $\mathbb{E}_0$ for the expectation under $P^{(d)}_0$.

\emph{Step 1. Contacts under pure injection.} Let $u=0$ and $h=m+1$, the shifted gap when $G_i=m$. In \eqref{eq:63} the product $V$ of the scaled endpoint contains the factor $h/\varsigma_n$. By \cref{lemma:simpleface} the conditional weight converges to $\varpi c_m/h$. Dividing by the normalization \eqref{eq:weightednorm} cancels $\varpi$ and leaves, uniformly for $y\in\mathcal K$,
\begin{equation}\label{eq:facemass}
\varsigma_n^{d+1}P^{(d)}_0(X(n)=x')
=\frac{c_m}{Z_{d,\theta}}V_i^\circ(y)e^{-|y|^2/2-\theta S(y)}+o(1).
\end{equation}
Fixing the gap leaves $d-1$ free lattice coordinates, each of mesh $1/\varsigma_n$. Riemann summation over them gives \eqref{eq:68} with $R_m=1$. The summation is justified because \eqref{eq:63}, $W_n\le1$ and \eqref{eq:weightednorm} bound the left side of \eqref{eq:facemass} by $C(m+1)$ times a Gaussian in the free coordinates. Keeping two factors of $V$ in the same estimate, for distinct $i,j<d$ including $j=i\pm1$, gives

\begin{equation}
\begin{gathered}
P^{(d)}_0(G_i=m)\le C(m+1)\varsigma_n^{-2},\\
 P^{(d)}_0(G_i=m,G_j=l)\le C(m+1)(l+1)\varsigma_n^{-4}.
\end{gathered}\label{eq:72}
\end{equation}

The bottom multiplicity $m_d=L_d$ is below $np/2$ only with exponentially small probability.

\emph{Step 2. Reweighting by exit.} Use the unnormalized likelihood
\begin{equation}
\mathcal R=\prod_{i\le d}(u_i;t)_\infty H_{m_i}(u_i),\qquad u_i=u/v_n\ (i\ \text{odd}),\quad u_i=uv_n\ (i\ \text{even}).
\end{equation}
It is proportional to $dP^{(d)}_u/dP^{(d)}_0$, and each factor is close to one unless its gap is small. Uniformly for $|x|\le r<1$, any $\max(r,t)<\eta_0<1$ gives $|(x;t)_\infty H_m(x)-1|\le C\eta_0^m$. Indeed the omitted series tail is $O(r^{m+1})$ and the error in coefficient $j\le m$ is bounded by $Ct^{m-j+1}$ using the finite product in the binomial coefficient. On the event $G_i=m$ the $i$th factor tends to $R_m$, because $v_n\to1$. The remaining factors tend to one in conditional mean by \eqref{eq:72}. All gaps diverge in probability under $P^{(d)}_0$, so $\mathbb{E}_0[\mathcal R]\to1$. This proves \eqref{eq:68} after normalization.

\emph{Step 3. Total variation.} Put $\Xi_n=\varsigma_n^2(\mathcal R-1)$ and $\bar \Xi_n=\mathbb{E}_0[\Xi_n]$. Since $\mathcal R-\mathbb{E}_0[\mathcal R]=(\Xi_n-\bar \Xi_n)/\varsigma_n^2$, 
\begin{equation}
\begin{aligned}
\varsigma_n^2\|P^{(d)}_u-P^{(d)}_0\|_{\mathrm{TV}}
&=\frac{\mathbb{E}_0\bigl[|\Xi_n-\bar \Xi_n|\bigr]}{2\,\mathbb{E}_0[\mathcal R]}\\
&=\frac{1}{2\,\mathbb{E}_0[\mathcal R]}\Bigl(\mathbb{E}_0\bigl[|\Xi_n|\bigr]+\mathbb{E}_0\bigl[|\Xi_n-\bar \Xi_n|-|\Xi_n|\bigr]\Bigr).
\end{aligned}
\end{equation}
The first mean collects the rare contacts and the second comes from the normalization. Write $B=\sum_m c_m(R_m-1)$ and $\widetilde B=\sum_m c_m|R_m-1|$. We claim that
\begin{equation}
\bar \Xi_n\longrightarrow AB,\qquad \mathbb{E}_0\bigl[|\Xi_n|\bigr]\longrightarrow A\widetilde B.
\end{equation}
To see this, consider gaps of size at most $m_*$. The event $G_i=m$ with $m\le m_*$ contributes in the limit $A_ic_m(R_m-1)$ and $A_ic_m|R_m-1|$, respectively, by \eqref{eq:68} at pure injection. Two such gaps occur together with probability $O_{m_*}(\varsigma_n^{-4})$ by \eqref{eq:72}, while the contribution of larger gaps is bounded by $C\sum_{m>m_*}(m+1)\eta_0^m+o(1)$. Let $n\to\infty$ and then $m_*\to\infty$.

For the second mean, $\Xi_n\to0$ in probability by applying \eqref{eq:72} up to a sufficiently large multiple of $\log n$. The difference $|\Xi_n-\bar \Xi_n|-|\Xi_n|$ is bounded by $|\bar \Xi_n|$ and tends in probability to $|AB|$, so its mean has the same limit. Altogether the scaled distance converges to $(A\widetilde B+|AB|)/2$, which is \eqref{eq:69}. Finally $R_0=(u;t)_\infty>1$ for $u<0$, and $A>0$ if $d\ge2$.
\end{proof}

\section{Conclusion}

The effective density fixes the limit laws at the wall, and the exit rate remains visible at order one, where it shifts the mean current by an explicit constant and changes the integer law of a bound gap. Together, the lines at the wall distinguish exit parameters down to a sharp scale, which is finer next to the maximal value. One mechanism underlies these results: exit is removed in layers, and each layer moves every line by at most one unit.

Several questions remain open. Can the corner height alone distinguish two fixed exit parameters below the maximal one? What is the joint law of all bound gaps, and how fast do the mean corrections converge? The weakly asymmetric limit $t\to1$ requires estimates beyond \eqref{eq:42}, and several rows or two free boundaries lead to the half-space directed landscape \cite{DZ26} and to free-boundary Hall--Littlewood processes \cite{HW25}.

\appendix

\section{The fixed-rate exclusion limit}\label{app:exclusion}

Two limits are taken in order: the lattice spacing goes to zero at a fixed time $T$, and then $T$ grows. In the second limit the spectral variables tend to one, which is outside the setting of \eqref{eq:25}. The following lemma shows that the limits of \cref{sec:gap,sec:height} need only the difference of speeds \eqref{eq:52}, since all other bounds are uniform in the number and the value of the spectral variables.

\begin{lemma}[{limits of gaps and bits for triangular arrays}]\label{lemma:arrays}
Fix $t\in[0,1)$, $v>0$ and $0\le s\le z$ with $s<1$. Let $n_k\in\mathbb N$, $T_k\to\infty$ and $a^{(k)}\in(0,1)$, and consider the walls with $n_k$ spectral variables, all equal to $a^{(k)}$. Let $\Lambda^{(r)}\sim\mathfrak w_{-st^r,v}$ and $e_i^{(r)}$ be the layers and bits of \cref{sec:reverse}, and let $I$, $\pi_s$ and $b_v$ be as in \cref{theorem:3} and \eqref{eq:8}. Suppose that \eqref{eq:52} holds as $k\to\infty$ for $w=v$ and for every positive rational $w$. Then the following hold as $k\to\infty$.

\begin{lemparts}
\item\label{lem:arraysecond} For every $w\ge0$, $L_2^{0,w}=n_k+T_kc_*+o_{\mathbb{P}}(T_k)$.

\item\label{lem:arraydiv} Under $\mathfrak w_{0,1}$, $G_1\to\infty$ and $G_2\to\infty$ in probability. For every fixed $0\le d\le z$ the following gaps diverge in probability under $\mathfrak w_{-d,v}$, namely $G_2$ if $v\le1$, $G_1$ if $v\ge1$, and $G_3$ if $v>1$.

\item\label{lem:arraymark} If $v\ne1$, then $G_I(\Lambda^{(0)})$ converges in total variation to $\pi_s$. For every $v>0$ in the stated range and every $r\ge0$, $\mathbb{P}[e_1^{(r)}=1]\to b_v(st^r)$.
\end{lemparts}
\end{lemma}

\begin{proof}
\emph{The second line.} By \cref{thm:decimation} the law of $L_2^{0,w}$ does not depend on $w$, so one value of $w$ suffices. Take a rational $w_0\in(0,1)$. By \cref{thm:pairs} the gap $L_1^{0,w_0}-L_2^{0,w_0}$ is dominated by $\gamma_{w_0}*\gamma_{w_0}$, a law that does not involve $k$. Since $T_k\to\infty$ and $c(w_0)=c_*$, the claim follows from \eqref{eq:52} at $w_0$.

\emph{Diverging gaps.} We follow the proof of \cref{lemma:5.2} with rational parameters $\hat v$ and $\hat w$ in place of $v$ and $w$. For the first gap take $\hat v<1<\hat w$. Then \eqref{eq:52} gives
\begin{equation}
\mu_1'-\kappa_1'=(c(\hat w)-c_*)\,T_k+o_{\mathbb{P}}(T_k)\longrightarrow\infty .
\end{equation}
For the second gap take $1<\hat w<\hat v$. By \cref{lem:arraysecond} the difference $\mu_1'-\kappa_2'$ has the same expansion. The rest of that proof uses only the deletion laws of \cref{lemma:4.1} and their limits in \cref{lemma:4.2}, which do not involve the spectral variables, and the monotonicity in \cref{thm:monotone}. Let $\hat v$ and $\hat w$ tend to one through rationals. This proves the statement for $\mathfrak w_{0,1}$.

For the wall $(0,v)$ the argument of \cref{lemma:5.3} uses only this statement and \cref{thm:monotone,thm:pairs}. For $d>0$ each column moves by an amount that is at most one if $t=0$, by \cref{thm:exit}, and has the tail \eqref{eq:5} if $t>0$. Both bounds are uniform in $k$ and $a^{(k)}$, so divergence is preserved.

\emph{Gaps and bits.} Suppose first that $v\ne1$. At $s=0$ the proof in \cref{sec:pure} uses \cref{lemma:4.1,lemma:4.2} and the divergence of the two gaps at $v=1$ in \cref{lem:arraydiv}. For $s>0$ the weights in \eqref{eq:41} involve only $s_r$, $v$, $t$ and the multiplicities, the neighbouring gap in \cref{lemma:5.5} diverges by \cref{lem:arraydiv}, and the tail \eqref{eq:42} depends only on $t$. Hence \eqref{eq:50} holds along the array and gives the limit $\pi_s$ in total variation. Applied to the wall $(-s_{r+1},v)$ the same argument gives convergence of the law of $G_I(\Lambda^{(r+1)})$ to $\pi_{s_{r+1}}$.

For $v<1$ the bit $e_1^{(r)}$ is the bit $e$ of \cref{lemma:5.5}, and the last statement of \cref{lemma:5.4} gives its limiting probability. For $v\ge1$ the first multiplicity of $\Lambda^{(r+1)}$ diverges by \cref{lem:arraydiv}. In \eqref{eq:41} we have $x_1=s_r/v<1$, where $s<1$ is needed at $v=1$. The conditional probability of a mark therefore tends to $s_r/(v+s_r)$, as in the proof of \cref{thm:height}.
\end{proof}

\begin{proof}[{Proof of \cref{thm:current}}]
\emph{Step 1. Small lattice spacing at a fixed time.} Fix $T>0$ and the reservoir parameters $(s,v)$. Set $\varepsilon=T/n$ and $a=1-(1-t)\varepsilon/2$. The complement $n-h_s(n,n)$ converges in law as $\varepsilon\to0$ to the number of particles $N_s(T)$ of the ASEP with the rates \eqref{eq:19} \cite[proof of Cor. 4.5]{He24}, and the same holds at $s=0$. At $T=0$ both systems are empty.

\emph{The joint limit.} Realize both heights in the coupling of \cref{thm:exit} and put $N^\varepsilon_s=n-L_1^{-s,v}(n)$. Then $N^\varepsilon_s-N^\varepsilon_0=\Delta_1(n)\ge0$. This difference is at most one if $t=0$, by \cref{thm:exit}, and satisfies the first bound in \eqref{eq:5} if $t>0$, by \cref{thm:column}. The constant $C_t$ does not involve $a$, so the bound is uniform in $\varepsilon$. Both marginals converge in law, so the pairs $(N^\varepsilon_0,N^\varepsilon_s)$ are tight. Let $(N_0,N_s)$ be the limit along a subsequence. Its marginals are the laws of $N_0(T)$ and $N_s(T)$. The order $N_s\ge N_0$ and the tail bound pass to the limit, since the variables are integer valued. This is the coupling asserted in \cref{thm:current}.

\emph{The means.} The tail bound makes $\Delta_1(n)$ uniformly integrable as $\varepsilon\to0$, so along the subsequence $\mathbb{E}[\Delta_1(n)]\to\mathbb{E}[N_s-N_0]$. The number of particles is at most the number of attempted entries, a Poisson variable of mean $\alpha_sT$. Hence both means are finite and $\mathbb{E}[N_s-N_0]=\mathbb{E}[N_s(T)]-\mathbb{E}[N_0(T)]$. The right side does not depend on the subsequence, which gives convergence along the whole family,
\begin{equation}
\mathbb{E}[N_s(T)]-\mathbb{E}[N_0(T)]=\lim_{\varepsilon\to0}\mathbb{E}[\Delta_1(n)]=\lim_{\varepsilon\to0}\sum_{r\ge0}\mathbb{P}[e_1^{(r)}=1].\label{eq:fixedcurrent}
\end{equation}

\emph{Step 2. Large time along a diagonal.} Let $T_k\to\infty$ be arbitrary and enumerate the positive rationals together with $v$ as $w_1,w_2,\dots$. By the fixed-time convergence and \eqref{eq:fixedcurrent} we can choose $n_k$ so large that three conditions hold.

\begin{enumerate}
\item The spacing $\varepsilon_k=T_k/n_k$ is less than $1/k$.
\item The mean $\mathbb{E}[\Delta_1(n_k)]$ is within $1/k$ of $\mathbb{E}[N_s(T_k)]-\mathbb{E}[N_0(T_k)]$.
\item For $w=w_1,\dots,w_k$ the law of $n_k-L_1^{0,w}$ is within $1/k$ in total variation of the law of the number of particles at time $T_k$ in the ASEP with parameters $(0,w)$.
\end{enumerate}

The third condition can be met because convergence in law on the integers implies convergence in total variation. The comparison systems have zero exit rate, which is included in \cite[Thm. 1.1]{He24}. The centring in that theorem gives \eqref{eq:52} for every $w_i$, with $c_*=-(1-t)/4$ and $c(w)=-(1-t)w/(1+w)^2$ for $w>1$. These constants satisfy $c(w)>c_*$ for $w>1$ since $4w<(1+w)^2$.

\cref{lem:arraymark} therefore gives $\mathbb{P}[e_1^{(r)}=1]\to b_v(st^r)$ for each $r$. The bound \eqref{eq:42} is uniform in $k$ and summable in $r$, so $\mathbb{E}[\Delta_1(n_k)]$ tends to $\sum_{r\ge0}b_v(st^r)$ by dominated convergence. By the second condition the ASEP mean differences at the times $T_k$ have the same limit. Since the times $T_k$ were arbitrary, the conclusion follows.
\end{proof}

\section{Worked examples and finite systems}\label{app:examples}

\subsection{The total variation constant for two lines}

At $d=2$ and $t=\theta=0$ the gap density is $g e^{-g^2/4}/2$, so $A_1=1/2$. At $u=-1/2$, $c_m=m+1$ and $R_m=1-u^{m+1}$. The identity $\sum_{j\ge1}jx^j=x/(1-x)^2$ at $x=1/2$ and $x=-1/2$ gives the two terms in parentheses in \eqref{eq:69}, namely $2$ and $2/9$. Thus $\varsigma_n^2$ times total variation tends to $5/9$. The part $1/18$ comes from the normalization of the likelihood, which differs from one at order $\varsigma_n^{-2}$.

\subsection{Three lines and the exact sum rule}

Let $d=3$ and write $\mathfrak w^{(3)}_v$ for the law of the wall of the fixed-width model with pure injection, given by

\begin{equation}
\mathfrak w^{(3)}_v(\lambda)=\frac{v^{\odd(\lambda)}P_\lambda(a,\dots,a;t)}{Z^{(3)}_v},\qquad\lambda_1\le3,\qquad \odd(\lambda)=L_1-L_2+L_3.\label{eq:73}
\end{equation}

\begin{proposition}[{three-column sum rule}]\label{proposition:B.1}
For $v\ge0$ the wall law \eqref{eq:73} has the following properties.
\begin{thmparts}
\item\label[proposition]{prop:normalization} $Z^{(3)}_v=(1+va)^n\sum_{r=0}^nP_{(2^r)}(a,\dots,a;t)$.
\item\label[proposition]{prop:middle} The law of $L_2$ does not depend on $v$. It is $\mathbb{P}[L_2=r]\propto P_{(2^r)}(a,\dots,a;t)$.
\item\label[proposition]{prop:binomial} $L_1-L_2+L_3$ is $\mathrm{Binomial}(n,\tfrac{va}{1+va})$ for every $t$ and is independent of $L_2$.
\end{thmparts}
\end{proposition}

\begin{proof}
By \cref{proposition:3.1}, a partition $\lambda$ with at most three columns is a vertical strip over exactly one partition with even parts, namely $(2^r)$ with $r=L_2$. Conversely any vertical strip over $(2^r)$ has $\lambda_1\le3$ and $\lambda_2'=r$. The vertical Pieri rule \eqref{eq:12} at $\kappa=(2^r)$, $\beta=xv$ and $x_i\equiv a$ gives $\sum_\lambda(xv)^{\odd(\lambda)}P_\lambda=(1+xva)^nP_{(2^r)}$, the sum over $\lambda$ with $\lambda_1\le3$ and $\lambda_2'=r$. Setting $x=1$ gives the normalization and the middle marginal. Dividing by the value at $x=1$ gives the binomial generating function $[(1+xva)/(1+va)]^n$ conditionally on $L_2=r$, independent of $r$.
\end{proof}

\begin{figure}[htbp]
\centering
\includegraphics{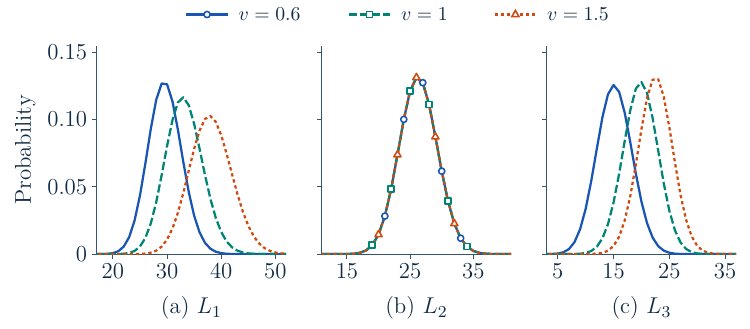}
\caption{Laws of the three lines at the wall for $n=80$, $a=t=1/2$ and $u=0$, at $v=0.6$, $1$ and $1.5$. As $v$ increases the mean of $L_1$ rises from $29.6$ to $38.1$, while the three laws of $L_2$ coincide; the symbols in (b) alternate between them.}\label{fig:marginals}
\end{figure}

\begin{figure}[htbp]
\centering
\includegraphics{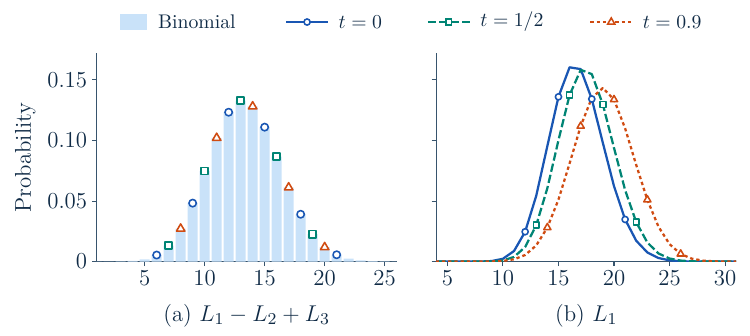}
\caption{The parameter $t$ moves the top line and preserves the alternating sum. Three lines with $n=40$, $a=1/2$, $u=0$ and $v=1$. In (a) the bars give the $\mathrm{Binomial}(40,1/3)$ law, and the symbols alternate between the three coincident laws. In (b) the mean of $L_1$ rises from $16.7$ at $t=0$ to $19.0$ at $t=0.9$.}\label{fig:altsum}
\end{figure}

We compute the weights $P_\lambda(a,\dots,a;t)$ by iterating the branching rule \eqref{eq:11} as a transfer matrix on $(L_1,L_2,L_3)$, or on the two gaps when only these are needed. The sums are finite and are evaluated in double precision without truncation. In \cref{fig:marginals} a larger $v$ raises both outer lines and leaves the middle line in place. In \cref{fig:altsum} the parameter $t$ acts through the factor $1-t^g$, which multiplies the weight when a gap $g$ shrinks. At $n=40$ small gaps are less likely at $t=0.9$ than at $t=0$, and the mean of the top line is larger: the mean first gap is $3.60$ for $t=0$ and $7.69$ for $t=0.9$. The alternating sum, however, keeps its binomial law. These comparisons are not monotone in $t$ for every $n$. For $n=2$, $a=1/2$ and $v=1$ the probability of $L_2=L_3$ rises from $21/29$ at $t=0$ to $179/243$ at $t=1/2$, and the mean of $L_1$ falls from $250/261$ to $230/243$. For $v=1$ and fixed $t<t'$ and $m$, each event $L_i-L_{i+1}\le m$ is less likely at $t'$ than at $t$ once $n$ is large, by \cref{theorem:8}, because the constants $c_m$ in \eqref{eq:67} decrease in $t$.

\FloatBarrier
\subsection{Limit laws and contacts for three lines}

For $d=3$ the limit density of \cref{theorem:7} on $y_1>y_2>y_3$ is

\begin{equation}
f_\theta(y)=\frac1{Z_{3,\theta}}(y_1-y_2)(y_1-y_3)(y_2-y_3)\,e^{-(y_1^2+y_2^2+y_3^2)/2}\,e^{-\theta(y_1-y_2+y_3)}.\label{eq:75}
\end{equation}

\emph{The middle line.} The alternating sum $S(Y)$ and $Y_2$ are independent in the limit by \cref{proposition:B.1}. At $\theta=0$ the former is standard normal by the binomial limit, so $Z_{3,\theta}=Z_{3,0}e^{\theta^2/2}$. Integrating the two outer variables at $\theta=0$ leaves $\sqrt{2\pi}\,e^{-y_2^2}$. Thus $Y_2$ has limiting density $e^{-y_2^2}/\sqrt\pi$ for every $\theta$, and $Z_{3,\theta}=\sqrt2\,\pi e^{\theta^2/2}$.

\emph{The gaps.} Integrating \eqref{eq:75} over $y_2$ gives the joint density of $g_1=y_1-y_2$ and $g_2=y_2-y_3$,

\begin{equation}
\frac{g_1g_2(g_1+g_2)}{\sqrt{3\pi}\,e^{\theta^2/3}}\exp\Bigl[-\frac{g_1^2+g_1g_2+g_2^2+2\theta(g_1-g_2)}3\Bigr],\qquad g_1,g_2>0.\label{eq:77}
\end{equation}

In the variables $x=g_1-g_2$ and $q=g_1g_2$, \eqref{eq:77} factors into independent laws $x\sim\mathcal N(-\theta,3/2)$ and $q\sim\mathrm{Gamma}(2,1)$, so the tilt shifts the difference of the gaps and leaves their product invariant. Write $\mathbb{E}_\theta$ for the expectation under $f_\theta$. Quadrature of $g_1=(\sqrt{x^2+4q}+x)/2$ gives $\mathbb{E}_\theta[g_1]=1.043912,1.465808,2.043912$ for $\theta=1,0,-1$. At $\theta=0$ the exact value is

\begin{equation}
\mathbb{E}_0[g_1]=\frac{3\sqrt3}{2\sqrt\pi}\approx1.4658.\label{eq:78}
\end{equation}

With $a=t=1/2$ and $v=1$, \cref{theorem:7} therefore gives $\mathbb{E}[L_1-L_2]\sim\sqrt{3n/(2\pi)}$. \cref{tab:1} shows the three phases. At $v=0.4$ the pair $(L_1,L_2)$ is bound, and the mean gap levels off below $2.26$, the mean of the limit $\gamma_v*\gamma_v$ that \cref{thm:gap} gives for the unrestricted wall. For three lines this agreement is a numerical observation. At $v=1$ the mean gap grows like $\sqrt n$, and at $v=2.5$ the top line detaches and the gap grows by about $2/9$ per step.

\begin{table}[htbp]
\centering
\caption{Mean first gap $\mathbb{E}[L_1-L_2]$ of three lines in the three phases, at $a=t=1/2$ and $u=0$. The third row is the leading term at $v=1$.}\label{tab:1}
\begin{tabular*}{\linewidth}{@{\extracolsep{\fill}}lrrrrrrr@{}}
\toprule
$n$ & 10 & 20 & 40 & 80 & 160 & 320 & 640\\ \midrule
$v=0.4$ & 0.84 & 1.23 & 1.63 & 1.93 & 2.10 & 2.19 & 2.23\\
$v=1$ & 1.85 & 2.99 & 4.61 & 6.84 & 9.80 & 13.76 & 19.15\\
$\sqrt{3n/(2\pi)}$ & 2.19 & 3.09 & 4.37 & 6.18 & 8.74 & 12.36 & 17.48\\
$v=2.5$ & 3.41 & 6.08 & 10.92 & 20.06 & 37.97 & 73.58 & 144.72\\
\botrule
\end{tabular*}
\end{table}

\begin{figure}[htbp]
\centering
\includegraphics{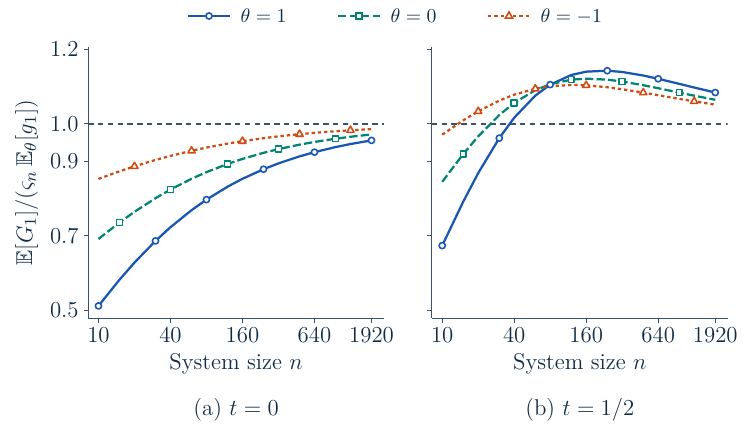}
\caption{Ratio of the mean first gap to $\varsigma_n\mathbb{E}_\theta[g_1]$ as a function of $n$, for three lines with $a=1/2$, $u=0$ and $v_n=\exp(-\theta/\varsigma_n)$. The dashed line marks the limit from \cref{theorem:7}, which is approached from below at $t=0$ and from above at $t=1/2$.}\label{fig:tilt}
\end{figure}

In \cref{fig:tilt} we keep $\theta$ fixed and use $v_n$ from \eqref{eq:60}. The limit is the same for every $t$, while the corrections depend on $t$. At $\theta=0$ and $n=1920$ the leading term is $30.28$; the mean gap is smaller by $0.86$ at $t=0$ and larger by $1.95$ at $t=1/2$, where the factor $1-t^g$ disfavours small gaps. The ratio in (b) therefore exceeds one for moderate $n$ and returns to one as the leading term grows.

\begin{figure}[!htbp]
\centering
\includegraphics{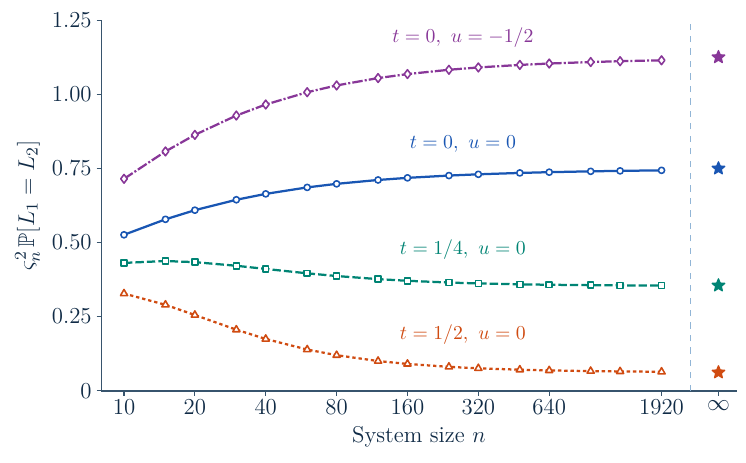}
\caption{Scaled probability $\varsigma_n^2P^{(3)}_u(G_1=0)$ of a contact for three lines at $a=1/2$ and $v=1$, for the four pairs $(t,u)$ of \cref{tab:2}. Stars to the right of the dashed line mark the limits given there.}\label{fig:contact}
\end{figure}

\FloatBarrier
\emph{Contacts.} At $\theta=0$ the contact integral $A_1$ equals $\mathbb{E}[(X-Y)^2\mathbf 1_{\{X>Y\}}]=3/4$ for independent centred normals of variances $1/2$ and $1$. At $t=0$ the exit $u=-1/2$ increases the limit of $\varsigma_n^2P^{(3)}_u(G_1=0)$ from $3/4$ to $9/8$, while a larger $t$ disfavours small gaps and lowers the limit. \cref{tab:2} compares the scaled probabilities with the limits in \eqref{eq:68}. In \cref{fig:contact} they increase towards the limit at $t=0$ and decrease towards it at $t=1/2$, where the value at $n=80$ is still $1.93$ times the limit. At $t=1/4$ they cross the limit between $n=1280$ and $n=1920$.

\begin{table}[htbp]
\centering
\caption{Scaled contact probability $\varsigma_n^2 P^{(3)}_u(G_1=0)$ of three lines at $a=1/2$ and $v=1$. Columns specify $(t,u)$. The last row is the limit $(3/4)(t;t)_\infty^2(u;t)_\infty$ from \cref{theorem:8}.}\label{tab:2}
\begin{tabular*}{\linewidth}{@{\extracolsep{\fill}}lrrrr@{}}
\toprule
$n$ & $(0,0)$ & $(1/4,0)$ & $(1/2,0)$ & $(0,-1/2)$\\ \midrule
20 & 0.6092 & 0.4341 & 0.2559 & 0.8631\\
80 & 0.6981 & 0.3873 & 0.1204 & 1.0298\\
320 & 0.7302 & 0.3623 & 0.0763 & 1.0904\\
1280 & 0.7418 & 0.3559 & 0.0657 & 1.1114\\
1920 & 0.7436 & 0.3553 & 0.0646 & 1.1145\\
limit & 0.7500 & 0.3556 & 0.0625 & 1.1250\\
\botrule
\end{tabular*}
\end{table}

\FloatBarrier
\subsection{Sampling the unrestricted wall at \texorpdfstring{$t=0$}{t=0}}

At $t=0$ the wall without a bound on the width can be sampled exactly. Take a symmetric matrix with independent upper triangular entries, geometric on the nonnegative integers with ratios $a^2$ off the diagonal and $a$ on it. The shape given by the Robinson--Schensted--Knuth correspondence has law $\mathfrak w_{0,1}$ \cite{BR01a}. Next select each letter $1,\dots,n$ independently with probability $av/(1+av)$ and row-insert the selected letters in decreasing order. This is a vertical step \eqref{eq:34} with parameter $v$ and gives a sample of $\mathfrak w_{v,1}$. Deleting boxes by \eqref{eq:44}, with parameters $1/v$ for odd and $v$ for even columns, gives $\mathfrak w_{0,v}$, and exit is added by the reverse rule \eqref{eq:41}. The same steps, carried out on the whole tableau by row insertion and its inverse, give the chain in \cref{fig:lines}.

\begin{figure}[htbp]
\centering
\includegraphics{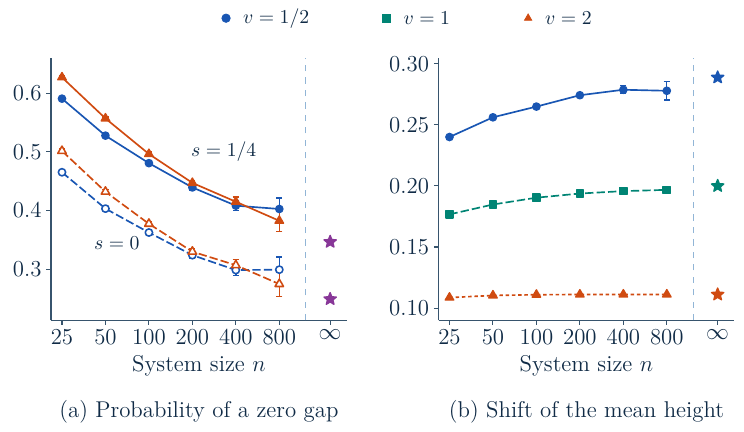}
\caption{The bound gap and the mean height at the unrestricted wall with $t=0$ and $a=1/2$. Panel (a) shows the probability of a zero gap in the first bound pair at $s=1/4$ (filled) and $s=0$ (open); no pair is bound at $v=1$. Panel (b) shows $\mathbb{E}[h_0(n,n)]-\mathbb{E}[h_s(n,n)]$ at $s=1/4$. Stars mark the limits from \cref{theorem:3,theorem:4}. Each point uses between $1800$ and $100000$ samples. Bars extend two standard errors each way.}\label{fig:wallgap}
\end{figure}

\emph{Gap and height.} \cref{fig:wallgap} takes $a=1/2$ and $s=1/4$. Panel (a) shows the probability of a zero gap in the first bound pair, which is $(L_1,L_2)$ for $v=1/2$ and $(L_2,L_3)$ for $v=2$. Both phases have $z=1/2$ and hence the same limit law \eqref{eq:6}. Exit brings the partners closer and raises the limit from $\pi_0(0)=1/4$ to $\pi_{1/4}(0)=25/72$. Convergence is slow, and at $n=800$ the estimates are still above the limits by $0.03$ to $0.06$. The shift of the mean height in (b) is closer to its limit \eqref{eq:9}, which is $13/45$, $1/5$ and $1/9$ for $v=1/2,1,2$.

\begin{figure}[!htbp]
\centering
\includegraphics{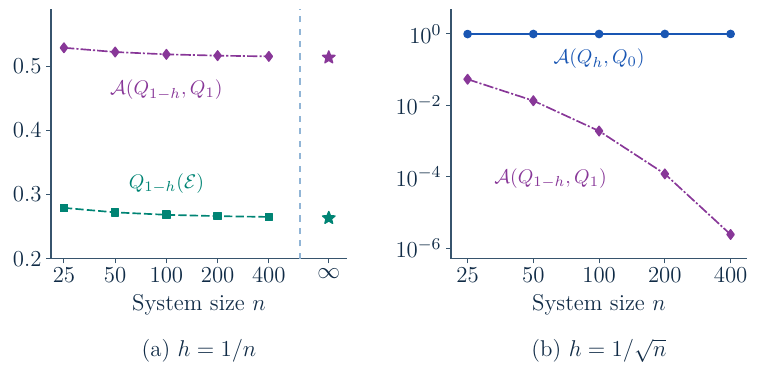}
\caption{Exit parameters are easier to distinguish next to the endpoint. Unrestricted wall at $t=0$, $a=1/2$ and $v=1$. In (a) the distance to the endpoint is $h=1/n$, and stars mark the limits $e^{-2/3}$ and $e^{-4/3}$ from \cref{theorem:6}. In (b) two pairs of exit parameters at the same distance $h=1/\sqrt n$ are compared on a logarithmic scale. Each point uses between $3000$ and $32000$ samples. Bars of two standard errors are smaller than the symbols.}\label{fig:separation}
\end{figure}

\emph{Separation.} \cref{fig:separation} takes $v=1$, where the endpoint is $s=1$, and $h=1-s$ denotes the distance to the endpoint. On $\mathcal E$ the likelihood $\mathcal R=Q_{1-h}/Q_1$ equals $(1+h)^{-n}\prod_j H_{m_j}(h-1)$ at $a=1/2$. The means of $\mathcal R$ and $\sqrt{\mathcal R}$ under $Q_1$ are $Q_{1-h}(\mathcal E)$ and the affinity $\mathcal A(Q_{1-h},Q_1)$. At $h=1/n$ both stay of order one, as in \cref{theorem:6}. At $h=1/\sqrt n$ the affinity next to the endpoint falls to $2.4\times10^{-6}$ at $n=400$, and the affinity between the exit parameters $0$ and $h$ is $0.99$. The two rates in \cref{theorem:5} account for this difference.

\FloatBarrier
\subsection{Direct simulation of half-line exclusion}\label{sec:simulation}

\begin{figure}[!htbp]
\centering
\includegraphics{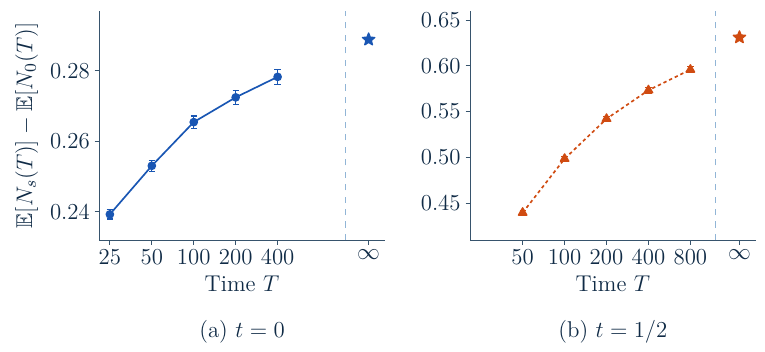}
\caption{A reservoir with exit admits slightly more particles than pure injection at the same density. Mean difference $\mathbb{E}[N_s(T)]-\mathbb{E}[N_0(T)]$ in half-line exclusion started empty, at $v=1/2$ and $s=1/4$. Stars mark the limits \eqref{eq:asep-current}, which are $13/45$ in (a) and $0.631$ in (b). Bars extend two standard errors each way.}\label{fig:exclusion}
\end{figure}

\cref{fig:exclusion} compares \cref{thm:current} with simulations of half-line exclusion, started empty, at $v=1/2$ with exit parameters $0$ and $1/4$. At $t=0$ these are the reservoirs $(2/3,0)$ and $(8/9,1/9)$ of \cref{sec:intro}, and the limit is $13/45$, the value found for the height in \cref{fig:wallgap}(b). At $t=1/2$ the rates are $(1/3,0)$ and $(4/9,1/18)$, and the limit is $\sum_{r\ge0}b_{1/2}(2^{-r}/4)\approx0.6312$. Both systems use the same Poisson clocks, which reduces the variance of the difference, with $2\times10^6$ runs at $t=0$ and $10^6$ runs at $t=1/2$. At the largest times the estimates are $0.2783$ with standard error $0.0011$ at $T=400$ for $t=0$, and $0.5959$ with standard error $0.0017$ at $T=800$ for $t=1/2$.

\section{Kernel estimates at fixed width}\label{app:kernel}

This appendix proves the two kernel lemmas of \cref{sec:width}.

\begin{proof}[{Proof of \cref{lemma:kernel}}]
\emph{Start at $\delta$.} If any $x'_j$ lies outside $[0,r+d-1]$, both sides of \eqref{eq:63} vanish. Otherwise dividing column $j$ by $b_{r+d-1}(x'_j)$ leaves, up to row constants, polynomials of degree at most $d-1$ in $x'_j$. Their determinant is alternating and hence a constant multiple of $V(x')$. At $x'=\delta$ the matrix is triangular with determinant $(1-p)^{rd}$. Since $V(\delta)=\prod_{j=0}^{d-1}j!$, substitution gives
\begin{equation}
\mathcal C_r=[p(1-p)]^{-N_d}\prod_{j=0}^{d-1}\frac{(r+j)!}{(r+d-1)!}.
\end{equation}
The denominator contributes $N_d$ more linear factors in $r$ than the numerator, giving the stated order.

\emph{General start.} For $0\le q<d$ replace row $q+1$ by the signed Newton divided difference $(-1)^q[x_1,\dots,x_{q+1}]_b\,b_r(x'_j-b)$ in the starting point, using the original rows. These row operations extract exactly $V(x)$, since $x$ is descending. By the integral formula for divided differences, the new entries are averages of $b_r^{(q)}/q!$, so row $q+1$ is bounded by $C(r+1)^{-(q+1)/2}$. The exponents add up to $\sum_{q<d}(q+1)/2=(d+N_d)/2$. This proves \eqref{eq:64}.

For the ratio put $r=n-m$, $y=(x'-np)/\varsigma_n$ and let $\phi$ be the standard normal density. Substituting $\omega=\varsigma_n\zeta$ in the Fourier formula shows that $\varsigma_n^{q+1}b_r^{(q)}$, evaluated within bounded distance of $x'_j$, converges uniformly to $\phi^{(q)}(y_j)$. Since $\phi^{(q)}/\phi$ is a polynomial with leading term $(-y)^q$, the limiting determinant is again of Vandermonde type,
\begin{equation}
\frac{\varsigma_n^{d+N_d}K_{n-m}(x,x')}{V(x)}\longrightarrow
\det\left[\frac{\phi^{(q)}(y_j)}{q!}\right]_{0\le q<d,\ 1\le j\le d}
=\frac{V(y)\prod_j\phi(y_j)}{\prod_{q=0}^{d-1}q!}.\label{eq:gaussdet}
\end{equation}
The limit does not depend on $x$ or $m$ and is bounded below on compact subsets of the chamber. Comparing with $m=0$ and $x=\delta$ gives the claim.

\emph{Fixed gap.} Subtract row $i+1$ from row $i$ in the determinant. Its entries become sums of $h$ differences of neighbouring binomial masses, each bounded by $C/(r+1)$. In each permutation term bound that row by its supremum. Row $i+1$ then sums to one in the shared variable. Each remaining row sums to one in its own variable after dropping the ordering constraint.
\end{proof}

\begin{proof}[{Proof of \cref{lemma:facekernel}}]
Near the face both kernels in \eqref{eq:70} carry an additional small factor of order $1/\varsigma_n$. We extract this factor before dividing, by subtracting column $i+1$ of the determinant from column $i$, so that the error terms carry it as well.

\emph{Pointwise bound.} Apply this subtraction after the row divided differences in the proof of \cref{lem:kernelratio}. The Fourier integrand for the difference has an additional factor of modulus at most $h|\zeta|$ at frequency $\zeta$. This contributes one more factor $h(r+1)^{-1/2}$ to every permutation term.

\emph{Sum at a fixed gap.} Subtract row $j+1$ from row $j$ and column $i+1$ from column $i$. Consider one permutation term of the determinant.

If the two differences meet in one entry, that entry is a mixed second difference. Fourier inversion bounds its supremum by $Chl(r+1)^{-3/2}$.

Otherwise bound the entry from the differenced row by its supremum $Cl/(r+1)$. The entry from the differenced column is summed in absolute value over its free variable. By unimodality of the binomial mass this costs at most $Ch/\sqrt{r+1}$. The bound remains valid if that column is assigned to row $j+1$, since the supremum has removed the dependence on $w_j$.

In both cases all other free sums are at most one, proving the claimed sum bound.

\emph{The Gaussian determinant at coinciding nodes.} In the second equality of \eqref{eq:gaussdet}, valid for distinct nodes $y_1,\dots,y_d$, replace column $i$ by the quotient $(C_i-C_{i+1})/(y_i-y_{i+1})$. On the left its entries tend to $\phi^{(q+1)}(y_i)/q!$ as $y_i\to y_{i+1}$. On the right the quotient removes the factor $y_i-y_{i+1}$ from $V(y)$. Hence, for $y\in\mathcal F_i$,
\begin{equation}
\det\left[\frac{\phi^{(q+\mathbf1_{\{j=i\}})}(y_j)}{q!}\right]_{0\le q<d,\ 1\le j\le d}
 =\frac{V_i^\circ(y)\prod_j\phi(y_j)}{\prod_{q=0}^{d-1}q!}.
\end{equation}
The right side is positive on $\mathcal F_i$ and so has a positive minimum on $\mathcal K$.

\emph{The same operations on the lattice.} Put $r=n-2M$. For $0\le q<d$ replace row $q+1$ of $K_r(x,w)$ by the signed Newton difference $(-1)^q[x_1,\ldots,x_{q+1}]_b\, b_r(w_j-b)$ in each column $j$. This extracts $V(x)$. Replace column $i$ by $(C_i-C_{i+1})/h'$, extracting $h'$. Multiply row $q+1$ by $\varsigma_n^{q+1}$ and column $i$ by an additional $\varsigma_n$. For $\ell=q+\mathbf1_{\{j=i\}}$, we claim that the resulting entry is
\begin{equation}
 \frac{\phi^{(\ell)}(y_j)}{q!}+O_{\mathcal K,M,h}(\varsigma_n^{-1}).
\end{equation}
Indeed the integral formula for divided differences averages the $q$th derivative over convex combinations of the starting points, with factor $1/q!$. The sign converts differentiation in the start to differentiation in the endpoint. The column quotient averages one further derivative along $[w_{i+1},w_i]$. All shifts are bounded for fixed $M,h$. The entry is thus an average of $\varsigma_n^{\ell+1}b_r^{(\ell)}/q!$ over points within $O_{M,h}(1)$ of $x'_j$, and it remains to approximate this derivative.

\emph{The error term.} Substitute $\omega=\varsigma_n\zeta$ in the Fourier formula stated before \cref{lemma:kernel}. The scaled derivative has the integrand
\begin{equation}
 (-i\omega)^\ell\chi(\omega/\varsigma_n)^r\exp\{-i\omega(y_j+O_{M,h}(\varsigma_n^{-1}))\},\qquad |\omega|\le\pi\varsigma_n,
\end{equation}
with measure $d\omega/(2\pi)$. The phase shift costs $O_{M,h}(|\omega|/\varsigma_n)$. For $|\omega|\le\epsilon\varsigma_n$, expand $\log\chi(\zeta)=-p(1-p)\zeta^2/2+O(|\zeta|^3)$. Interpolating between the two exponents, whose real parts are at most $-c\omega^2$ for small $\epsilon$, gives
\begin{equation}
 |\chi(\omega/\varsigma_n)^r-e^{-\omega^2/2}|\le C_M e^{-c\omega^2}(\omega^2/\varsigma_n^2+|\omega|^3/\varsigma_n).
\end{equation}
On the rest of the integration range $|\chi(\omega/\varsigma_n)|^r\le e^{-c\omega^2}$. Integration against $|\omega|^\ell$ gives total error $O_{M,h}(\varsigma_n^{-1})$, including the Gaussian tail. This proves the claim on the entries.

\emph{The kernel ratio.} The scaling factors multiply to $\varsigma_n^{d+N_d+1}$, so the last two steps give
\begin{equation}
 \frac{\varsigma_n^{d+N_d+1}K_{n-2M}(x,w)}{V(x)h'}
 =\frac{V_i^\circ(y)\prod_j\phi(y_j)}{\prod_{q=0}^{d-1}q!}
 +O_{\mathcal K,M,h}(\varsigma_n^{-1}).
\end{equation}
The leading term does not depend on $x$, $w$ or $M$. Taking $M=0$, $x=\delta$ and $w=x'$ gives the same term for the denominator $K_n(\delta,x')$, with $h$ in place of $h'$. Division proves \eqref{eq:70}.
\end{proof}

\clearpage
\bibliography{references}
\end{document}